\PassOptionsToPackage{hyphens}{url}
\documentclass[12pt,letterpaper]{article}

\usepackage[T1]{fontenc}
\usepackage{lmodern}
\usepackage[margin=1in]{geometry}
\usepackage{setspace}
\usepackage[patch=none]{microtype}
\UseMicrotypeSet[protrusion]{basicmath}
\usepackage{titlesec,authblk,parskip,pdflscape}

\titlespacing*{\section}{0pt}{8pt plus 4pt minus 2pt}{6pt plus 2pt}
\titlespacing*{\subsection}{0pt}{6pt plus 3pt minus 2pt}{4pt plus 2pt}
\titlespacing*{\subsubsection}{0pt}{6pt plus 2pt minus 2pt}{4pt plus 1pt}

\usepackage{amsmath,amssymb,amsthm}
\allowdisplaybreaks
\numberwithin{equation}{section}

\newtheorem{theorem}{Theorem}
\newtheorem{proposition}{Proposition}
\newtheorem{corollary}{Corollary}
\newtheorem{assumption}{Assumption}

\newtheorem{lemma}{Lemma}
\newtheorem{remark}{Remark}

\DeclareMathOperator{\ran}{ran}
\DeclareMathOperator{\spn}{span}
\DeclareMathOperator{\tr}{tr}
\DeclareMathOperator{\sgn}{sgn}
\DeclareMathOperator{\op}{op}
\newcommand{\HS}{\text{HS}}
\newcommand{\ST}{\mathcal{S}}
\newcommand{\TikhIdx}{\mathsf{T}}
\newcommand{\RidgeIdx}{\mathsf{R}}

\usepackage{graphicx,booktabs,multirow,adjustbox}
\usepackage[font=small]{caption}
\usepackage{subcaption}
\usepackage[inline]{enumitem}
\usepackage{tikz}
\usetikzlibrary{arrows.meta,decorations.pathreplacing}
\graphicspath{{plots/}}

\makeatletter
\def\maxwidth{\ifdim\Gin@nat@width>\linewidth\linewidth\else\Gin@nat@width\fi}
\def\maxheight{\ifdim\Gin@nat@height>\textheight\textheight\else\Gin@nat@height\fi}
\makeatother
\setkeys{Gin}{width=\maxwidth,height=\maxheight,keepaspectratio}

\usepackage[round,authoryear]{natbib}
\usepackage{xcolor}
\usepackage{xurl}
\usepackage{hyperref}
\usepackage{bookmark}
\hypersetup{colorlinks=true,linkcolor=blue,citecolor=blue,urlcolor=blue}

\newcommand{\notationrev}[1]{\begingroup\color{black}\hypersetup{linkcolor=black}#1\endgroup}

\setdisplayskipstretch{1.05}

\newcommand{\spacingset}[1]{\renewcommand{\baselinestretch}{#1}\small\normalsize}

\usepackage{xr}
\usepackage{hyperref} 
\begin{document}
\date{{\footnotesize\today}
}

  \title{\large 
  \vspace{-1.5cm}
  \bf Testing for Predictability in Functional Responses:\\
An Application to the Pre-FOMC  Drift\footnote{
{We thank Brendan Beare, James Duffy, Aleksey Kolokolov, Ji Hyung Lee, Ye Lu and seminar participants at the University of Oxford, and the 2026 Oxford-Man Workshop in Financial Econometrics  
for helpful comments and suggestions.}
} 
  }
  \author{\normalsize
    Seok Young Hong\\ \vspace{-0.8em} {\footnotesize   Nanyang Technological University } \\ \vspace{1.2em}    
    Won-Ki Seo
    \\
 {\footnotesize   University of Sydney } \\ \vspace{1.2em}    
    Dakyung Seong\thanks{Corresponding author: School of Economics, Level 5, Social Sciences Building, University of Sydney, Sydney, NSW 2050, Australia; Email: dakyung.seong@sydney.edu.au} \\    
  {\footnotesize    University of Sydney } 
  }
  \maketitle
 
\begin{abstract}
\vspace{0.2cm} 
\noindent 
We ask whether information available before scheduled Federal Open Market Committee (FOMC) announcements helps predict how SPY excess returns evolve on announcement days. To answer this question, we develop predictability tests that treat each day's cumulative excess return path as a curve. This approach allows us to examine predictive patterns that an end-of-window return or a period average may conceal. Our tests allow for an unknown degree of persistence in a scalar predictor whose innovations may be correlated with return shocks.  Motivated by empirical likelihood, we combine regularized covariance weighting with \textit{Stein-like} stabilization. The resulting test statistic has a weighted chi-square null limit common across various persistence regimes. We provide feasible critical values and establish consistency against a class of fixed alternatives. We find strong evidence that the dividend payout ratio, the default yield spread, and several measures of volatility and monetary policy uncertainty predict the pre-announcement return path. Although predictability is generally weaker after the announcement, the predictive content of the VVIX is concentrated in this period. The estimated coefficient on log VVIX declines sharply after the release and then recovers, a pattern that aggregate return measures may obscure. 

\end{abstract}  

\vspace{0.5cm}
\noindent%
\vfill

\newpage
\spacingset{1.7} 

\section{Introduction}\label{sec_intro}
In this paper, we propose a functional predictive regression in which the intercept and slope coefficients vary over within-period time and develop a test of predictability robust to the degree of persistence in the predictors. Robust inference in predictive regressions has received considerable attention in economics and finance (see \citealp{Phillips2015} for a review). In empirical applications, however, the outcome variable is often observed more frequently than the predictors and is typically aggregated over a given period. For instance, \citet{LUCCA2015} examine whether daily closing values of the VIX predict 24-hour excess returns preceding scheduled Federal Open Market Committee (FOMC) announcements. Other examples include the prediction of monthly excess stock returns (\citealp{DemetrescuGeorgievRodriguesTaylor2023}), quarterly house price growth (\citealp{YangLongPengCai2020}), and annual excess bond returns (\citealp{CochranePiazzesi2005}). Yet such aggregation may obscure systematic variation within a period, as illustrated by the differences in average daily stock returns across the two halves of the month documented by \citet{ariel1987}. By treating the high-frequency outcome as a functional response, our approach allows us to test for predictability even when predictable movements subsequently reverse and cancel out upon aggregation.
  
Predictive regressions pose several inferential challenges, including uncertain predictor persistence, contemporaneous endogeneity, and an unknown intercept. Our approach to inference is motivated by the quadratic expansion of empirical likelihood (EL) under moment restrictions \citep{QinLawless1994,Owen2001}, particularly the self-normalization principle in \citet{ZhuCaiPeng2014}. Specifically, we adopt the weighting scheme of \citet{CaiChenHongTsvetanov2026}, in which each response is multiplied by a centered, bounded function of the lagged predictor. In our setting, this eliminates the unknown intercept function from the sum. Extending their self-normalization procedure to functional responses, however, gives rise to an inverse problem. Such problems commonly arise in the estimation of regression models with functional \textit{predictors} \citep{BenatiaCarrascoFlorens2017,Babii02102022,SeoSeong2025}. In our setting, even with a scalar predictor, the functional nature of the \textit{response} gives rise to an inverse problem at the inference stage because self-normalization requires inverting the covariance operator of the function-valued regression error multiplied by the bounded weight used by \citet{CaiChenHongTsvetanov2026}.  We therefore construct penalized quadratic statistics using bounded regularized weights and propose a \textit{Stein-like} shrinkage test inspired by \citet{JamesStein1961} and \citet{LedoitWolf2004}. We derive a weighted chi-square limiting null distribution common to a broad range of predictor persistence regimes, from stationarity to mild explosiveness, and provide a feasible procedure for computing critical values. A key challenge in establishing these results is that, under contemporaneous endogeneity, full-sample centering introduces a term whose distribution may depend on predictor persistence.

One possible correction, motivated by the augmented regression approach of \citet{AmihudHurvich2004}, is to subtract the estimated contribution of predictor innovations from the response. When the predictor is nearly integrated, however, the error in estimating the autoregressive coefficient is multiplied by the lagged predictor and can therefore contribute a first-order term to the normalized weighted sum under the null (see Remark~\ref{rem:augment}). We instead exploit the functional nature of the response. In our model, the component of the regression error linearly related to the predictor innovation lies along a single direction in the response space. Since the OLS residuals from the predictive regression are orthogonal to the lagged predictor, we can estimate this direction from their sample covariance with the contemporaneous predictor without separately estimating the autoregressive coefficient. Projecting the weighted sum onto the orthogonal complement of the estimated direction removes the effect of endogeneity to first order under the null. With a scalar response, such a projection would eliminate all variation whenever endogeneity is present. With a functional response, it preserves the component of the predictive signal orthogonal to the endogeneity direction without requiring us to prespecify a finite set of response directions.

We apply our approach to revisit the pre-FOMC announcement drift documented by \citet{LUCCA2015}, who find that higher market uncertainty,  measured by the VIX, predicts larger pre-announcement excess stock returns. An explanation for the drift is provided by \citet{Cocoma2026}, whose model generates an increase in the risk premium as investors optimally cease acquiring information ahead of scheduled announcements. Exploiting high-frequency return data, we examine how the predictive content of various financial variables evolves over the announcement window. Our analysis shows that several measures of uncertainty, including the VIX, help predict excess returns, particularly during the pre-announcement period. Interestingly, the dividend payout ratio and the default yield spread exhibit strong predictive associations with pre-FOMC returns, despite providing little evidence of monthly  excess return predictability in previous studies \citep[e.g.,][]{HarveyLeybourneTaylor2021,DemetrescuGeorgievRodriguesTaylor2023}. Another notable finding concerns the VVIX, a measure of the implied volatility of the VIX, whose predictive content is pronounced after the announcement. Our  tests indicate that higher pre-announcement values of the VVIX predict lower average cumulative excess returns over post-announcement windows. These findings illustrate how the timing and direction of return predictability can be obscured by temporal aggregation.

The paper proceeds as follows.  Section~\ref{sec_application} introduces the empirical setting, Section~\ref{sec_framework} specifies the model, and Section~\ref{sec_tests} develops the tests. Sections~\ref{sec_empirical_results} and~\ref{sec_asymptotic_properties} present the empirical results and asymptotic theory, respectively. Section~\ref{sec_conclusion} concludes. The Supplementary Material provides additional empirical details, Monte Carlo results, regularity conditions, and proofs.

\section{Empirical question: returns and FOMC news}\label{sec_application}

\subsection{Return paths around FOMC announcements}

FOMC meetings are important events for equity markets, as monetary policy decisions and uncertainty surrounding their announcement can influence stock returns and investor behavior. The FOMC, the monetary policymaking body of the US Federal Reserve System, holds eight scheduled meetings each year and additional unscheduled meetings when necessary. The FOMC issued its first public policy statement in February 1994 and, in January 2000, committed to issuing a statement after every scheduled meeting. 

The informational content of FOMC announcements and its implications for financial markets have been widely studied. For example, \cite{GPT2023} show that the vocal tone during FOMC press conferences affects stock prices even after controlling for policy actions and sentiment in policy texts. \cite{JK2020} distinguish monetary policy shocks from central bank information shocks using high-frequency co-movements in interest rates and stock prices around announcements. Their findings highlight that FOMC announcements convey information about both monetary policy and the economic outlook.

This anticipated release of policy information is associated with a distinctive pattern in stock returns. Specifically, \cite{LUCCA2015} document unusually high average excess returns on US equities during the 24 hours preceding scheduled FOMC announcements. This phenomenon, known as the \emph{pre-FOMC announcement drift}, occurs before the policy decision is publicly released. They also report a high annualized Sharpe ratio for a strategy that holds the market index only during these pre-announcement windows. Subsequent research, including \cite{CIESLAK}, \cite{BGM_2019} and \cite{Cocoma2026}, has explored alternative explanations and reassessed the stability of this pattern over time, leaving its origins and persistence subject to debate.

\begin{figure}[h!]
    \centering
    \caption{Intraday Excess S\&P500 Returns}\label{fig:curve}
    \begin{subfigure}[t]{0.48\linewidth}
        \centering      \caption{Mean excess  returns with and without FOMC}\label{fig:fomc-non-fomc}
        \includegraphics[width=\linewidth]{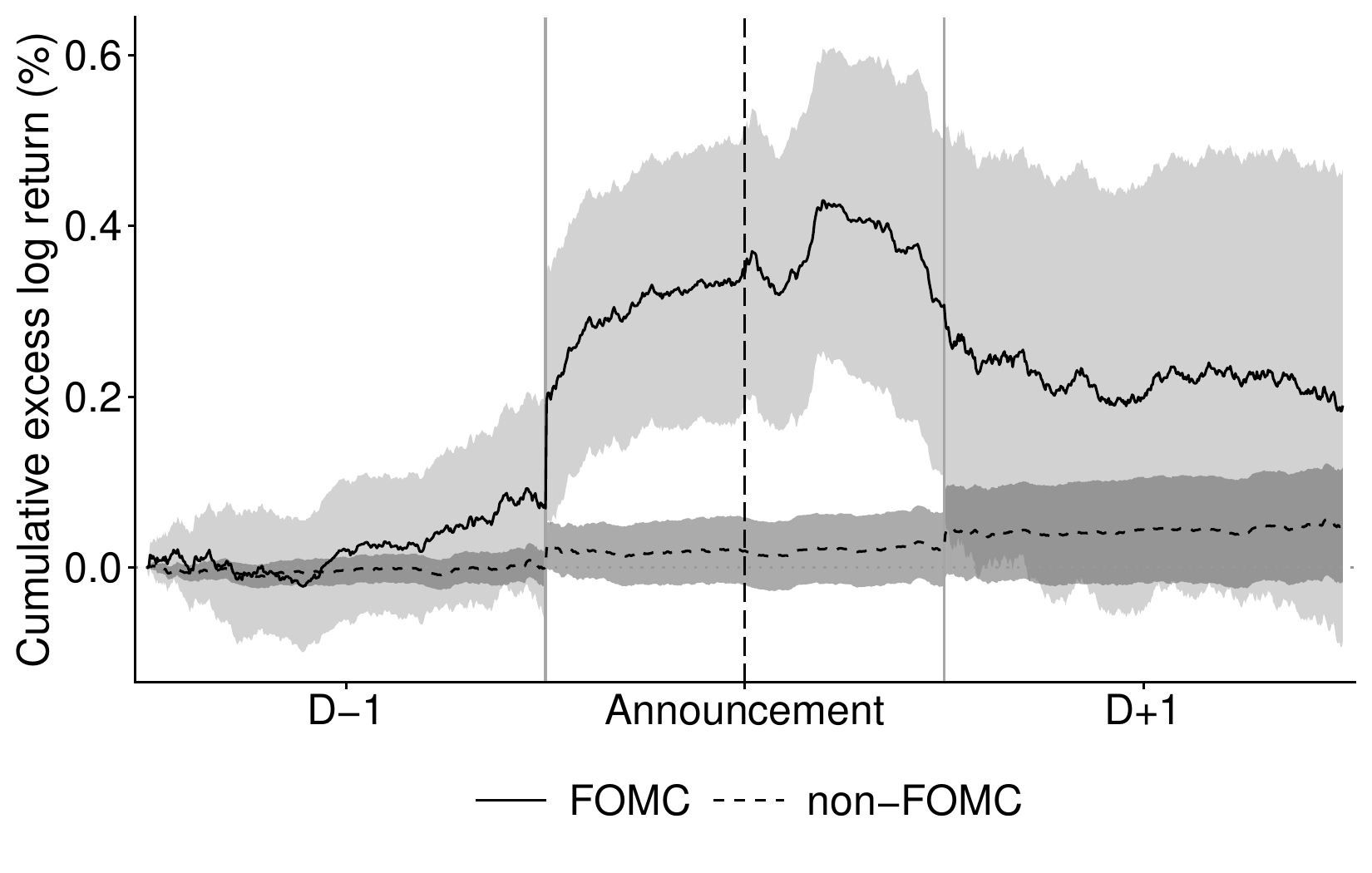}
    \end{subfigure}
    \hfill
    \begin{subfigure}[t]{0.48\linewidth}
        \centering       \caption{Cumulative excess return curves}    \label{fig:fomc-average}
        \includegraphics[width=\linewidth]{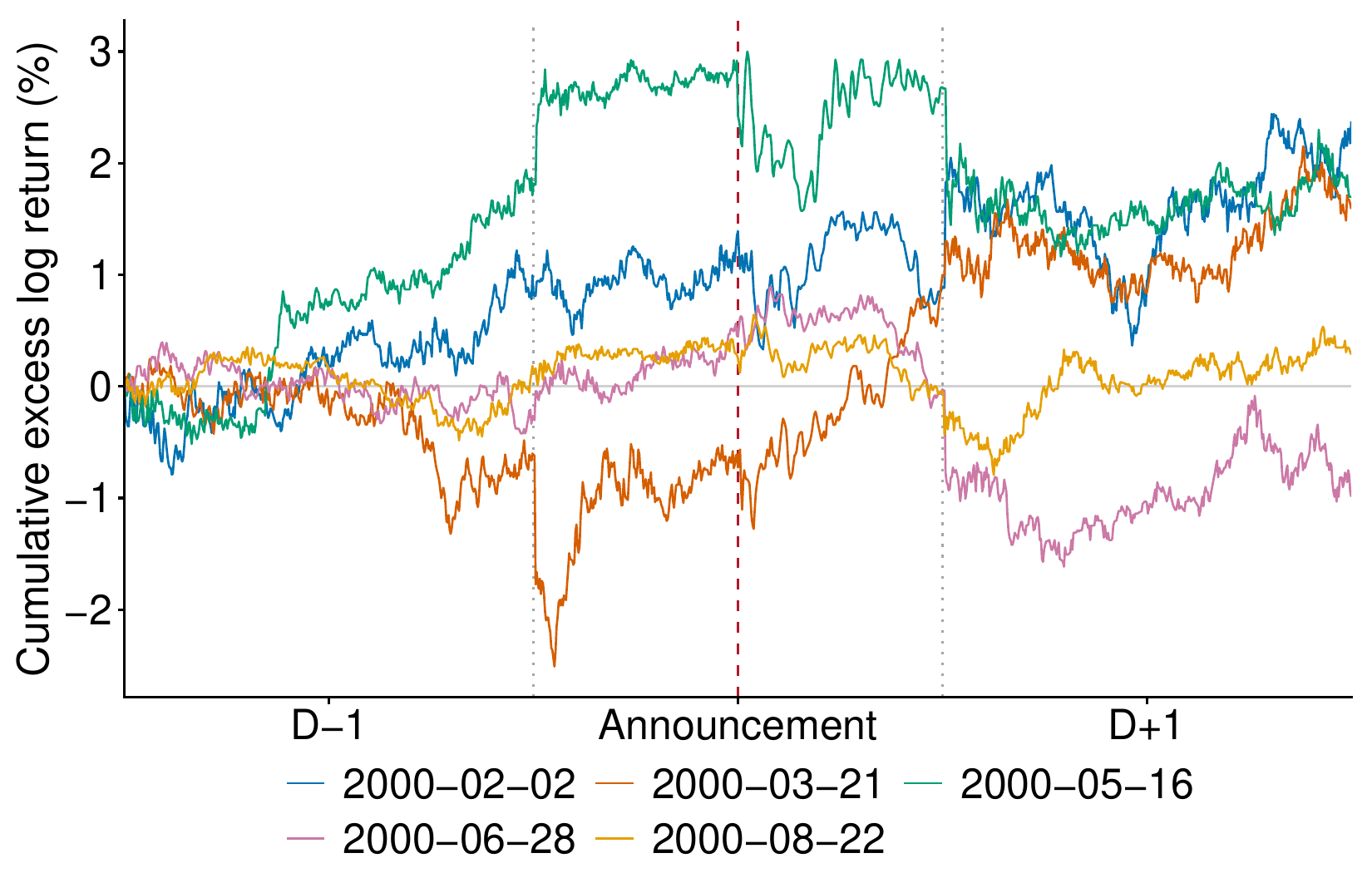}
    \end{subfigure}
  \flushleft{{\scriptsize  \textit{Notes:} Figure~\ref{fig:fomc-non-fomc} shows average cumulative excess returns over
three trading sessions for FOMC and non-FOMC windows. The horizontal axis measures normalized trading time relative to the announcement, and the grey shaded areas indicate 95\% pointwise confidence intervals based on Newey--West standard errors. Figure~\ref{fig:fomc-average} shows excess return paths for five selected dates. In both figures, the dotted lines mark the beginning and end of the announcement-day trading session.  }}
    \label{fig:fomc-curves}
\end{figure}

Figure~\ref{fig:fomc-non-fomc} shows average cumulative excess log returns in FOMC and non-FOMC windows, together with pointwise 95\% confidence intervals, using data from January 2000 to December 2025. Each window spans three consecutive trading days centered on the announcement day or the corresponding non-FOMC day. Each return path is normalized to zero at the first observation of the preceding trading day. The figure shows a positive pre-announcement drift, with a more pronounced increase on the announcement day before the release. In our sample, however, the pre-announcement increase is partially reversed later in the trading day, whereas they remain positive and relatively flat in \citet[Figure~1]{LUCCA2015}.

We bring a new perspective on the pre-FOMC announcement drift by examining the predictability of the intraday return path. We treat the cumulative excess return path before and after each announcement as a function-valued observation and ask whether variables observed in advance help predict this path. Our analysis extends the predictive regressions in \citet{LUCCA2015} by using the return curve itself as the outcome, rather than a single return measured over a prespecified window. Retaining variation within the window allows us to uncover predictive patterns that an end-of-window return or a period average may conceal. We also examine how predictive content varies across various subwindows  to assess which portions of the return path can be predicted using previously available information.  

\subsection{Return curves and predictor timing}\label{subsec_data}
We discuss how to represent cumulative intraday excess stock returns as a function-valued response. We align time around each scheduled FOMC announcement, using the data from the Federal Reserve. Our baseline analysis focuses on the announcement day to isolate intraday predictability from overnight price movements.  For each announcement day, we normalize time so that $s=0$, $s=1/2$, and $s=1$ correspond to the market open, announcement, and market close, respectively. Because announcement times vary across meetings, we rescale the pre- and post-announcement intervals separately. Therefore, the two halves of the normalized window  need not correspond to equal durations in clock time. 

  The cumulative excess log-return curve is defined as follows.
\begin{equation}
y_t(s)=100\left(\log\frac{I_t(s)}{I_t(0)}-\log B_t(s)\right),\qquad s\in[0,1], \label{eq_empirical_return_curve}
\end{equation}
where \(\tau_t(s)\) denotes the calendar time corresponding to \(s\), \(I_t(s):=I(\tau_t(s))\) is the value of the reconstructed SPY total-return index at that time, and \(B_t(s)\) is the gross risk-free growth factor from the beginning of the window to \(\tau_t(s)\). We construct the index from one-minute TAQ prices and CRSP daily returns; Section~\ref{app_return_construction} in the Supplementary Material shows how we adjust for dividends and calculate the risk-free growth factor.

We examine three versions of the return curve: the full-day curve $y_t(s)$ on $[0,1]$, the pre-announcement curve $y_t(s)$ on $[0,1/2]$, and the post-announcement curve $y_t(s)-y_t(1/2)$ on $[1/2,1]$. The post-announcement curve is rebased to zero at the announcement time to isolate subsequent returns and prevent predictability in the pre-announcement return level from carrying over mechanically.

We first consider several uncertainty measures as predictors of these return curves. This choice is motivated by explanations for the positive pre-FOMC drift that emphasize risk bearing and information acquisition. For example, \citet{LUCCA2015} discuss the reallocation of market risk as a possible explanation: some investors reduce their equity holdings ahead of announcements, while those absorbing this risk require compensation. In a model with heterogeneous beliefs, \citet{Cocoma2026} shows that investors optimally stop learning from costly signals as an announcement approaches, yielding a positive pre-announcement drift. Motivated by this literature, we use several measures of uncertainty, including the VIX, VIX9D, VVIX, and OVX indices from \href{https://www.cboe.com}{Cboe Global Markets}, as well as market-based monetary policy uncertainty (MPU) measures at different horizons published by the \href{https://www.frbsf.org/research-and-insights/data-and-indicators/market-based-monetary-policy-uncertainty/}{Federal Reserve Bank of San Francisco}. VIX and VIX9D measure expected volatility of S\&P 500 returns over the next 30 and 9 days, respectively. VVIX measures the expected volatility of the 30-day forward VIX, capturing uncertainty about future equity market volatility. OVX measures expected 30-day oil market volatility, providing a complementary indicator of energy market uncertainty. We also include the spread between 10-year and 3-month US Treasury yields to capture the slope of the yield curve. All these predictors are observed daily. The four volatility indices enter in logs; the MPU measures and yield spread enter in levels.

Lastly, we consider monthly financial and macroeconomic variables from the updated Goyal--Welch dataset. These variables have been widely studied as potential predictors of aggregate stock returns at monthly and longer horizons \citep[e.g.,][]{WelchGoyal2008,GoyalWelchZafirov2024}. We examine whether they also contain predictive information for intraday return paths around scheduled FOMC announcements.  These include stock market variance (SVAR), dividend payout ratio (DE) and book-to-market ratio (B/M), as well as net equity issuance (NTIS), the Treasury-bill rate (TBL), the long-term government bond yield (LTY), the term spread (TMS), the default yield spread (DFY), inflation (INFL), the long-term government bond return (LTR), and the default return spread (DFR).  The dividend payout ratio enters in logs, while the remaining monthly predictors enter in levels.  Existing studies, including those using IVX and EL methods, report limited evidence of monthly stock return predictability for several of these variables, notably the dividend payout ratio and the default yield spread \citep[e.g.,][]{Yang_et_al2021,DemetrescuGeorgievRodriguesTaylor2023,CaiChenHongTsvetanov2026}. We explore whether these variables help predict intraday return paths around FOMC announcements, potentially revealing predictive patterns obscured by aggregation to monthly or lower frequencies.

For each event, we use the most recent available daily predictor observation dated strictly before the start date of the return window. Monthly predictors are taken from the preceding calendar month, except for inflation, which is lagged by two calendar months to account for its publication delay.  The underlying data span January 2000 to December 2025, covering 207 scheduled FOMC announcements between February 2000 and December 2025. The effective sample size however varies across predictors because some series, such as OVX, become available only later in the sample. Results for the extended three-day window and the extended sample period are reported in Section~\ref{SupA2} of the Supplementary Material. The next section develops our procedure for testing whether lower-frequency scalar predictors contain predictive information about intraday return curves.

\section{Functional predictive regression}\label{sec_framework} 

\subsection{The regression and predictive hypotheses}\label{sec_model}
Let $t$ index observation windows, corresponding to FOMC announcement events in our application, and let $s\in[0,1]$ index normalized time within each window. For each predictor $x_{t}$, we consider
\begin{equation}
y_t(s)\,=\,\gamma(s)+\beta(s)x_{t-1}+\varepsilon_t(s),\qquad t=1,\ldots,T. \label{eq:outcome}
\end{equation}
Here $x_{t-1}$ is observed before the window begins,  $\gamma(\cdot)$ is an intercept function, and $\beta(\cdot)$ captures the predictive association between $x_{t-1}$ and $y_t(\cdot)$. The coefficient functions $\gamma$ and $\beta$ belong to $\mathcal H$, while $y_t$ and $\varepsilon_t$ are $\mathcal H$-valued random elements, where $\mathcal H=L^2[0,1]$ is the Hilbert space of square-integrable real-valued functions on $[0,1]$, equipped with the inner product $\langle f,g\rangle=\int_0^1 f(s)g(s)\,ds$ and squared norm $\Vert f\Vert^2=\langle f,f\rangle$.

Our main objective is to test whether the selected predictor has predictive content for any part of the return curve. Specifically, we test
\begin{equation}
H_0:\beta=0\quad\text{versus}\quad H_1:\beta\neq0, \label{eq:hypothesis:uniform}
\end{equation}
where equality is understood in $\mathcal H$. This global null in the above  requires the slope function to vanish almost everywhere on $[0,1]$, while allowing a nonzero baseline curve $\gamma$ that may capture the average pre-announcement drift. We test \eqref{eq:hypothesis:uniform} for the full-day curve and analogous hypotheses for the pre-announcement and rebased post-announcement curves in their respective $L^2$ spaces. These tests allow us to assess overall predictability and compare the evidence before and after the announcement.

The global test assesses whether $\beta=0$ in $\mathcal H$, but does not identify the particular features of the return path in which predictability arises. For example, the global null  may be rejected because the slope function is nonzero only near the end of the trading day. To examine specific features of predictability, we complement the global test with directional tests below.
 
For a prespecified nonzero function ${\notationrev{\varphi}}\in\mathcal H$, the corresponding scalar feature of $y_t$ satisfies
$
\langle y_t,{\notationrev{\varphi}}\rangle
=
\langle\gamma,{\notationrev{\varphi}}\rangle
+
\langle\beta,{\notationrev{\varphi}}\rangle x_{t-1}
+
\langle\varepsilon_t,{\notationrev{\varphi}}\rangle,$
leading to the directional hypothesis
\begin{equation}
H_0^{\notationrev{\varphi}}:\langle\beta,{\notationrev{\varphi}}\rangle=0
\quad\text{versus}\quad
H_1^{\notationrev{\varphi}}:\langle\beta,{\notationrev{\varphi}}\rangle\neq0.
\label{eq:hypothesis:inner}
\end{equation}
For example, for an interval \(I\subseteq[0,1]\) of positive length, \({\notationrev{\varphi}}_I(s)=1\{s\in I\}/|I|\) selects the average of \(\beta\) over \(I\). Testing \(H_0^{{\notationrev{\varphi}}_I}\) therefore assesses whether \(x_{t-1}\) has predictive content for the average level of the return curve over $I$. Even when $I$ coincides with the pre- or post-announcement interval, this directional null differs from the global null in \eqref{eq:hypothesis:uniform} for the corresponding curve because  $\beta$ can average to zero without vanishing almost everywhere on~$I$.
 
Since the inner product $\langle y_t,{\notationrev{\varphi}}\rangle$ is scalar, $H_0^{\notationrev{\varphi}}$ can also be tested using existing methods for scalar predictive regressions \citep[e.g.,][]{YangLongPengCai2020,KostakisMagdalinosStamatogiannis2015,CaiChenHongTsvetanov2026}. Our procedure nevertheless uses the full curve to construct directional tests, allowing us to exploit functional structure beyond the scalar projection; see Section~\ref{subsec_applied_directional} for details.  

\subsection{Predictor dynamics and innovations}\label{subsec_predictor_dgp}
 To accommodate a broad range of predictor persistence, we let
\begin{equation}
x_t\,=\,\mu_x+x_t^0,\qquad x_t^0=\rho_Tx_{t-1}^0+u_{x,t}, \label{eq:predictor}
\end{equation}
where $\mu_x\in\mathbb R$ is an unknown fixed level and $u_{x,t}$ is a scalar innovation. In our application, predictors are sampled across announcements, so \(t\) indexes the event sequence rather than intraday trading time. We consider the following persistence regimes:
\begin{assumption}[Persistence]
\label{assumloc}
The autoregressive coefficient in \eqref{eq:predictor} is given by $\rho_T=1+c_xT^{-a}$ for some constant $c_x$ and $a\in[0,1]$. The predictor $x_t$ satisfies one of the following regimes: \begin{enumerate*}
    \item[(SP)]  \makeatletter \def\@currentlabel{(SP)} \makeatother  $|1+c_x|<1$ and $a=0$;\label{ass_stationary}
    \item[(MI)] \makeatletter \def\@currentlabel{(MI)} \makeatother $c_x<0$ and $0<a<1$;\label{assumloc_mild}
    \item[(NI)] \makeatletter \def\@currentlabel{(NI)} \makeatother $c_x\neq0$ and $a=1$;\label{assumloc_nearunit}
    \item[(EI)] \makeatletter \def\@currentlabel{(EI)} \makeatother $c_x=0$ and $a=1$;\label{assumloc_unit}
    \item[(ME)] \makeatletter \def\@currentlabel{(ME)} \makeatother  $c_x>0$ and $0<a<1$. \label{assumloc_milde}
\end{enumerate*}
\end{assumption}
The five cases correspond to stationary~\ref{ass_stationary}, mildly integrated~\ref{assumloc_mild}, nearly integrated~\ref{assumloc_nearunit}, exactly integrated~\ref{assumloc_unit}, and mildly explosive~\ref{assumloc_milde} predictors. The test to be discussed does not require selecting a regime in advance. Equivalently, \eqref{eq:predictor} gives $x_t=\mu_x(1-\rho_T)+\rho_Tx_{t-1}+u_{x,t}$, so the intercept in the autoregressive equation for $x_t$ is $\mu_x(1-\rho_T)$. Thus, the specification allows an unknown level; a fixed nonzero autoregressive intercept as $\rho_T\to1$ is a different drift specification, excluded from the model used for the unknown-intercept results.\par

 Embedded endogeneity arises when the predictor innovation $u_{x,t}$ is contemporaneously correlated with the response error $\varepsilon_t$ \citep{Stambaugh1999,Phillips2015, phillips2016}. Following the literature, we  represent this association by
\begin{equation}
\varepsilon_t\,=\,\psi_\varepsilon u_{x,t}+\zeta_t,
\label{eq_endogeneity_dgp}
\end{equation}
where $\psi_\varepsilon\in\mathcal H$ is a coefficient function and $\mathfrak F_{t-1}=\sigma(\{u_{x,r},\zeta_r\}_{r\leq t-1})$.  Throughout, we suppose $x_0 = O_p(1)$ is $\mathfrak F_{0}$-measurable as in  \citet{Phillips2015} and \citet{DemetrescuGeorgievRodriguesTaylor2023}.  $\psi_\varepsilon(s)$ captures the degree of contemporaneous endogeneity at each point $s$ of the response curve. We assume that $u_{x,t}$ and $\zeta_t$ have conditional mean zero given $\mathfrak{F}_{t-1}$ and that $\mathbb{E}[u_{x,t}\zeta_t|\mathfrak{F}_{t-1}]=0$,  
which enables us to interpret $\psi_{\varepsilon}$ as the coefficient of the conditional linear projection of $\varepsilon_t$ on $u_{x,t}$. 
 
Assumption~\ref{ass_mds} of the Supplementary Material states the conditions on \(\varepsilon_t\). Let \(\Lambda_{\varepsilon,t}\) denote the conditional covariance operator of \(\varepsilon_t\) given \(\mathfrak F_{t-1}\) and \(\Lambda_\varepsilon\) its unconditional covariance operator. For any \(h\in\mathcal H\) and almost every \(s'\in[0,1]\), \((\Lambda_\varepsilon h)(s')=\int_0^1 \mathbb E[\varepsilon_t(s)\varepsilon_t(s')]h(s)\,ds\). Equivalently, \(\Lambda_{\varepsilon,t}=\mathbb E[\varepsilon_t\otimes\varepsilon_t\mid\mathfrak F_{t-1}]\) and \(\Lambda_\varepsilon=\mathbb E[\varepsilon_t\otimes\varepsilon_t]\), where the tensor product is defined by \((f\otimes g)h=\langle f,h\rangle g\) for \(f,g,h\in\mathcal H\).

\section{Functional empirical likelihood and test construction}\label{sec_tests}

This section introduces our testing procedure for the model in Section~\ref{sec_framework}, allowing for an unknown degree of predictor persistence and contemporaneous dependence between predictor and response innovations. We explain why the quadratic expansion of scalar EL does not extend directly to our setting and how regularization addresses the resulting inverse problem.

\subsection{Empirical likelihood and the functional inverse problem}\label{subsec_why_el}
To motivate our functional framework, consider the scalar predictive regression $y_t=\gamma+\beta x_{t-1}+\varepsilon_t$ with $\gamma$ known. Following \citet{ZhuCaiPeng2014}, define the weighted score $z_t=(y_t-\gamma)\omega(x_{t-1})$ for testing $H_0:\beta=0$, where $\omega(x)=x/\sqrt{1+x^2}$. This weight controls the contribution of potentially diverging predictors under nonstationarity \citep{Ling2005,CaiChenHongTsvetanov2026}.

The EL ratio $L_T(0)$ is obtained by maximizing $\prod_{t=1}^T(T\pi_t)$ subject to $\pi_t\geq0$, $\sum_{t=1}^T\pi_t=1$, and $\sum_{t=1}^T\pi_tz_t=0$. Under suitable regularity conditions, the log EL ratio admits the quadratic expansion
\begin{equation}
-2\log L_T(0)
=
\frac{ \left(\sum_{t=1}^Tz_t\right)^2}{\sum_{t=1}^Tz_t^2}
+o_p(1).
\label{eq_el_scalar_motivation}
\end{equation}
 \citet[Theorem~1]{CaiChenHongTsvetanov2026} show that $-2\log L_T(0)$ converges in distribution to $\chi_1^2$ under the null in each of the five persistence regimes.

Our test builds on \eqref{eq_el_scalar_motivation}, but extending its normalization to the function-valued counterpart of $z_t$ replaces the scalar denominator in \eqref{eq_el_scalar_motivation} with a second-moment operator that generally has no bounded inverse on $\mathcal H$. The EL construction thus introduces an inverse problem, although the regression model \eqref{eq:outcome} itself involves none. We regularize this inverse and apply \textit{Stein-like} shrinkage of the resulting weighting operator toward the identity.

For ease of exposition, we continue to treat $\gamma$ as known throughout this subsection. Define $\xi_t=(y_t-\gamma)\omega(x_{t-1})$, $\widehat\mu_\xi=T^{-1}\sum_t\xi_t$, and $\widehat{\mathcal C}_\xi=T^{-1}\sum_t\xi_t\otimes\xi_t$. For any bounded linear operator $\mathcal K$ that is injective on $\spn\{\xi_1,\ldots,\xi_T\}$, the functional EL constraint $\sum_t\pi_t\xi_t=0$ is equivalent to $\sum_t\pi_t\mathcal K\xi_t=0$. With $\mathcal K^\ast$ denoting the adjoint of $\mathcal K$, linearizing the first-order condition for the dual multiplier $\vartheta\in\mathcal H$ associated with the transformed constraint formally gives
\begin{equation}
\mathcal K\widehat{\mathcal C}_\xi\mathcal K^\ast\vartheta
=
\mathcal K\widehat\mu_\xi;
\label{eq_el_functional_inverse}
\end{equation}
see Section~\ref{sec:el:uniform} of the Supplementary Material for details. Setting $\mathcal K=\mathcal I$, the identity operator, reduces \eqref{eq_el_functional_inverse} to $\widehat{\mathcal C}_\xi\vartheta=\widehat\mu_\xi$ and  suggests $T\langle\widehat{\mathcal C}_\xi^{-1}\widehat\mu_\xi,\widehat\mu_\xi\rangle$ as the functional analogue of \eqref{eq_el_scalar_motivation}. However, the sample covariance operator \(\widehat{C}_{\xi}\) has finite rank and is therefore not invertible on the infinite-dimensional space \(\mathcal H\). Even if the corresponding population covariance operator is injective, its trace-class property implies that its eigenvalues tend to zero, rendering its inverse unbounded on its range (see, e.g., \citealp{kress1999linear}).  The quadratic EL construction therefore requires regularization in the functional setting.

We address this issue by using a regularized inverse to construct the test statistic in Section~\ref{subsec_applied_tests} (see also Section~\ref{app_PLR_construction} of the Supplementary Material for further discussion). Before doing so, we account for the unknown intercept and endogeneity in Section~\ref{subsec_applied_score}.

\subsection{Unknown intercepts and the endogeneity adjustment}\label{subsec_applied_score}
 The intercept $\gamma$ is generally unknown in practice and must be accounted for in inference on $\beta$. We address this issue by centering the predictor weights, thereby eliminating the contribution of $\gamma$. Specifically, let $h_t^c=\omega(x_{t-1})-\bar\omega_T$, where $\bar\omega_T=T^{-1}\sum_t\omega(x_{t-1})$. Define the dispersion of the centered weights and the normalized weighted sum as
\begin{equation}
Q_T:=\sum_{t=1}^T(h_t^c)^2,\qquad
G_T:=Q_T^{-1/2}\sum_{t=1}^Th_t^cy_t.
\label{eq_applied_score}
\end{equation}
Here $G_T$ plays the role of the normalized weighted sum $\sqrt{T}\widehat\mu_\xi$ in Section~\ref{subsec_why_el}.  
Since $\sum_t h_t^c=0$, centering eliminates the influence of the unknown intercept $\gamma$ from $G_T$.

Centering, however, makes each $h_t^c$ depend on the entire predictor sample through $\bar\omega_T$. When $\varepsilon_t$ and $u_{x,t}$ are contemporaneously correlated, this dependence can affect the first-order null distribution of the normalized weighted sum under certain nonstationary regimes, as reported by \citet[Theorem 3]{CaiChenHongTsvetanov2026} in the scalar setting.

For functional responses, we can remove this endogeneity component by projecting out the corresponding  direction. Specifically, under $H_0$, substituting \eqref{eq_endogeneity_dgp} into \eqref{eq_applied_score} gives
\begin{equation}
\begin{aligned}
G_T
&=Q_T^{-1/2}\sum_{t=1}^T h_t^c\varepsilon_t
=\psi_\varepsilon V_T+Z_T,\quad V_T
:=Q_T^{-1/2}\sum_{t=1}^T h_t^c u_{x,t},
\quad
Z_T:=Q_T^{-1/2}\sum_{t=1}^T h_t^c\zeta_t.
\end{aligned}
\label{eq_score_decomposition}
\end{equation}
The term $V_T$ need not have a persistence-invariant Gaussian limit. Since $\psi_\varepsilon V_T$ lies in $\spn\{\psi_\varepsilon\}$, projecting onto the orthogonal complement of this span eliminates the endogeneity component from $G_T$. For $\psi_\varepsilon\neq0$, define
\[
P:=\mathcal{I}
-\frac{\psi_\varepsilon\otimes\psi_\varepsilon}
{\lVert\psi_\varepsilon\rVert^2},
\]
so that $P\psi_\varepsilon=0$ and $PG_T=PZ_T$. The projected innovation $P\varepsilon_t=P\zeta_t$ is conditionally uncorrelated with $u_{x,t}$. Therefore, the test statistic based on $PG_T$, equivalently  $PZ_T$, is unaffected by the endogeneity component $\psi_\varepsilon V_T$.

In practice, the population projection $P$ is unknown and must be replaced by its sample counterpart. Let $\widehat{\varepsilon}_{t,\mathrm{OLS}}$ and $\widehat{u}_{x,t}$ denote the OLS residuals from the corresponding regression models. We estimate the endogeneity coefficient and construct the sample projections as
\begin{equation}
\widehat{\psi}_\varepsilon
:=\frac{\sum_t\widehat{u}_{x,t}\widehat{\varepsilon}_{t,\mathrm{OLS}}}
{\sum_t\widehat{u}_{x,t}^2},
\qquad
\widehat{P}
:=\mathcal{I}
-\frac{\widehat{\psi}_\varepsilon\otimes\widehat{\psi}_\varepsilon}
{\lVert\widehat{\psi}_\varepsilon\rVert^2}.
\label{eq_P_hat}
\end{equation}
Our test statistic is based on the projected weighted sum
\begin{equation}
G_T^P
:=\widehat{P}G_T
=G_T-\widehat{\psi}_\varepsilon
\frac{\langle G_T,\widehat{\psi}_\varepsilon\rangle}
{\lVert\widehat{\psi}_\varepsilon\rVert^2}.
\label{eq_applied_projected_score}
\end{equation} 
Lemma~\ref{lem_psi_rate} in the Supplementary Material establishes the consistency of $\widehat{P}$ for $P$. As shown in Section~\ref{app_proof_centered} in the Supplementary Material, this replacement preserves the persistence-invariant Gaussian limit under $H_0$.

Projecting out the endogeneity component distinguishes our approach from that of \cite{CaiChenHongTsvetanov2026}. For a scalar response with nonzero endogeneity, the endogeneity direction spans the entire response space, so $P=0$ and the projected score is identically zero. For a functional response, however, projection removes the endogeneity component while retaining any predictive signal in directions orthogonal to $\psi_\varepsilon$. A limitation of the projection approach is that it also removes any predictive signal aligned with $\psi_\varepsilon$. Accordingly, our consistency result applies to fixed alternatives satisfying $P\beta\neq0$ and excludes alternatives of the form $\beta=c\psi_\varepsilon$ for some nonzero $c\in\mathbb{R}$. This limitation is less restrictive than it may appear, as the excluded alternatives lie in a one-dimensional subspace of the infinite-dimensional response space. Moreover, the simulation results in Section~\ref{sec_simulation} of the Supplementary Material show that the proposed  tests can retain substantial power even when the slope function is closely aligned with the endogeneity direction.

\begin{remark}[Projection versus innovation purging]\label{rem:augment} 
An alternative to the projection method is to subtract $\widehat\psi_\varepsilon\widehat u_{x,t}$ from the response, as in the purging experiments of \citet[Remark 11 and Section IA.2]{CaiChenHongTsvetanov2026}; see also \citet{AmihudHurvich2004} for a related augmented regression approach. Under near integration, however, such approaches can leave a first-order term due to autoregressive estimation, with a null limit depending on $c_x$, whereas projection removes the corresponding response direction without estimating or bias-correcting that coefficient. Therefore, we do not pursue it in the current manuscript.
\end{remark}

\subsection{Regularized statistics and Stein-type stabilization}\label{subsec_applied_tests}

This section constructs test statistics from $G_T^P$ in \eqref{eq_applied_projected_score} using a common family of weighting operators. We use $k=\TikhIdx$ for Tikhonov weighting and $k=\RidgeIdx$ for ridge weighting. For any bounded nonnegative self-adjoint operator $C$, fixed $\alpha>0$, $\varpi\in[0,1]$, and $k\in\{\TikhIdx,\RidgeIdx\}$, define
\begin{equation}
\begin{alignedat}{2}
&\widetilde{\ST}_k(\varpi;C)
:=\langle R_{k,\alpha,\varpi}(C)G_T^P,G_T^P\rangle,
\qquad
&&R_{k,\alpha,\varpi}(C)
:=(1-\varpi)\mathcal{I}+\varpi A_{k,\alpha}(C),\\
&A_{\TikhIdx,\alpha}(C)
:=(C^2+\alpha\mathcal{I})^{-1}C,
\qquad
&&A_{\RidgeIdx,\alpha}(C):=(C+\alpha\mathcal{I})^{-1}.
\end{alignedat}
\label{eq_weighting_operator}
\end{equation}
Our \emph{Stein-type} test statistics use the weighting operator \(R_{k,\alpha,\varpi}(C)\), obtained by shrinking the regularized weighting operator \(A_{k,\alpha}(C)\) toward the identity in the spirit of \citet{JamesStein1961}.  A similar choice of shrinkage target appears in the covariance estimator of \citet{LedoitWolf2004}. The parameter $\alpha$ regularizes the inverse weighting, while $1-\varpi$ determines the degree of shrinkage toward the identity. We first describe the two endpoint choices of $\varpi$ and then explain the stabilizing role of their combination.

At $\varpi=0$, $R_{k,\alpha,0}(C)=\mathcal{I}$ for every $C$, independently of $k$ and $\alpha$. Suppressing $k$ at this endpoint, we obtain the norm statistic
\begin{equation}
\widetilde{\ST}(0)
:=\widetilde{\ST}_k(0;C)
=\lVert G_T^P\rVert^2
=\int_0^1\{G_T^P(s)\}^2\,ds.
\label{eq_applied_FM}
\end{equation}
It assigns equal weight to all directions in $\ran\widehat{P}$ and requires neither covariance inversion nor a regularization parameter.

At $\varpi=1$, the identity contribution disappears. Evaluating the remaining weighting operator at the projected empirical second moment gives
\begin{equation}
\widetilde{\ST}_k(1)
:=\widetilde{\ST}_k(1;\widehat{\Sigma}_P)
=\langle A_{k,\alpha}(\widehat{\Sigma}_P)G_T^P,G_T^P\rangle,
\quad k\in\{\TikhIdx,\RidgeIdx\},
\label{eq_applied_PLR}
\end{equation}
where \(\widehat{\Sigma}_P:=\widehat{P}\widehat{\Sigma}\widehat{P}\), \(\widehat{\Sigma}:=Q_T^{-1}\sum_{t=1}^{T}(h_t^c)^2e_t\otimes e_t\), and \(e_t=y_t-\widetilde{\gamma}\) is the residual formed under \(H_0\). Here, \(\widetilde{\gamma}\) is a first-step intercept estimator that is consistent under \(H_0\), such as the unrestricted OLS intercept or the sample mean of \(y_t\). More generally, we write $\widetilde{\ST}_k(\varpi):=\widetilde{\ST}_k(\varpi;\widehat{\Sigma}_P)$.

The statistics in \eqref{eq_applied_PLR} address the inverse problem discussed in Section~\ref{subsec_why_el} through a penalized quadratic approximation to the EL dual. Specifically, let $m_t:=\sqrt{T/Q_T}\,h_t^c\widehat{P}e_t$. Although $\widehat{\Sigma}_P^{1/2}m_t$ and $m_t$ yield equivalent EL constraints, imposing the same quadratic penalty on their respective multipliers leads to two distinct statistics, $\widetilde{\ST}_{\TikhIdx}(1)$ and $\widetilde{\ST}_{\RidgeIdx}(1)$, respectively. The detailed derivation is given in   Sections~\ref{sec:el:uniform}--\ref{app_PLR_construction} of the Supplementary Material.

The use of $\widehat{\Sigma}_P$, however, introduces an additional complication under alternatives. Under $H_0$, $\widehat{\Sigma}_P$ consistently estimates the covariance operator of the projected-score limit. Under alternatives, this approximation need not hold, since for $s\in [0,1]$
\[
e_t(s)=\beta(s) x_{t-1}+\varepsilon_t(s)+\gamma(s)-\widetilde{\gamma}(s).
\]
The predictive signal thus enters both $G_T^P$ and $\widehat{\Sigma}_P$. The same signal that increases the magnitude of \(G_T^P\) can also inflate the weighted second moment of \(\widehat{P}e_t\) in the direction of \(\widehat{P}\beta\), potentially driving the weight assigned to that direction toward zero. Consequently, divergence of \(\lVert G_T^P\rVert\) alone does not establish divergence of \(\widetilde{\ST}_k(1)\).

This observation motivates the Stein-type construction in \eqref{eq_weighting_operator}. By retaining a positive contribution from the norm statistic, we can incorporate covariance information while preserving the divergence property of the norm statistic under alternatives. Since $A_{k,\alpha}(\widehat{\Sigma}_P)$ is nonnegative,
\begin{equation}
\widetilde{\ST}_k(\varpi)
=\varpi\widetilde{\ST}_k(1)+(1-\varpi)\widetilde{\ST}(0)
\geq(1-\varpi)\lVert G_T^P\rVert^2.
\label{eq_applied_stabilization_floor}
\end{equation}
For fixed $\varpi<1$, this lower bound ensures divergence whenever $\lVert G_T^P\rVert\to_p\infty$, irrespective of the behavior of $\widehat{\Sigma}_P$ under the alternative. In Section~\ref{sec_asymptotic_properties}, we use this property to establish consistency against every fixed alternative satisfying $P\beta\neq0$.

For an eigenvalue $\lambda$ of $\widehat{\Sigma}_P$, the Tikhonov and ridge weights are $\lambda/(\lambda^2+\alpha)$ and $1/(\lambda+\alpha)$, respectively. These approach $0$ and $1/\alpha$ as $\lambda\to0$. Thus, Tikhonov weighting suppresses directions associated with small eigenvalues, whereas ridge weighting retains a positive weight in those directions. Both weights vanish as $\lambda\to\infty$, illustrating the attenuation that motivates the Stein-type construction. The relative performance of the two statistics may therefore depend on the direction of the predictive signal.

\subsection{Feasible critical values}\label{subsec_feasible_critical_values}\label{subsec_applied_implementation}

We obtain feasible critical values for $\widetilde{\ST}_k(\varpi)$ by approximating its limiting distribution under $H_0$. To this end, we construct the covariance estimator using the unrestricted OLS residuals $\widehat{\varepsilon}_{t,\mathrm{OLS}}$  in Section~\ref{subsec_applied_score},
\begin{equation}
\widehat{\Lambda}_\varepsilon^{\mathrm{OLS}}
:=\frac{1}{T}\sum_{t=1}^T
\widehat{\varepsilon}_{t,\mathrm{OLS}}\otimes
\widehat{\varepsilon}_{t,\mathrm{OLS}}.
\label{eq_OLS_covariance_def}
\end{equation}
Under $H_0$, both $\widehat{\Sigma}_P$ in Section~\ref{subsec_applied_tests} and $\widehat{P}\widehat{\Lambda}_\varepsilon^{\mathrm{OLS}}\widehat{P}$ consistently estimate $\Sigma_P:=P\Lambda_\varepsilon P$. The distinction between the two estimators becomes crucial under alternatives, as discussed below.

Let $\widehat{\lambda}_j^P$ and $\lambda_j^P$ denote the eigenvalues of $\widehat{P}\widehat{\Lambda}_\varepsilon^{\mathrm{OLS}}\widehat{P}$ and $\Sigma_P$, respectively, arranged in nonincreasing order. Under $H_0$ and the conditions stated in Section~\ref{sec_asymptotic_properties}, we establish that
\[
\widetilde{\ST}_k(\varpi)
\to_d\sum_{j\geq1}w_{k,\alpha,\varpi}(\lambda_j^P)\varkappa_j^2,
\]
where the $\varkappa_j$ are independent standard normal random variables and  for $r\geq0$,
\begin{equation}
w_{k,\alpha,\varpi}(r)
:=\varpi\left\{
\frac{r^2}{r^2+\alpha}1\{k=\TikhIdx\}
+\frac{r}{r+\alpha}1\{k=\RidgeIdx\}
\right\}+(1-\varpi)r.
\label{eq_wk_def}
\end{equation}  For each \(k\), the limiting distribution is common to all five persistence regimes but depends on \(\alpha\), \(\varpi\), and the eigenvalues of \(\Sigma_P\). Since these eigenvalues are unknown, we cannot evaluate it directly in practice. Instead, we approximate the limiting distribution using a finite number of estimated eigenvalues (see, e.g., \citealp{SeongSeo2025}). Specifically, for a positive integer truncation level $J_T$, we approximate the limiting distribution by the conditional distribution of
\begin{equation}
\widehat{\mathcal Q}_{k,T}^P
:=\sum_{j=1}^{J_T}
w_{k,\alpha,\varpi}(\widehat{\lambda}_j^P)\varkappa_j^2,
\qquad \varkappa_j\sim_{iid}N(0,1),
\label{eq_plugin_reference}
\end{equation}
where the $\varkappa_j$ are generated independently of the data. Conditional on the data, simulating $\widehat{\mathcal Q}_{k,T}^P$ yields the critical values and $p$-values. At significance level $a_0$, we reject $H_0$ whenever $\widetilde{\ST}_k(\varpi)$ exceeds the conditional $(1-a_0)$-quantile of $\widehat{\mathcal Q}_{k,T}^P$, denoted by $\widehat{q}_{1-a_0}^P$. The spectral truncation applies only to the approximation of the reference distribution and imposes no dimension reduction on the test statistic itself. Corollary~\ref{cor_unif_dist} specifies the conditions on $J_T$ and establishes the asymptotic validity of this procedure.

The use of unrestricted OLS residuals in \eqref{eq_OLS_covariance_def} is important for consistency. Unlike the residuals used to construct $\widehat{\Sigma}_P$, these residuals account for the predictive component $\beta(\cdot)x_{t-1}$. Consequently, $\widehat{\Lambda}_\varepsilon^{\mathrm{OLS}}$ remains consistent for $\Lambda_\varepsilon$ under fixed alternatives, even when $\widehat{\Sigma}_P$ diverges. As shown in Section~\ref{sec_asymptotic_properties}, this ensures that $\widehat{q}_{1-a_0}^P=O_p(1)$ under fixed alternatives. Together with the divergence of $\lVert G_T^P\rVert$ and the lower bound in \eqref{eq_applied_stabilization_floor}, this establishes consistency of the feasible test against every fixed alternative satisfying $P\beta\neq0$ for any fixed $\varpi<1$.

\subsection{Directional inference and interpretation}\label{subsec_applied_directional}

Finally, we consider predictability in a prespecified direction $\varphi\in\mathcal{H}\setminus\{0\}$. As noted in Section~\ref{sec_model}, taking the inner product of the functional response with $\varphi$ yields a scalar predictive regression for $\langle y_t,\varphi\rangle$. Conventional methods for scalar predictive regressions can therefore be applied to test $H_0^\varphi:\langle\beta,\varphi\rangle=0$ under their respective assumptions \citep{CampbellYogo2006,KostakisMagdalinosStamatogiannis2015,phillips2016,CaiChenHongTsvetanov2026}.

Our functional framework offers a novel approach to directional inference, particularly when the intercept is unknown and endogeneity complicates conventional  inference; see, e.g., \citet[Theorem~3 and Remark~5]{CaiChenHongTsvetanov2026}. Observing the entire response curve allows us to estimate the direction $\psi_\varepsilon$ along which endogeneity arises and project out the corresponding component before evaluating the response in the direction $\varphi$. Specifically, for $\psi_\varepsilon\neq0$,
\[
\langle Py_t,\varphi\rangle
=\langle y_t,\varphi\rangle
-\frac{\langle\psi_\varepsilon,\varphi\rangle}
{\lVert\psi_\varepsilon\rVert^2}
\langle y_t,\psi_\varepsilon\rangle.
\]
This adjustment exploits information about the response along $\psi_\varepsilon$ that is generally unavailable when only the scalar summary $\langle y_t,\varphi\rangle$ is used. In the interval-average example, where $\varphi(s)=1\{s\in I\}/|I|$, observations outside $I$ can therefore contribute to removing the endogeneity component.

The resulting procedure provides a directional test of the global null of no predictability, retaining the predictive signal $\langle P\beta,\varphi\rangle$. Specifically, define the feasible directional norm statistic
\begin{equation}
\mathcal{T}_{\varphi,P}
:=\frac{\langle\widehat{P}G_T,\varphi\rangle^2}
{\langle\widehat{P}\widehat{\Lambda}_\varepsilon^{\mathrm{OLS}}
\widehat{P}\varphi,\varphi\rangle},
\label{eq_applied_directional_statistic}
\end{equation}
whenever the denominator is positive. We also consider a Stein-like directional test, whose construction and studentization are detailed in Section~\ref{app_directional_definitions} of the Supplementary Material.

Under the global null $\beta=0$ and the maintained conditions, all studentized projected directional statistics, including the Stein-type variants, have a common $\chi_1^2$ limit across the five persistence regimes in Assumption~\ref{assumloc}, provided that $P\varphi\neq0$.
Corollary~\ref{cor_projected_directional} in Section~\ref{sec_asymptotic_properties} establishes this result for $\mathcal{T}_{\varphi,P}$ and shows that the corresponding test is consistent against fixed alternatives satisfying $\langle P\beta,\varphi\rangle\neq0$. The studentized Stein-type tests share this consistency property for fixed $\varpi<1$. 

\begin{remark}[Interpretation and inference on the original directional coefficient]\label{rem_directional_original_null}
For $\psi_\varepsilon\neq0$, the original and projected directional coefficients satisfy
\begin{equation}
\langle P\beta,\varphi\rangle
=\langle\beta,\varphi\rangle
-\frac{\langle\beta,\psi_\varepsilon\rangle
\langle\psi_\varepsilon,\varphi\rangle}
{\lVert\psi_\varepsilon\rVert^2}.
\label{eq_directional_contrast_relation}
\end{equation}
For instance, when $\varphi=\varphi_I$, the original coefficient $\langle\beta,\varphi_I\rangle$ is the average of $\beta(s)$ over $I$, whereas the projected coefficient $\langle P\beta,\varphi_I\rangle$ may also depend on the values of $\beta(s)$ outside the interval $I$ through $\langle\beta,\psi_\varepsilon\rangle$. Thus, a rejection provides evidence against the global null of no predictability but does not necessarily imply that the average of $\beta(s)$ over $I$ is nonzero. The original and projected coefficients coincide whenever $P\beta=\beta$ or $\langle\psi_\varepsilon,\varphi\rangle=0$. Even in these cases, however, predictor persistence can amplify the effect of estimating $P$ on the directional score when $\beta\neq0$. Consequently, the $\chi_1^2$ limit established under the global null need not hold under the weaker restriction $\langle P\beta,\varphi\rangle=0$.

For inference on $H_0^\varphi:\langle\beta,\varphi\rangle=0$, Corollary~\ref{cor_linear_predictability} in the Supplementary Material establishes a $\chi_1^2$ limit for the studentized directional statistics constructed without estimating $P$. Under the conditions therein, this result holds regardless of the degree of persistence of $x_t$, provided that $\langle\psi_\varepsilon,\varphi\rangle=0$. In regimes~\ref{ass_stationary} and~\ref{assumloc_mild}, even this condition is unnecessary.    Section \ref{sec_simulation} in the Supplementary Material reports Monte Carlo evidence on how predictor persistence, regularization, and signal direction affect the finite-sample performance of our tests.
\end{remark}

\section{Empirical evidence}\label{sec_empirical_results}
This section presents the empirical results using the tests developed in Section~\ref{sec_tests}. We first report evidence of global predictability in announcement-day return curves and then use the directional tests to further investigate the nature of this predictability.
\subsection{Global predictability and the pre-FOMC announcement drift}\label{subsec_test_results}

Recall from Section~\ref{sec_application} that cumulative excess stock returns tend to increase ahead of scheduled FOMC announcements and subsequently reverse, as illustrated in Figure~\ref{fig:fomc-non-fomc}. While this pattern describes the average behavior of returns around FOMC announcements, identifying variables associated with the accumulation of returns before the announcement may shed light on the economic forces underlying the pre-FOMC drift.

To investigate this question, we fit each predictor separately and apply the global tests to the full announcement-day, pre-announcement, and post-announcement return curves. For the Stein-type statistics $\widetilde{\ST}_k(\varpi)$, we set $\varpi=0.5$ and $\alpha_\TikhIdx=0.05$ and $\alpha_\RidgeIdx = \sqrt{0.05}$ for Tikhonov and ridge regularization, respectively. As a benchmark, we consider the special case $\varpi=0$, which yields the norm statistic $\widetilde{\ST}(0)$. Critical values are computed using 5,000 Monte Carlo draws following the procedure in Section~\ref{subsec_feasible_critical_values}.

\begin{table}[h!]
\centering
\caption{Global p-values for SPY excess returns: announcement day window  }\label{tab_global_1day_window}
\scriptsize
\setlength{\tabcolsep}{4pt}
\renewcommand{\arraystretch}{0.6}
\resizebox{\ifdim\width>\linewidth\linewidth\else\width\fi}{!}{%
\begin{tabular}{lcccccccccc}
\toprule  
Test & DE & B/M & NTIS & TBL & LTY & TMS & 10y-3m & DFY & INFL & LTR \\
\midrule
\multicolumn{11}{c}{\textit{Full curve}} \\
$\widetilde{S}(0)$ & \textbf{0.0002} & \textbf{0.0366} & \textbf{0.0070} & 0.0756 & \textbf{0.0006} & 0.0838 & 0.0668 & \textbf{0.0000} & 0.4464 & 0.1472 \\
$\widetilde{S}_{\mathsf{T}}(0.5)$ & \textbf{0.0000} & \textbf{0.0268} & \textbf{0.0070} & 0.0718 & \textbf{0.0004} & 0.0854 & 0.0704 & \textbf{0.0000} & 0.5296 & 0.0950 \\
$\widetilde{S}_{\mathsf{R}}(0.5)$ & \textbf{0.0002} & 0.0516 & \textbf{0.0196} & 0.0782 & \textbf{0.0006} & 0.0832 & 0.0636 & \textbf{0.0000} & 0.4246 & 0.1728 \\
\addlinespace[0.3em]
\multicolumn{11}{c}{\textit{Pre-announcement curve}} \\
$\widetilde{S}(0)$ & \textbf{0.0004} & 0.9022 & \textbf{0.0240} & 0.4948 & \textbf{0.0008} & 0.2800 & 0.3618 & \textbf{0.0004} & 0.1108 & 0.3930 \\
$\widetilde{S}_{\mathsf{T}}(0.5)$ & \textbf{0.0000} & 0.8928 & \textbf{0.0198} & 0.5132 & \textbf{0.0008} & 0.2478 & 0.3214 & \textbf{0.0000} & 0.0884 & 0.3718 \\
$\widetilde{S}_{\mathsf{R}}(0.5)$ & \textbf{0.0018} & 0.9044 & 0.0510 & 0.4908 & \textbf{0.0008} & 0.2962 & 0.3796 & \textbf{0.0006} & 0.1152 & 0.3986 \\
\addlinespace[0.3em]
\multicolumn{11}{c}{\textit{Post-announcement curve}} \\
$\widetilde{S}(0)$ & 0.0658 & 0.1836 & 0.1250 & \textbf{0.0486} & 0.2680 & 0.2540 & 0.1508 & 0.0554 & 0.5986 & 0.1772 \\
$\widetilde{S}_{\mathsf{T}}(0.5)$ & \textbf{0.0394} & 0.1818 & 0.1298 & 0.0504 & 0.3490 & 0.2622 & 0.1616 & 0.0986 & 0.5878 & 0.2304 \\
$\widetilde{S}_{\mathsf{R}}(0.5)$ & 0.1560 & 0.1892 & 0.1226 & 0.0504 & 0.2370 & 0.2420 & 0.1370 & 0.1318 & 0.6000 & 0.2064 \\
\addlinespace[0.3em]\midrule
$T$ & 207 & 207 & 207 & 207 & 207 & 207 & 207 & 207 & 207 & 207 \\
\midrule
Test & DFR & SVAR & log VIX & log VIX9D & log VVIX & log OVX & MPU 6m & MPU 12m & MPU 18m & MPU 24m \\
\midrule
\multicolumn{11}{c}{\textit{Full curve}} \\
$\widetilde{S}(0)$ & 0.2754 & 0.4926 & 0.0906 & 0.1850 & 0.0652 & 0.0638 & \textbf{0.0294} & \textbf{0.0102} & \textbf{0.0018} & \textbf{0.0004} \\
$\widetilde{S}_{\mathsf{T}}(0.5)$ & 0.3106 & 0.5476 & 0.1540 & 0.2586 & 0.0886 & 0.0630 & 0.0648 & \textbf{0.0160} & \textbf{0.0018} & \textbf{0.0004} \\
$\widetilde{S}_{\mathsf{R}}(0.5)$ & 0.2632 & 0.4724 & 0.0674 & 0.1426 & 0.0520 & 0.0648 & \textbf{0.0224} & \textbf{0.0076} & \textbf{0.0016} & \textbf{0.0004} \\
\addlinespace[0.3em]
\multicolumn{11}{c}{\textit{Pre-announcement curve}} \\
$\widetilde{S}(0)$ & 0.1346 & 0.0856 & \textbf{0.0008} & \textbf{0.0008} & 0.2560 & \textbf{0.0002} & \textbf{0.0068} & \textbf{0.0002} & \textbf{0.0000} & \textbf{0.0002} \\
$\widetilde{S}_{\mathsf{T}}(0.5)$ & 0.1208 & 0.0986 & \textbf{0.0010} & \textbf{0.0006} & 0.2694 & \textbf{0.0002} & \textbf{0.0060} & \textbf{0.0000} & \textbf{0.0000} & \textbf{0.0002} \\
$\widetilde{S}_{\mathsf{R}}(0.5)$ & 0.1396 & 0.0816 & \textbf{0.0004} & \textbf{0.0010} & 0.2508 & \textbf{0.0004} & \textbf{0.0068} & \textbf{0.0002} & \textbf{0.0000} & \textbf{0.0002} \\
\addlinespace[0.3em]
\multicolumn{11}{c}{\textit{Post-announcement curve}} \\
$\widetilde{S}(0)$ & 0.1602 & 0.5524 & 0.7744 & \textbf{0.0410} & \textbf{0.0114} & 0.2962 & 0.1308 & 0.4120 & 0.2490 & 0.0800 \\
$\widetilde{S}_{\mathsf{T}}(0.5)$ & 0.1694 & 0.5334 & 0.7882 & \textbf{0.0378} & \textbf{0.0084} & 0.2814 & 0.2654 & 0.5580 & 0.4162 & 0.1040 \\
$\widetilde{S}_{\mathsf{R}}(0.5)$ & 0.1722 & 0.5680 & 0.7204 & \textbf{0.0428} & \textbf{0.0138} & 0.3008 & 0.0840 & 0.2470 & 0.1790 & 0.0714 \\
\addlinespace[0.3em]\midrule
$T$ & 207 & 207 & 207 & 119 & 156 & 130 & 207 & 207 & 207 & 207 \\ 
\bottomrule
\end{tabular}}
\par\smallskip
\begin{minipage}{\linewidth}
\scriptsize
\textit{Note:} P-values are computed as in Section~\ref{subsec_feasible_critical_values} using 5000 iterations, and values below 0.05 are shown in bold.  $\widetilde{\ST}(0)$ does not depend on $k$. $T$ is the number of FOMC announcements used for each predictor. The full, pre-announcement, and post-announcement analyses cover $s \in [0,1]$, $[0,1/2]$, and $[1/2,1]$, respectively, with the announcement time normalized to $s=1/2$. The post-announcement curve is rebased at the announcement as $y_t(s)-y_t(1/2)$. The regularized tests use \(\widetilde{\gamma}=\overline{y}\) in the weighted second moment, with \(\alpha_{\mathsf T}=0.05\) and \(\alpha_{\mathsf R}=\sqrt{0.05}\).  
\end{minipage}
\end{table}
Table~\ref{tab_global_1day_window} reports the $p$-values from the global tests applied to the full announcement-day return curve and the pre- and post-announcement curves separately. For the full announcement-day curve, all three tests reject the null of no predictability at the 5\% level for DE, DFY, NTIS, LTY, and MPU at horizons of 12 months or longer. In contrast, none of the three tests rejects at this level for the four volatility indices. The results for MPU become particularly pronounced at longer horizons, with the $p$-values falling below 1\% at the 24-month horizon across all three specifications. The findings are similar across tests.

An interesting pattern emerges when we examine the pre- and post-announcement curves separately. Most of the predictive content identified for the full curve is concentrated in the pre-announcement period. In addition to the predictors identified above, all three tests reject at the 1\% level for   log VIX, log VIX9D, log OVX, and MPU at different horizons.  Particularly noteworthy is the strong evidence of predictability for DE and DFY, both of which have exhibited limited predictive content for monthly stock returns in the existing studies, including \cite{HarveyLeybourneTaylor2021} and \cite{DemetrescuGeorgievRodriguesTaylor2023}.  
Our findings suggest that the predictive content of these variables may be concentrated around particular economic events and consequently obscured by temporal aggregation.

The results for volatility and uncertainty measures are particularly relevant to the pre-FOMC announcement drift. \citet{LUCCA2015} document that the drift tends to be more pronounced when implied equity market volatility is high. In their post-1994 sample, a one-standard-deviation increase in the VIX is associated with an increase of approximately 31 basis points in pre-FOMC excess returns. Our results complement their findings by showing that the predictive content of the VIX extends to the intraday return path leading up to the announcement. Moreover, the evidence extends to measures of  short-term implied volatility, oil market volatility, and monetary policy uncertainty at various horizons. These findings suggest that the accumulation of returns ahead of FOMC announcements is systematically related to the prevailing uncertainty in financial markets.

Evidence of predictability is substantially weaker for the post-announcement curves. For log VIX, all three $p$-values are at most 0.001 before the announcement but exceed 0.70 afterward. In the post-announcement period, all three tests reject the null at the 5\% level only for log VIX9D and log VVIX. These findings suggest that expected equity market volatility (VIX) and uncertainty about that volatility (VVIX) contain predictive information about different segments of the announcement-day return path. To our knowledge, this distinction in the timing of predictability has received little attention in the literature.

One possible interpretation is that higher pre-announcement VVIX reflects greater uncertainty about future market volatility, which may be partially resolved upon the release of FOMC news, related to the discussions in \cite{Cocoma2026}. Such resolution could affect the compensation investors require for bearing volatility risk over the remainder of the trading day. Although our predictive regressions do not identify this mechanism, the observed pattern warrants further study of volatility-of-volatility risk around scheduled announcements.

\begin{figure}[h!]
    \centering
    \caption{Functional Coefficient Estimates}\label{fig:coef-est}
    \begin{subfigure}[t]{0.49\linewidth}
        \centering
         \caption{ Panel A  }\label{fig:coef-est-1}
         \includegraphics[width=\linewidth,trim={0 0 0 10mm},clip]{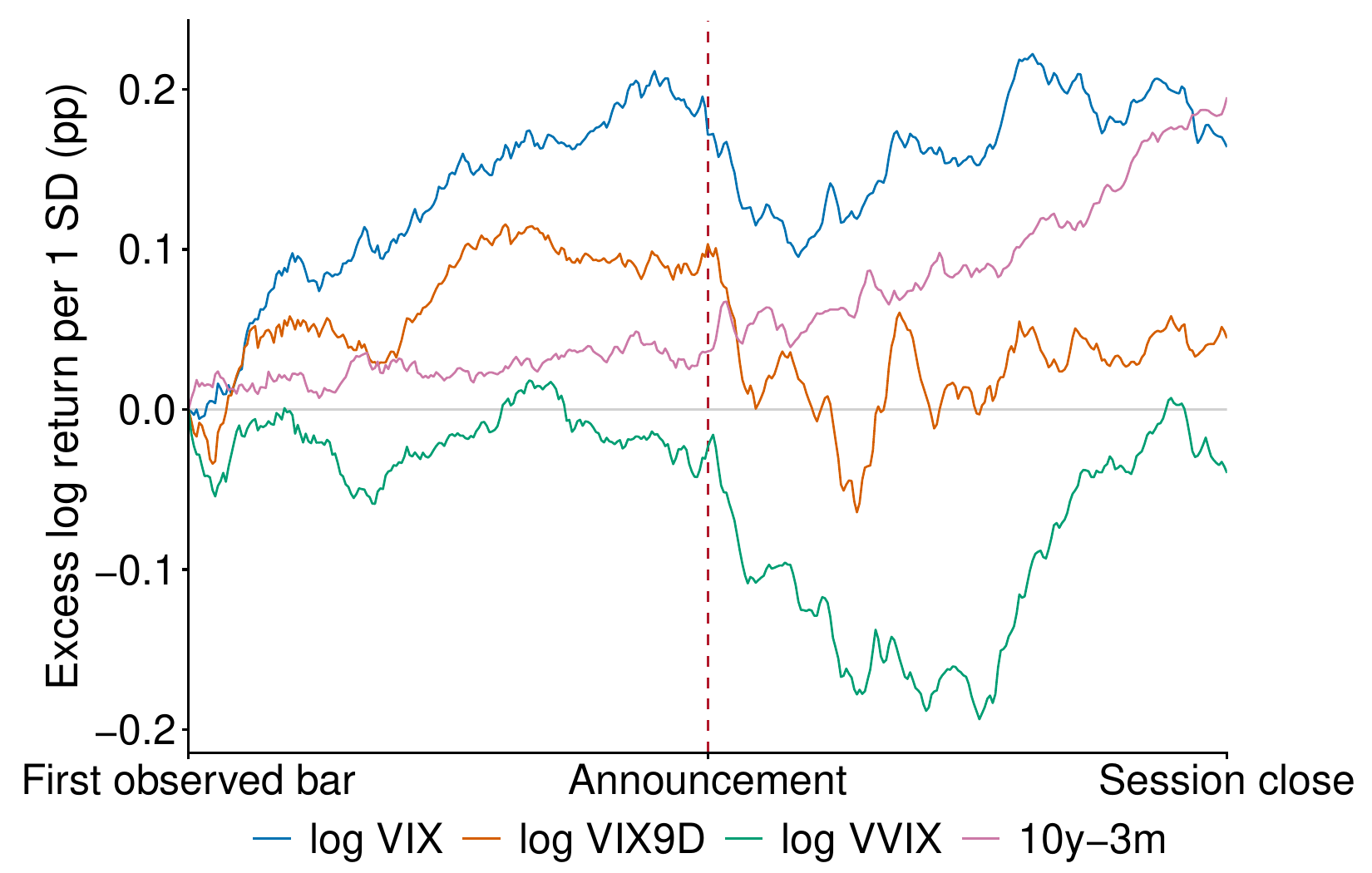}
    \end{subfigure}
    \hfill
    \begin{subfigure}[t]{0.49\linewidth}
        \centering
         \caption{Panel B }    \label{fig:coef-est-2}
\includegraphics[width=\linewidth,trim={0 0 0 10mm},clip]{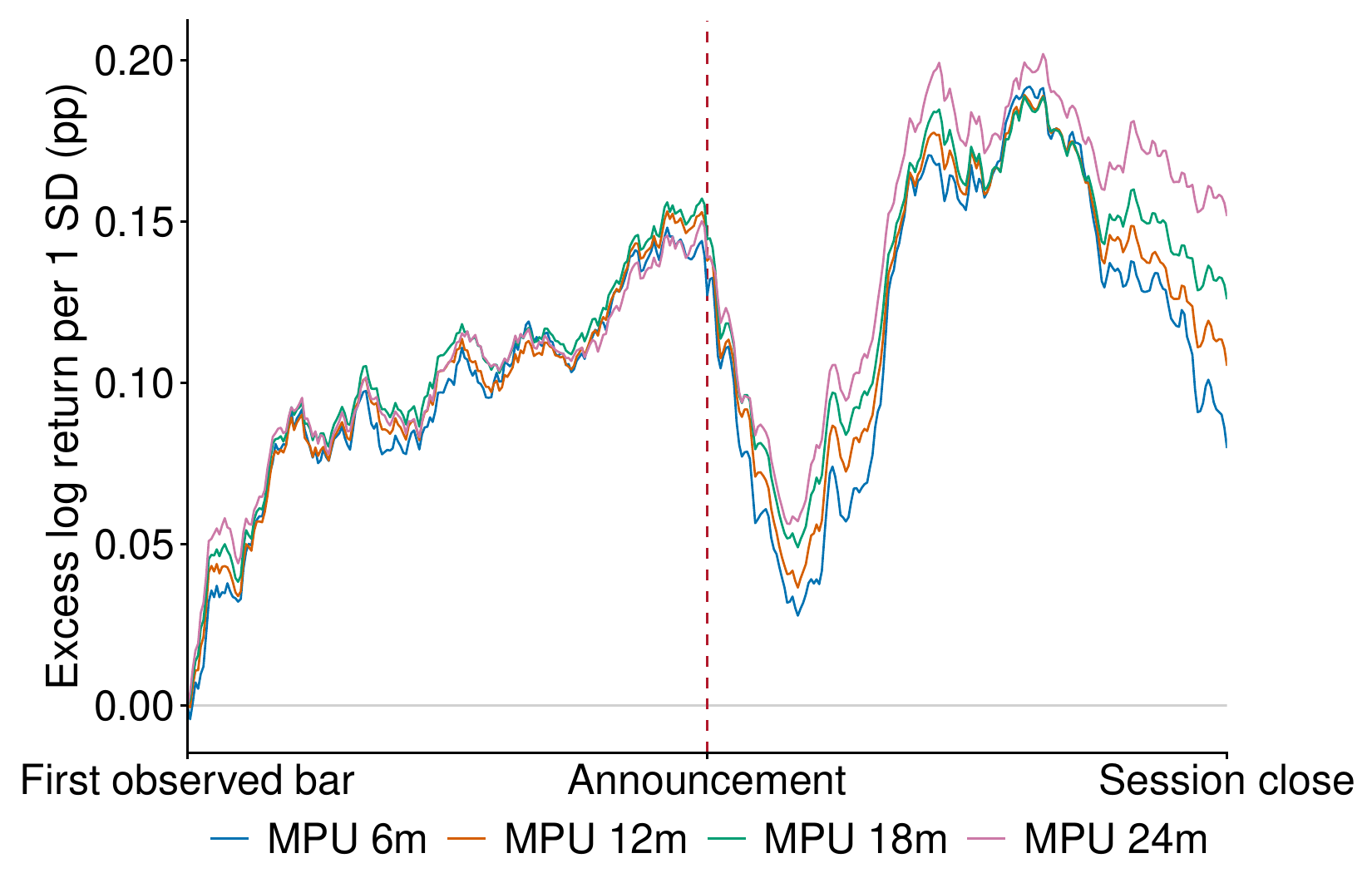}
    \end{subfigure}
  \flushleft{{\scriptsize  \textit{Notes:} The figure shows estimated functional coefficients for different predictors. Panel A reports selected financial and volatility predictors, and Panel B reports MPU at different horizons. The full sample covers 207 FOMC announcements from January 2000 to December 2025. Each coefficient function is estimated separately using all available observations for the corresponding predictor.  }} 
\end{figure}

Given that the predictive content of log VVIX appears to be concentrated in the post-announcement period, a natural question is whether the reversal in cumulative excess returns following the release, as observed in Figure~\ref{fig:fomc-non-fomc}, is more pronounced when VVIX is higher ahead of the announcement. To answer this question, we examine the estimated functional coefficients for selected predictors in Figure~\ref{fig:coef-est}. These coefficient curves complement the global tests by revealing how the sign and magnitude of the estimated predictive associations vary over the announcement day. 
Figure~\ref{fig:coef-est-1}  shows that the estimated coefficients on log VIX and log VIX9D generally increase ahead of the announcement, consistent with the strong evidence of pre-announcement predictability in Table \ref{tab_global_1day_window}. Both decline following the release, although the coefficient on log VIX remains positive throughout most of the trading day.   

Of particular interest is the coefficient estimate for log VVIX, which exhibits a markedly different pattern from those of the other predictors. While fluctuating around zero before the announcement, it drops sharply following the announcement and remains negative for most of the post-announcement period before gradually returning toward zero at the market close. At its lowest point, a one-standard-deviation increase in log VVIX is associated with a reduction of approximately 0.19 percentage points in cumulative excess returns. Among the predictors considered in Figure~\ref{fig:coef-est}, log VVIX is the only one exhibiting such a pronounced and sustained decline below zero following the announcement.

This finding lends some support to the risk premium interpretation discussed above. If FOMC announcements resolve a greater degree of uncertainty about future market volatility when  the near-term uncertainty and the VVIX are high, the compensation investors require for bearing such uncertainty may decline more substantially following these announcements. The sharp decline in the estimated coefficient on log VVIX following the announcement is consistent with this interpretation. While \citet{Chen_et_al_2022} document the importance of volatility-of-volatility risk for predicting aggregate stock returns, our findings further suggest that its predictive content around FOMC announcements is concentrated in the period following the release.

Figure~\ref{fig:coef-est-2} shows broadly similar coefficient patterns across the MPU horizons. The coefficient estimates closely track one another before the announcement but become more dispersed following the release, with longer-horizon MPU measures generally exhibiting larger positive coefficients. Even during the temporary decline immediately following the announcement, the coefficient estimates remain positive across all horizons, further distinguishing their behavior from that of log VVIX.

These estimated coefficient curves complement the global tests by illustrating the timing and direction of predictive associations, although the global tests do not establish pointwise significance. In particular, the pronounced decline and subsequent recovery of the coefficient for log VVIX illustrate how averaging returns over an entire interval may obscure predictive associations concentrated within a particular part of that interval. We examine this issue further through directional inference in the following subsection.

\subsection{Directional summaries and scalar comparisons}\label{subsec_empirical_directional}

\begin{table}[h!]
\centering
\caption{Directional SPY excess-return results}\label{table_directional_1day}
\scriptsize
\setlength{\tabcolsep}{4pt} 
\resizebox{\ifdim\width>\linewidth\linewidth\else\width\fi}{!}{%
\begin{tabular}{lcccccccccc}
\toprule 
Test & DE & B/M & NTIS & TBL & LTY & TMS & 10y-3m & DFY & INFL & LTR \\
\midrule
\multicolumn{11}{c}{\textit{Pre-announcement curve}} \\
Estimate & 0.2759 & -0.0737 & -3.0770 & 1.6829 & 6.0436 & 1.8565 & 1.9141 & 26.6377 & 10.8419 & 1.8957 \\
$\widetilde{S}(0)$ & \textbf{0.0003} & 0.9026 & \textbf{0.0245} & 0.5119 & \textbf{0.0016} & 0.2276 & 0.2803 & \textbf{0.0008} & 0.0701 & 0.3000 \\
$\widetilde{S}_{\mathsf{T}}(0.5)$ & \textbf{0.0000} & 0.9001 & \textbf{0.0160} & 0.5228 & \textbf{0.0015} & 0.2211 & 0.2698 & \textbf{0.0000} & 0.0682 & 0.3035 \\
$\widetilde{S}_{\mathsf{R}}(0.5)$ & \textbf{0.0014} & 0.9032 & \textbf{0.0497} & 0.5095 & \textbf{0.0017} & 0.2299 & 0.2836 & \textbf{0.0018} & 0.0705 & 0.2992 \\
$W_{\mathrm{IVX}}$ & \textbf{0.0000} & 0.1946 & \textbf{0.0003} & 0.8154 & \textbf{0.0147} & 0.0657 & 0.0887 & \textbf{0.0000} & 0.0535 & \textbf{0.0333} \\
\addlinespace[0.3em]
\multicolumn{11}{c}{\textit{Post-announcement curve}} \\
Estimate & 0.1221 & 1.3354 & -3.6425 & -3.7788 & -2.8750 & 3.6532 & 4.7853 & 19.9977 & 5.5830 & -1.5218 \\
$\widetilde{S}(0)$ & 0.0784 & 0.1505 & 0.0755 & 0.0619 & 0.2839 & 0.2798 & 0.1975 & 0.0588 & 0.8173 & 0.1944 \\
$\widetilde{S}_{\mathsf{T}}(0.5)$ & \textbf{0.0491} & 0.1414 & 0.0587 & 0.0598 & 0.3256 & 0.2804 & 0.1980 & 0.0961 & 0.8252 & 0.2289 \\
$\widetilde{S}_{\mathsf{R}}(0.5)$ & 0.1402 & 0.1567 & 0.0806 & 0.0625 & 0.2689 & 0.2736 & 0.1941 & 0.1240 & 0.8142 & 0.2432 \\
$W_{\mathrm{IVX}}$ & 0.3178 & 0.0919 & 0.2254 & 0.1524 & 0.3626 & 0.2185 & 0.1646 & 0.1418 & 0.7104 & 0.3059 \\
\addlinespace[0.3em]\midrule
$T$ & 207 & 207 & 207 & 207 & 207 & 207 & 207 & 207 & 207 & 207 \\
\midrule
Test & DFR & SVAR & log VIX & log VIX9D & log VVIX & log OVX & MPU 6m & MPU 12m & MPU 18m & MPU 24m \\
\midrule
\multicolumn{11}{c}{\textit{Pre-announcement curve}} \\
Estimate & -2.0171 & 13.5992 & 0.3566 & 0.1948 & -0.1269 & 0.1797 & 0.3722 & 0.2567 & 0.2335 & 0.2279 \\
$\widetilde{S}(0)$ & 0.9472 & 0.2020 & 0.3125 & 0.0720 & 0.2995 & \textbf{0.0228} & 0.7960 & \textbf{0.0000} & \textbf{0.0000} & \textbf{0.0000} \\
$\widetilde{S}_{\mathsf{T}}(0.5)$ & 0.9413 & 0.2181 & 0.3033 & 0.0704 & 0.2695 & \textbf{0.0203} & 0.7961 & \textbf{0.0000} & \textbf{0.0000} & \textbf{0.0000} \\
$\widetilde{S}_{\mathsf{R}}(0.5)$ & 0.9486 & 0.1986 & 0.3144 & 0.0723 & 0.3118 & \textbf{0.0233} & 0.7959 & \textbf{0.0000} & \textbf{0.0000} & \textbf{0.0000} \\
$W_{\mathrm{IVX}}$ & 0.3533 & \textbf{0.0002} & \textbf{0.0000} & \textbf{0.0017} & 0.4208 & \textbf{0.0018} & \textbf{0.0008} & \textbf{0.0005} & \textbf{0.0001} & \textbf{0.0000} \\
\addlinespace[0.3em]
\multicolumn{11}{c}{\textit{Post-announcement curve}} \\
Estimate & 1.9487 & 1.6053 & -0.0206 & -0.2256 & -0.4881 & -0.1547 & -0.0235 & -0.0246 & -0.0202 & 0.0219 \\
$\widetilde{S}(0)$ & 0.2526 & 0.4843 & 0.8752 & \textbf{0.0499} & 0.0776 & 0.0990 & 0.4951 & 0.8350 & 0.7210 & 0.9252 \\
$\widetilde{S}_{\mathsf{T}}(0.5)$ & 0.2485 & 0.4761 & 0.8774 & \textbf{0.0495} & 0.0833 & 0.0915 & 0.4954 & 0.8308 & 0.7387 & 0.9303 \\
$\widetilde{S}_{\mathsf{R}}(0.5)$ & 0.2833 & 0.4906 & 0.8778 & 0.0505 & 0.0764 & 0.1008 & 0.4948 & 0.8286 & 0.7111 & 0.9239 \\
$W_{\mathrm{IVX}}$ & 0.4981 & 0.7558 & 0.8623 & \textbf{0.0435} & 0.1091 & 0.2903 & 0.9558 & 0.9110 & 0.8639 & 0.8738 \\
\addlinespace[0.3em] \midrule
$T$ & 207 & 207 & 207 & 119 & 156 & 130 & 207 & 207 & 207 & 207 \\
\bottomrule
\end{tabular}}
\par\smallskip
\begin{minipage}{\linewidth}
{\scriptsize
Notes: Rows below Estimate report p-values; values below 0.05 are bold. Estimate reports the weighted slope $\widetilde\theta_I=\{\sum_t h_t^c\langle y_t,{\notationrev{\varphi}}_I\rangle\}/\{\sum_t h_t^c x_{t-1}\}$, where ${\notationrev{\varphi}}_I(s)=1\{s\in I\}/|I|$. The pre- and post-announcement intervals are \(I=[0,1/2]\) and \(I=[1/2,1]\), respectively. IVX tests a zero slope for this average using the KMS intercept correction and $\chi^2_1$ calibration. The regularized tests use \(\widetilde{\gamma}=\overline{y}\) in the weighted second moment, with \(\alpha_{\mathsf T}=0.05\) and \(\alpha_{\mathsf R}=\sqrt{0.05}\).   }
\end{minipage}
\end{table}

Table~\ref{table_directional_1day} reports slope estimates for averages of cumulative excess returns over the pre- and post-announcement periods. Throughout this subsection, the test labels in Table~\ref{tab_global_1day_window} refer to the corresponding studentized projected directional statistics. In particular, $\widetilde{\ST}(0)$ denotes $\mathcal T_{\varphi_I,P}$. For comparison, we also report the scalar IVX test of \citet{KostakisMagdalinosStamatogiannis2015}, denoted by $W_{\mathrm{IVX}}$, with their intercept correction and $\chi_1^2$ calibration. The projected directional tests reported here assess the global null using the averaging direction $\varphi_I$, whereas IVX tests whether the slope averages to zero over $I$. Our unprojected tests also permit inference on the latter hypothesis under the conditions of Corollary~\ref{cor_linear_predictability} in the Supplementary Material.

The directional results broadly accord with the global evidence in Table~\ref{tab_global_1day_window}. Before the announcement, all four tests reject their respective null hypotheses at the 5\% level for DE, DFY, NTIS, LTY, log OVX, and MPU at horizons of 12 months or longer. The estimated coefficients are positive for all these predictors except NTIS. For log VIX9D, all four $p$-values are below 10\%. Some differences emerge for SVAR, log VIX, and  MPU at the six-month horizon, for which all three projected directional tests do not reject at 10\%, whereas IVX  rejects at 1\%.  After the announcement, the evidence of predictability is considerably weaker. Log VIX9D is the only predictor for which IVX rejects at 5\%. 

 We focus on log VIX and log VVIX, for which the global tests provide strong evidence of pre- and post-announcement predictability, respectively. For log VVIX, however, the estimated average slope over the post-announcement window is negative, yet none of the directional tests rejects at the 5\% level. The sharp decline in the estimated coefficient on log VVIX immediately following the announcement and its subsequent recovery, as shown in Figure~\ref{fig:coef-est-1}, suggest that averaging over the entire post-announcement window may obscure the initial negative association.

To explore this possibility, we apply the directional tests to five nested windows on either side of the announcement (\(s=0.5\)). We progressively extend the window in increments of 0.1 in normalized time, backward for log VIX and forward for log VVIX. 

\begin{table}[htbp]
\centering
\scriptsize 
\setlength{\tabcolsep}{4pt}
\caption{Log VIX and log VVIX as predictors of cumulative SPY excess returns}\label{tab_vvix_post}
\setlength{\tabcolsep}{3.5pt}\renewcommand{\arraystretch}{1.13}
\smallskip
\resizebox{\linewidth}{!}{%
\begin{tabular}{@{}l*{5}{r}@{\hspace{1.5em}}*{5}{r}@{}}
\toprule
 & \multicolumn{5}{c}{{Panel A. Log VIX} (2000 Jan -- 2025 Dec)  } & \multicolumn{5}{c}{{Panel B. Log VVIX} (2006 June -- 2025 Dec)  } \\ 
\cmidrule(lr){2-6}\cmidrule(lr){7-11}
Test & $[0.0,0.5]$ & $[0.1,0.5]$ & $[0.2,0.5]$ & $[0.3,0.5]$ & $[0.4,0.5]$ & $[0.5,0.6]$ & $[0.5,0.7]$ & $[0.5,0.8]$ & $[0.5,0.9]$ & $[0.5,1.0]$ \\
\midrule
Estimate & 0.3566 & 0.4194 & 0.4714 & 0.5131 & 0.5519 & -0.4212 & -0.6333 & -0.7367 & -0.6171 & -0.4881 \\
$\widetilde{S}(0)$ & 0.3125 & \textbf{0.0048} & \textbf{0.0008} & 0.2720 & \textbf{0.0069} & 0.3462 & 0.0714 & \textbf{0.0019} & \textbf{0.0010} & 0.0776 \\
$\widetilde{S}_{\mathsf{T}}(0.5)$ & 0.3033 & \textbf{0.0038} & \textbf{0.0007} & 0.2524 & \textbf{0.0051} & 0.3027 & \textbf{0.0317} & \textbf{0.0002} & \textbf{0.0001} & 0.0833 \\
$\widetilde{S}_{\mathsf{R}}(0.5)$ & 0.3144 & \textbf{0.0050} & \textbf{0.0008} & 0.2760 & \textbf{0.0073} & 0.3568 & 0.0913 & \textbf{0.0040} & \textbf{0.0017} & 0.0764 \\
$W_{\mathrm{IVX}}$ & \textbf{0.0000} & \textbf{0.0000} & \textbf{0.0000} & \textbf{0.0000} & \textbf{0.0000} & 0.0512 & \textbf{0.0074} & \textbf{0.0040} & \textbf{0.0264} & 0.1091 \\ 
\bottomrule
\end{tabular}%
}
\par\smallskip
\begin{minipage}{\linewidth}
\scriptsize
\textit{Notes.} The announcement occurs at \(s=0.5\). The panels use different samples because the VVIX series begins in 2006. \textit{Estimate} denotes the average of the estimated slope function over the indicated interval. The test rows report nominal \(p\)-values, with those below 0.05 in bold. The regularized tests use \(\widetilde{\gamma}=\overline{y}\) in the weighted second moment, with \(\alpha_{\mathsf T}=0.05\) and \(\alpha_{\mathsf R}=\sqrt{0.05}\). The IVX test of a zero slope for the interval-averaged response uses the KMS intercept correction and a \(\chi^2_1\) reference distribution.  
\end{minipage}
\end{table}

 Table~\ref{tab_vvix_post} reports the results. All four tests reject their respective nulls at the 1\% level for log VIX over \([0.2,0.5]\) and log VVIX over \([0.5,0.8]\), two windows symmetric about the announcement in normalized time. For log VIX, IVX rejects at this level across all five pre-announcement windows, whereas none of the three directional tests rejects at the 5\% level for \([0,0.5]\) or \([0.3,0.5]\). For log VVIX, extending the window to \(s=0.9\) yields rejections at the 1\% level for all three directional tests and at the 5\% level for IVX. Yet none of the four tests rejects at the 5\% level for either the shortest window, \([0.5,0.6]\), or the full post-announcement window. This pattern is consistent with the sharp decline and subsequent recovery of the estimated coefficient in Figure~\ref{fig:coef-est-1}.

These findings highlight how our global tests complement conventional scalar inference by assessing predictability over the entire return path without requiring a prespecified averaging window. Reliance solely on the full post-announcement average would have obscured the evidence of a negative predictive association with log VVIX. The predictive content of log VVIX for post-announcement returns, which to our knowledge has received little attention in the literature, illustrates the empirical value of our functional approach.

Finally, we note that overall empirical findings presented in this section remain robust when we focus on the FOMC announcement day within a three-day window and when we extend the sample back to 1994. See Section~\ref{app_empirical_details} in the Supplementary Material for details.

\section{Asymptotic properties of the proposed tests}\label{sec_asymptotic_properties}
We study the asymptotic properties of the test introduced in Sections~\ref{sec_framework} and~\ref{sec_tests}, including its null distribution, feasible calibration, consistency against fixed alternatives, and scope for directional inference.
We work in a real separable Hilbert space $\mathcal H$ with an unknown intercept and use the centered weights in \eqref{eq_applied_score}. 
Sections~\ref{app_conditions}--\ref{app_known_benchmark} of the Supplementary Material provide the known-intercept benchmark, regularity conditions, further results on consistency and directional inference, and proofs.  

Suppose that \eqref{eq:predictor}, \eqref{eq_endogeneity_dgp}, and Assumption~\ref{assumloc} hold with $x_0=O_p(1)$. We also impose the martingale, moment, and covariance conditions set out in Assumptions~\ref{ass_mds} and~\ref{ass_identification} of the Supplementary Material (Section~\ref{app_conditions}). These conditions encompass both conditional homoskedasticity and certain forms of conditional heteroskedasticity that persist after projection (see  Section \ref{app_innovation_conditions}). 
Under these conditions, Lemmas~\ref{lem_psi_rate} and~\ref{lem_weight_dispersion} establish that $\lVert\widehat{\psi}_\varepsilon-\psi_\varepsilon\rVert=O_p(T^{-1/2})$ and $Q_T\to_p\infty$, respectively, across all five persistence regimes. Together with the stochastic bounds on \(V_T\) and \(Z_T\) established in Section~\ref{app_asymptotic_proofs}, these results imply that $G_T^P=PZ_T+o_p(1)$ under $H_0$, so that $G_T^P$ inherits the persistence-invariant Gaussian limit of $PZ_T$.

The following theorem establishes the limiting null distribution of $\widetilde{\ST}_k(\varpi)$ across all five persistence regimes.

\begin{theorem}[Null distributions with an unknown intercept]\label{thm_unif_gammaest}
Suppose that Assumptions~\ref{assumloc}, \ref{ass_mds}, and~\ref{ass_identification} hold and that $\psi_\varepsilon\neq0$. Let $\widetilde{\gamma}$ be the first-step intercept estimator used to construct $\widehat{\Sigma}$. Under $H_0$, if $\lVert\widetilde{\gamma}-\gamma\rVert=o_p(1)$, then for any fixed $\alpha>0$ and $\varpi\in[0,1)$,
\begin{equation}
\widetilde{\ST}_k(\varpi)
\to_d\sum_{j\geq1}w_{k,\alpha,\varpi}(\lambda_j^P)\varkappa_j^2,
\qquad k\in\{\TikhIdx,\RidgeIdx\},
\label{eq_tilde_Sk_null_limit}
\end{equation}
where the $\varkappa_j$ are independent standard normal random variables, the $\lambda_j^P$ are the eigenvalues of $\Sigma_P=P\Lambda_\varepsilon P$ on $\ran P$, and $w_{k,\alpha,\varpi}$ is defined in \eqref{eq_wk_def}.
\end{theorem}
 The theorem requires only that $\widetilde{\gamma}$ be consistent under $H_0$. For instance, if $\widetilde{\gamma}$ is the sample mean of $y_t$, then $\widetilde{\gamma}-\gamma=T^{-1}\sum_{t=1}^T\varepsilon_t$ under $H_0$. Since $\{\varepsilon_t\}$ is a martingale difference sequence with uniformly bounded second moments, $\lVert\widetilde{\gamma}-\gamma\rVert=O_p(T^{-1/2})$ across all five persistence regimes. The unrestricted OLS intercept $\widehat{\gamma}_{\mathrm{OLS}}$ achieves the same rate across all five regimes (see Section~\ref{app_proof_residual_covariance} in the Supplementary Material), so we may also set $\widetilde{\gamma}=\widehat{\gamma}_{\mathrm{OLS}}$.

The limiting law depends on $\Sigma_P$, $\alpha$, and $\varpi$, but not on the predictor persistence class or its localization coefficient. Inference therefore requires neither a preliminary classification of persistence nor estimation of the localization coefficient.  The identity $P\psi_\varepsilon=0$ removes $\psi_\varepsilon V_T$ from $G_T$, while the regime-specific limit theory in the Supplementary Material establishes the persistence-invariant Gaussian law of the remaining component. 

If $\psi_\varepsilon=0$ is known a priori, we set $\widehat{P}=P=\mathcal{I}$ while retaining the centered weights to eliminate the unknown intercept. Under the remaining conditions of Theorem~\ref{thm_unif_gammaest}, the limiting distribution in \eqref{eq_tilde_Sk_null_limit} continues to hold with $\Sigma_P=\Lambda_\varepsilon$. Since no predictive direction is removed, the test is consistent against every fixed alternative $\beta\neq0$ for fixed $\varpi<1$; see Section~\ref{app_zero_endogeneity} of the Supplementary Material. 
The restriction $\psi_\varepsilon\neq0$ concerns estimation of the projection direction, which is undefined at zero. Since $\psi_\varepsilon$ is unknown in practice, data-dependent selection of whether to project requires separate justification. For $\psi_\varepsilon\neq0$, removal of $(\mathcal I-P)\beta$ is reflected in the consistency condition below.

To construct the feasible critical values discussed in Section~\ref{subsec_feasible_critical_values}, we estimate $\Sigma_P=P\Lambda_\varepsilon P$ by $\widehat{P}\widehat{\Lambda}_\varepsilon^{\mathrm{OLS}}\widehat{P}$. Lemmas~\ref{lem_psi_rate} and~\ref{lem_OLS_covariance_consistency} establish the consistency of $\widehat{P}$ and $\widehat{\Lambda}_\varepsilon^{\mathrm{OLS}}$ for $P$ and $\Lambda_\varepsilon$, respectively. Building on these results, the following corollary establishes the asymptotic validity of the feasible critical values.

\begin{corollary}[Feasible critical values]\label{cor_unif_dist}
 Fix $a_0\in(0,1)$, $\alpha>0$, $\varpi\in[0,1)$, and $k\in\{\TikhIdx,\RidgeIdx\}$, and let $J_T$ be a sequence of positive integers satisfying $J_T\to\infty$.  Let $\widehat q_{1-a_0}^P$ be the $(1-a_0)$-quantile of $\widehat{\mathcal Q}_{k,T}^P$ in \eqref{eq_plugin_reference}, conditional on the data. Under $H_0$ and the conditions of Theorem~\ref{thm_unif_gammaest},
\begin{equation}
 \mathbb{P}\left(\widetilde{\ST}_k(\varpi)>\widehat q_{1-a_0}^P\right)\to a_0.  \label{eq_size_centered}
\end{equation}
\eqref{eq_size_centered} holds when $\psi_\varepsilon=0$ is known and $\widehat P=P=\mathcal I$, with the other assumptions maintained.
\end{corollary}
 Together with Theorem~\ref{thm_unif_gammaest}, this corollary provides the feasible null calibration after endogeneity adjustment. The conditions on $J_T$ control the spectral approximation to the reference distribution. The statistic itself has no principal-component cutoff.

We now establish the consistency of the proposed test under fixed alternatives. As discussed in Section~\ref{subsec_applied_tests}, the identity component of the weighting operator ensures that, for any bounded nonnegative self-adjoint operator $C$,
\begin{equation}
\langle R_{k,\alpha,\varpi}(C)f,f\rangle
\geq(1-\varpi)\lVert f\rVert^2,
\qquad f\in\mathcal H.
\label{eq_Rk_lower_bound}
\end{equation}
For fixed $\varpi<1$, it therefore suffices to show that $\lVert G_T^P\rVert\to_p\infty$ and that the feasible critical values remain bounded in probability. Writing  $N_T=\sum_{t=1}^{T}x_{t-1}h_t^c$, for canonical weight, we have $N_T\geq Q_T$, so that $N_T/\sqrt{Q_T}\geq\sqrt{Q_T}\to_p\infty.$ Since $G_T^P=\widehat{P}\beta N_T/\sqrt{Q_T}+O_p(1)$ and $\widehat{P}\beta\to_p P\beta$, the projected score diverges in norm whenever $P\beta\neq0$.
Section~\ref{sec_consistency2} in the Supplementary Material provides the proof and establishes boundedness in probability of the feasible critical values.

\begin{proposition}[Consistency]\label{prop_shrinkage_consistency}\label{prop_centered_fixedalternative}
Suppose that Assumptions~\ref{assumloc} and~\ref{ass_mds} hold and that $\psi_\varepsilon\neq0$. Let $\alpha>0$, $\varpi\in[0,1)$, and $a_0\in(0,1)$ be fixed. Under every fixed alternative satisfying $P\beta\neq0$, we have $\widetilde{\ST}_k(\varpi)\to_p\infty$ and $\widehat{q}_{1-a_0}^P=O_p(1)$ for $k\in\{\TikhIdx,\RidgeIdx\}$. Consequently, $
\mathbb{P}\left(\widetilde{\ST}_k(\varpi)>\widehat{q}_{1-a_0}^P\right)\to1.$
\end{proposition}

Proposition~\ref{prop_shrinkage_consistency} establishes pointwise consistency against all fixed alternatives except those with $\beta\in\spn\{\psi_\varepsilon\}$. It provides no uniform power guarantee as $\lVert P\beta\rVert$ approaches zero. For $\varpi=1$, the lower bound in \eqref{eq_Rk_lower_bound} becomes trivial, and consistency requires separate analysis.

Finally, we extend Theorem~\ref{thm_unif_gammaest} and Proposition~\ref{prop_shrinkage_consistency} to the directional tests implemented in Tables~\ref{table_directional_1day} and~\ref{tab_vvix_post}. We focus on the projected directional statistic $\mathcal{T}_{\varphi,P}$ defined in \eqref{eq_applied_directional_statistic}.

\begin{corollary}[Projected directional inference]\label{cor_projected_directional}
Suppose that the conditions of Theorem~\ref{thm_unif_gammaest} hold. Let $\varphi\in\mathcal H$ be a fixed direction satisfying $P\varphi\neq0$. Under the global null $H_0:\beta=0$,
\begin{equation}
\mathcal{T}_{\varphi,P}\to_d\chi_1^2.
\label{eq_projected_directional_limit}
\end{equation}
Under every fixed alternative satisfying $\langle P\beta,\varphi\rangle\neq0$, we have $\mathcal{T}_{\varphi,P}\to_p\infty$. Consequently, for any $a_0\in(0,1)$, the test that rejects when $\mathcal{T}_{\varphi,P}$ exceeds the $(1-a_0)$-quantile of $\chi_1^2$ has asymptotic size $a_0$ under the global null and is consistent against these alternatives.
\end{corollary}

As discussed in Section~\ref{subsec_applied_directional}, the calibration in \eqref{eq_projected_directional_limit} does not automatically extend to the weaker restriction $\langle P\beta,\varphi\rangle=0$. For inference on the original directional null $H_0^\varphi:\langle\beta,\varphi\rangle=0$, Corollary~\ref{cor_linear_predictability} of the Supplementary Material establishes the validity of the unprojected test in regimes~\ref{ass_stationary} and~\ref{assumloc_mild}. This result extends to all five regimes when $\langle\psi_\varepsilon,\varphi\rangle=0$, including the special case of no endogeneity.  Sections~\ref{app_projected_directional_proof} and~\ref{app_fixed_directional} of the Supplementary Material cover the penalized and Stein-type directional tests with and without projection, respectively.

\section{Conclusion}\label{sec_conclusion}
We offer a new perspective on the pre-FOMC announcement drift by treating the intraday path of cumulative SPY excess returns as a function-valued outcome. This approach allows us to examine how the predictive content of information available ahead of the announcement evolves throughout the trading day. We find strong evidence that the dividend payout ratio and the default yield spread predict the pre-announcement return path, while previous studies have generally found limited evidence of their predictive content for low-frequency stock returns.  Our findings suggest that several measures of uncertainty, including VIX and monetary policy uncertainty, also help predict cumulative excess returns before the announcement. The predictive content of VVIX, however, emerges primarily after the release, revealing an association that can be obscured by averaging returns over the entire post-announcement period.   VIX9D, a measure of near-term equity market uncertainty, is the only predictor for which all three global tests provide evidence of predictability both before and after the announcement.

Studying predictability in this setting calls for an econometric framework that accommodates both endogeneity and varying degrees of predictor persistence. We develop such a framework by exploiting the functional nature of the response to isolate and remove the direction of endogeneity. Under mild conditions allowing for conditional heteroskedasticity, the proposed test statistic has a common limiting null distribution across all five persistence regimes, even when the functional intercept is unknown. The resulting feasible test is consistent against every fixed alternative for which the predictive signal has a nonzero component orthogonal to the direction of endogeneity.

\paragraph{Declaration on the Use of Generative AI}
In preparing this manuscript, we used ChatGPT-6 and Claude Opus 5.5 for language editing, consistency checks, proofreading, and coding assistance. We have reviewed all changes and take full responsibility for the content of the manuscript.
 \vspace{-0.7em}

 \clearpage
\newpage

\appendix 
\numberwithin{equation}{section} 
\numberwithin{figure}{section} 
\numberwithin{table}{section} 

\setcounter{secnumdepth}{3}
\setcounter{tocdepth}{3}
\titleformat{\section}{\normalfont\large\bfseries}{\thesection}{1em}{}
\titleformat{\subsection}{\normalfont\normalsize\bfseries}{\thesubsection}{1em}{}
\titleformat{\subsubsection}{\normalfont\normalsize\itshape}{\thesubsubsection}{1em}{} 
{\centering{\large \bfseries Supplementary Material }}

\section{Empirical construction and supplementary evidence}\label{app_empirical_details}

\subsection{Return-index construction and risk-free accumulation}\label{app_return_construction}
This subsection supplies the data-construction details behind Section~\ref{subsec_data}. The SPY total-return index combines one-minute TAQ prices with CRSP daily returns. CRSP returns including dividends are compounded into daily index levels, and intraday prices are adjusted so each closing value matches this index. Dividends are credited before the first intraday observation, held as cash during the day, and reinvested at the close.\par
Risk-free growth is accumulated in calendar time, although the return curves are aligned in normalized trading time. Recall that $\tau_t(s)$ is the calendar time corresponding to normalized time $s$ for event $t$, as in Section~\ref{subsec_data}. For monthly risk-free return $R_m^f$, month length $L_m$, and the duration $\Delta_{tm}(s)$ between $\tau_t(0)$ and $\tau_t(s)$ that falls in month $m$, set
\begin{equation}
B_t(s)=\prod_m(1+R_m^f)^{\Delta_{tm}(s)/L_m}. \label{eq_riskfree_growth}
\end{equation}
The duration and month length use the same units. Substituting this growth factor into \eqref{eq_empirical_return_curve} gives the cumulative excess log-return curve. Figures~\ref{fig:fomc-window-24h} and~\ref{fig:fomc-riskfree-24h} illustrate the extended-window timing and risk-free accumulation. The supplementary results below use the windows identified in their captions.

\subsection{Additional tables and figures}\label{SupA2}
Recall that the subscripts $\TikhIdx$ and $\RidgeIdx$ denote Tikhonov and ridge weighting, respectively. In directional tables, the same labels refer to the studentized projected statistics. As in the main paper, the regularized tests use the sample mean $\widetilde\gamma=\bar y$ in the weighted second moment.

\begin{figure}[h!]
\centering
\begin{tikzpicture}[x=0.9cm,y=1cm,font=\small,>=Stealth]

  \draw[<->] (0,1.15) -- (3.8,1.15)
    node[midway,above] {Previous trading day};
  \draw[<->] (4.2,1.15) -- (7.8,1.15)
    node[midway,above] {Announcement day};
  \draw[<->] (8.2,1.15) -- (12,1.15)
    node[midway,above] {Next trading day};

  \draw (-0.15,0) -- (3.82,0);
  \draw (4.18,0) -- (7.82,0);
  \draw[->] (8.18,0) -- (12.3,0);

  \foreach \x in {4,8} {
    \draw (\x-0.16,-0.10) -- (\x-0.04,0.10);
    \draw (\x+0.04,-0.10) -- (\x+0.16,0.10);
  }
  \foreach \x in {0,6,12}
    \draw (\x,-0.08) -- (\x,0.08);

  \draw[densely dashed] (6,0.12) -- (6,0.55);
  \node[above] at (6,0.55) {FOMC announcement $T_t$};

  \node[below=6pt] at (0,0)  {$s=0$};
  \node[below=6pt] at (4,0)  {$s=\tfrac13$};
  \node[below=6pt] at (6,0)  {$s=\tfrac12$};
  \node[below=6pt] at (8,0)  {$s=\tfrac23$};
  \node[below=6pt] at (12,0) {$s=1$};

\end{tikzpicture}
\caption{\footnotesize The default three-trading-day window around an FOMC announcement.
Each session occupies one third of the normalized domain. The pre- and
post-announcement portions of the announcement day are rescaled separately,
placing the announcement at $s=0.5$. Double slashes indicate compressed
market closures; changes from the previous close to the next session's first
observed bar are retained.}
\label{fig:fomc-window-24h}
\end{figure}
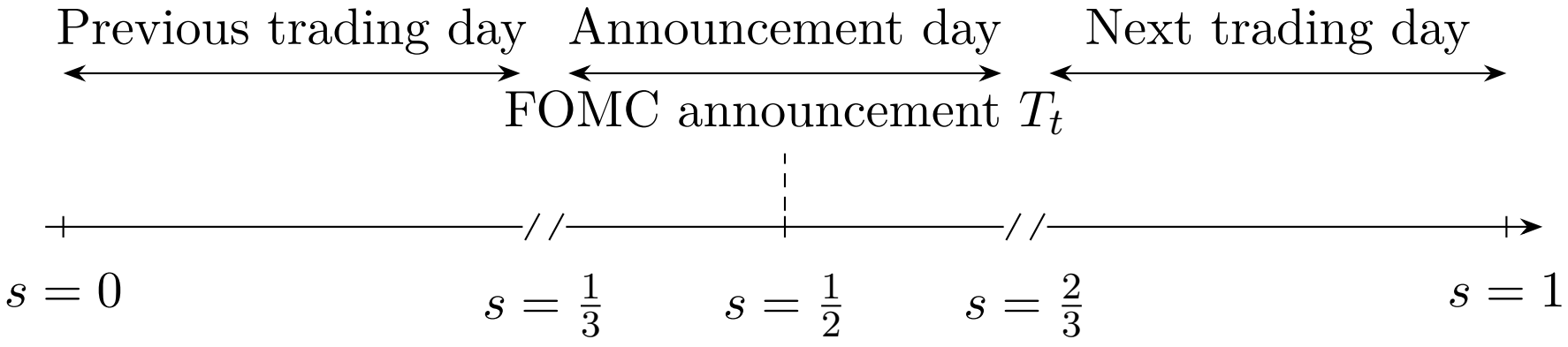

\begin{figure}[h!]
\centering
\begin{tikzpicture}[
  x=1.05cm,y=1cm,font=\small,>=Stealth,
  span/.style={
    decorate,
    decoration={brace,mirror,amplitude=4pt}
  }
]

  \node at (3.25,0.85) {Month $m$};
  \node at (8.25,0.85) {Month $m+1$};
  \node[above] at (6.5,1.25) {Month boundary};
  \draw[densely dashed] (6.5,-0.1) -- (6.5,1.2);

  \draw[->,gray] (-0.25,0) -- (10.35,0);
  \draw[very thick,blue!65!black] (0,0) -- (6.5,0);
  \draw[very thick,orange!80!black] (6.5,0) -- (8.5,0);

  \foreach \x in {0,6.5,8.5,10}
    \draw (\x,-0.08) -- (\x,0.08);
  \fill (8.5,0) circle (2pt);

  \node[above=5pt] at (0,0)   {$\tau_t(0)$};
  \node[above=5pt] at (8.5,0) {$\tau_t(s)$};
  \node[above=5pt] at (10,0)  {$\tau_t(1)$};

  \node[below=5pt] at (0,0)   {$s=0$};
  \node[below=5pt] at (8.5,0) {$s$};
  \node[below=5pt] at (10,0)  {$s=1$};

  \draw[span,blue!65!black] (0,-0.7) -- (6.5,-0.7)
    node[midway,below=7pt] {$\Delta_{tm}(s)$};
  \draw[span,orange!80!black] (6.5,-0.7) -- (8.5,-0.7)
    node[midway,below=7pt] {$\Delta_{t,m+1}(s)$};

  \node at (5,-1.8) {$\displaystyle
    B_t(s)
    =(1+R_m^f)^{\Delta_{tm}(s)/L_m}
     (1+R_{m+1}^f)^{\Delta_{t,m+1}(s)/L_{m+1}}
  $};

\end{tikzpicture}
\caption{\footnotesize  Risk-free accumulation when the event window
crosses a calendar-month boundary. The highlighted segments end at
$\tau_t(s)$. The denominators $L_m$ and $L_{m+1}$ are the lengths of
the entire calendar months.}
\label{fig:fomc-riskfree-24h}
\end{figure}
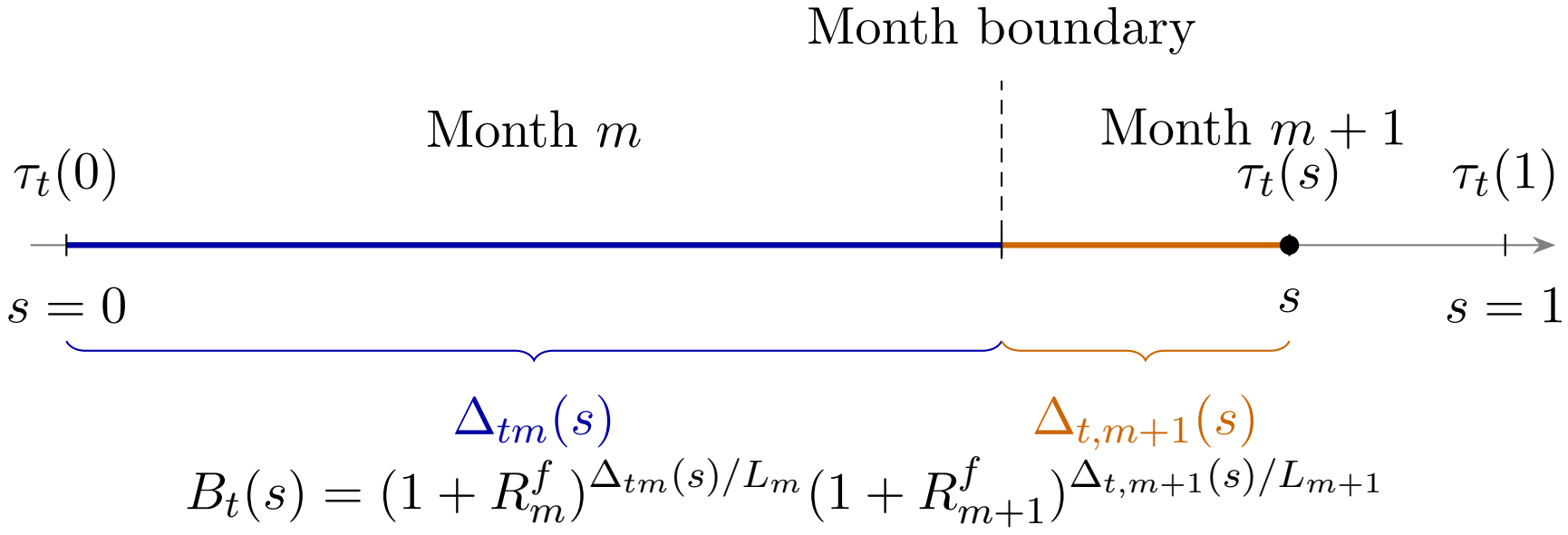

\begin{figure}[h!]
    \centering
    \caption{Functional Coefficient Estimates (three-day window)}\label{fig:coef-est-3d}
    \begin{subfigure}[t]{0.49\linewidth}
        \centering
         \caption{ Panel A  } 
         \includegraphics[width=\linewidth,trim={0 0 0 0mm},clip]{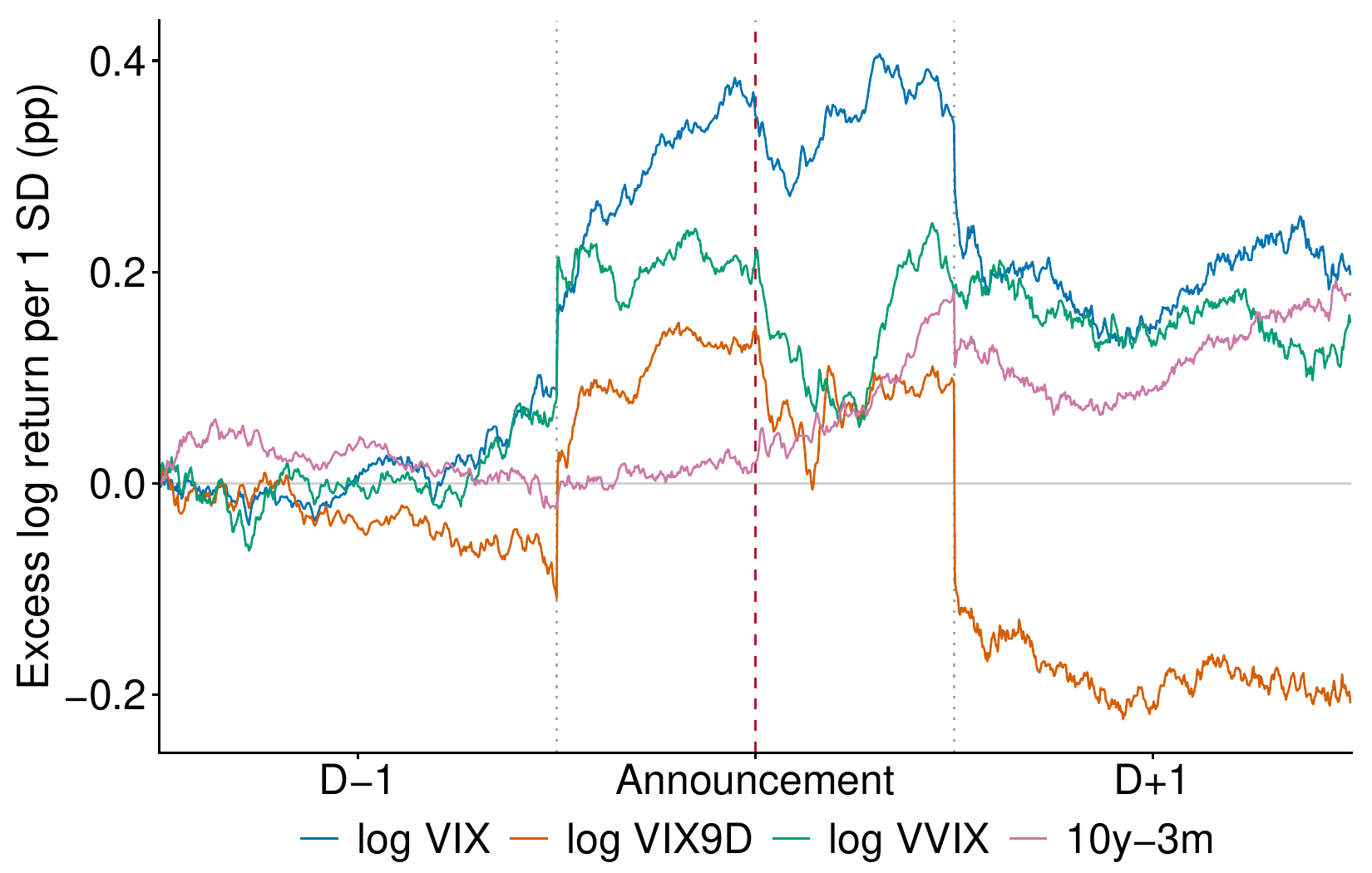}
    \end{subfigure}
    \hfill
    \begin{subfigure}[t]{0.49\linewidth}
        \centering
         \caption{Panel B }   
\includegraphics[width=\linewidth,trim={0 0 0 0mm},clip]{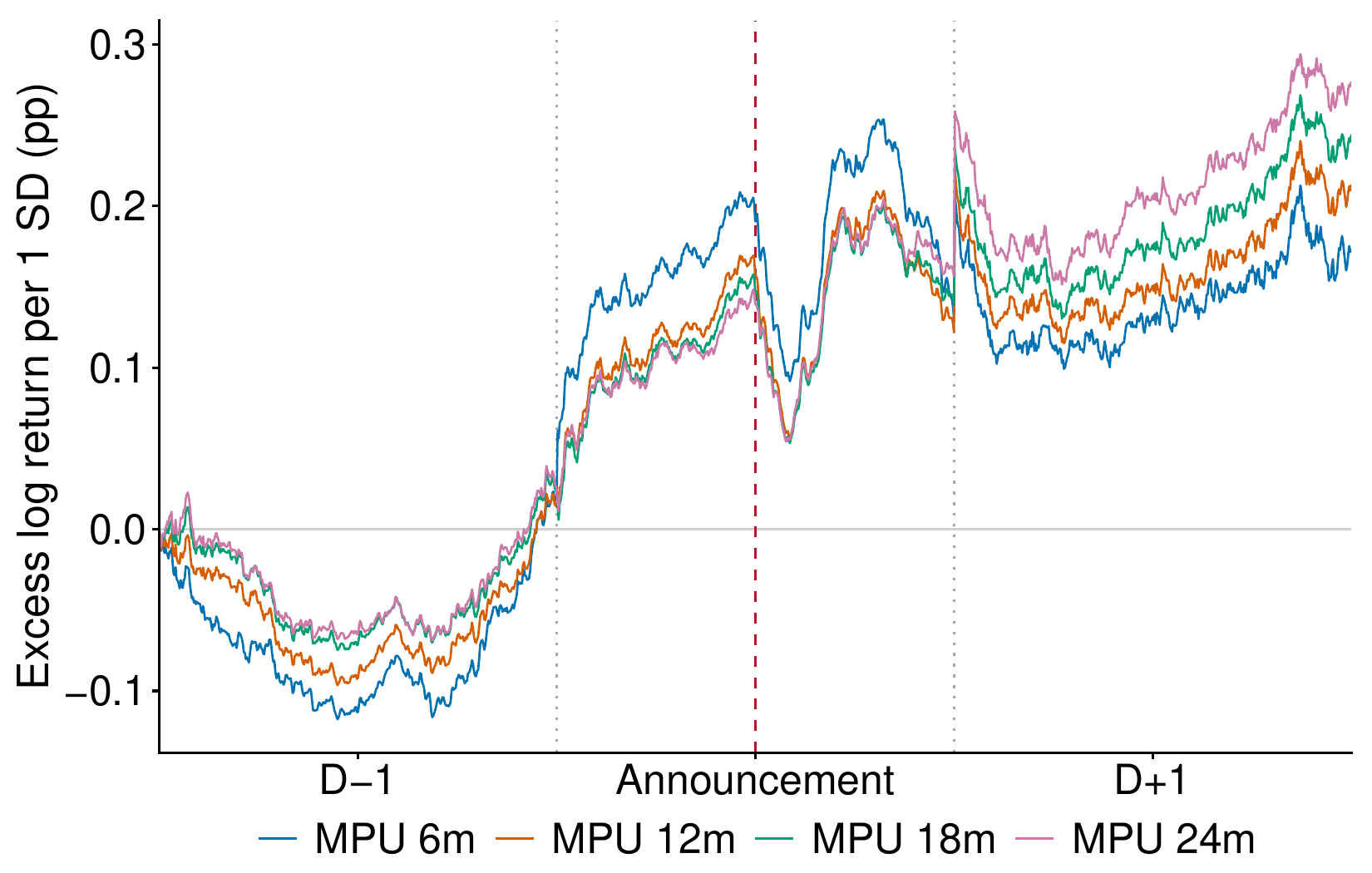}
    \end{subfigure}
  \flushleft{{\footnotesize  \textit{Notes:} The figure shows estimated functional coefficients for different predictors. Panel A reports the coefficients for log VIX, log VIX9D, log VVIX, and 10y--3m, whereas Panel B reports those for MPU at different horizons. The full sample covers 207 FOMC announcements from January 2000 to December 2025. Each coefficient function is estimated separately using all available observations for the corresponding predictor.}} 
\end{figure}

\begin{figure}[h!]
    \centering
    \caption{Functional Coefficient Estimates (1994-2025)}\label{fig:coef-est-1d-1994}
    \begin{subfigure}[t]{0.49\linewidth}
        \centering
         \caption{ Panel A  } 
         \includegraphics[width=\linewidth,trim={0 0 0 0mm},clip]{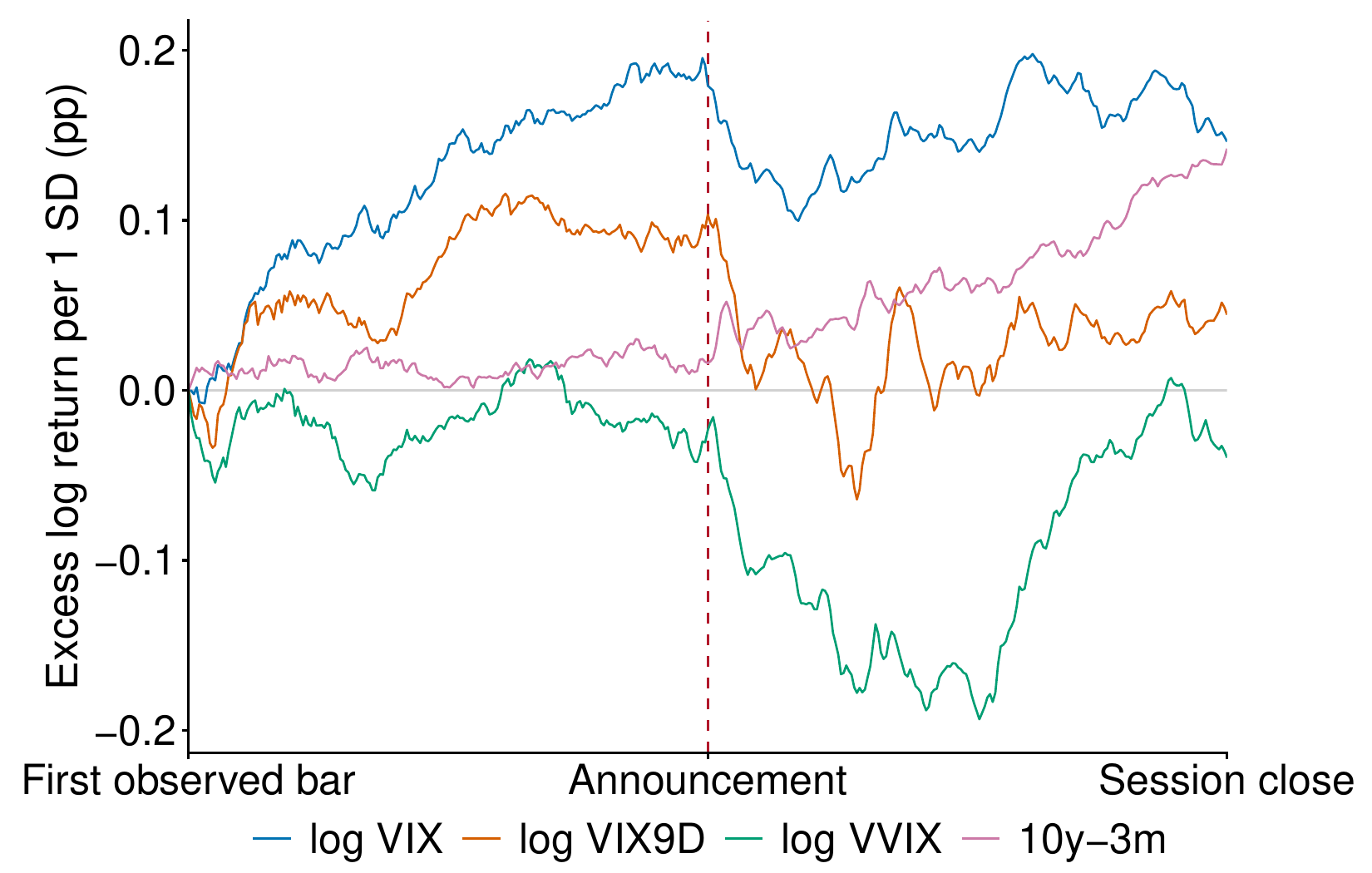}
    \end{subfigure}
    \hfill
    \begin{subfigure}[t]{0.49\linewidth}
        \centering
         \caption{Panel B }   
\includegraphics[width=\linewidth,trim={0 0 0 0mm},clip]{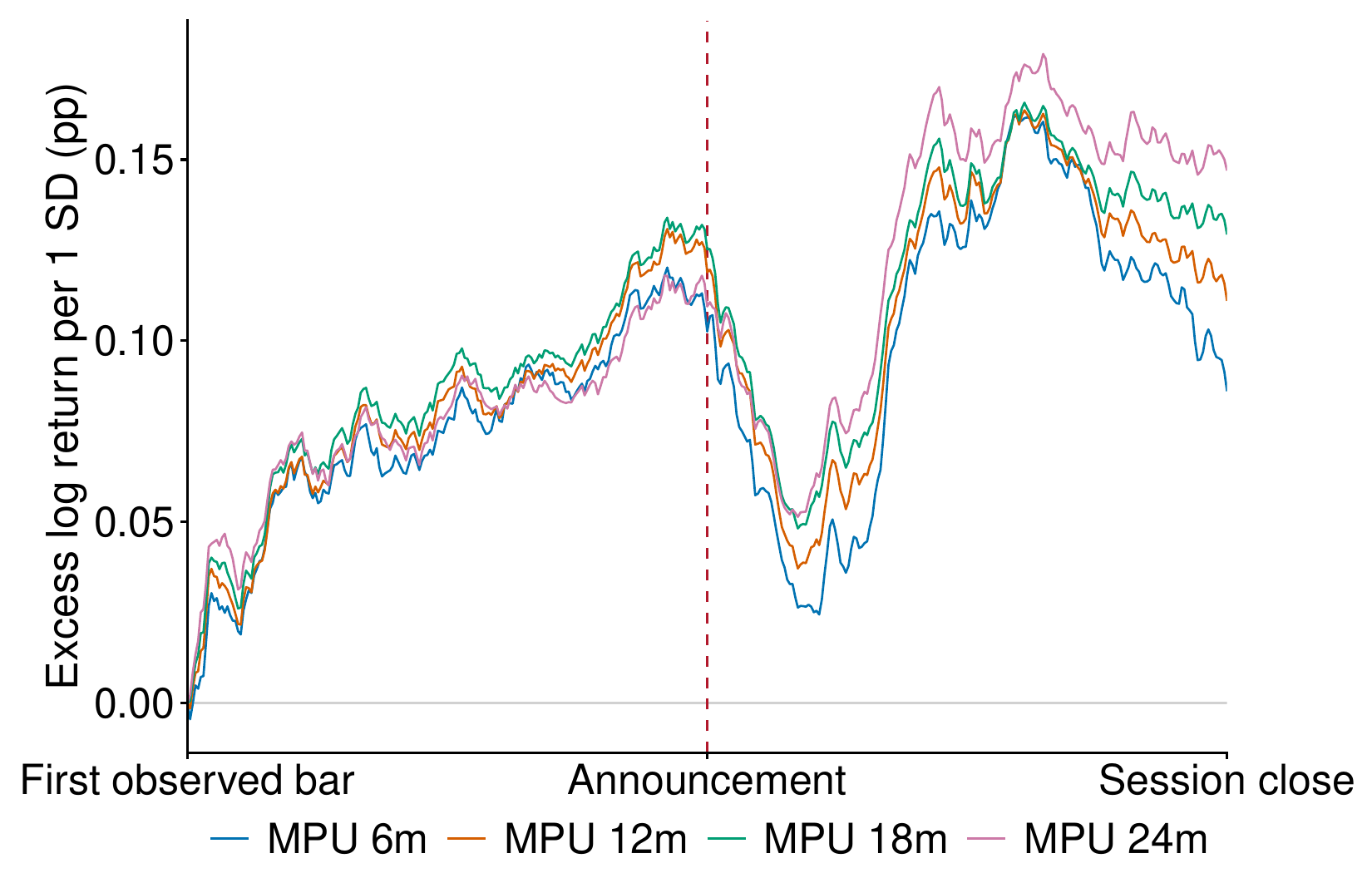}
    \end{subfigure}
  \flushleft{{\footnotesize  \textit{Notes:} The figure shows estimated functional coefficients for different predictors. Panel A reports the coefficients for log VIX, log VIX9D, log VVIX, and 10y--3m, whereas Panel B reports those for MPU at different horizons. The full sample covers  from January 1994 to December 2025. Each coefficient function is estimated separately using all available observations for the corresponding predictor.}} 
\end{figure}

\begin{table}[h!]
\centering
\caption{Global p-values for SPY excess returns: three-day windows}\label{table1ref}
\footnotesize
\setlength{\tabcolsep}{4pt}
\renewcommand{\arraystretch}{1.1}
\resizebox{\ifdim\width>\linewidth\linewidth\else\width\fi}{!}{%
\begin{tabular}{lcccccccccc}
\toprule 
Test & DE & B/M & NTIS & TBL & LTY & TMS & 10y-3m & DFY & INFL & LTR \\
\midrule
\multicolumn{11}{c}{\textit{Full curve}} \\
$\widetilde{S}(0)$ & \textbf{0.0002} & \textbf{0.0392} & \textbf{0.0074} & 0.1152 & \textbf{0.0006} & 0.0818 & 0.0880 & \textbf{0.0000} & 0.4106 & 0.0734 \\
$\widetilde{S}_{\mathsf{T}}(0.5)$ & \textbf{0.0000} & \textbf{0.0286} & \textbf{0.0070} & 0.1156 & \textbf{0.0006} & 0.0830 & 0.0898 & \textbf{0.0000} & 0.5128 & \textbf{0.0446} \\
$\widetilde{S}_{\mathsf{R}}(0.5)$ & \textbf{0.0004} & 0.0548 & \textbf{0.0198} & 0.1154 & \textbf{0.0006} & 0.0796 & 0.0824 & \textbf{0.0000} & 0.3822 & 0.0876 \\
\addlinespace[0.3em]
\multicolumn{11}{c}{\textit{Pre-announcement curve}} \\
$\widetilde{S}(0)$ & \textbf{0.0004} & 0.8960 & \textbf{0.0264} & 0.5326 & \textbf{0.0004} & 0.3076 & 0.3830 & \textbf{0.0004} & 0.0874 & 0.3066 \\
$\widetilde{S}_{\mathsf{T}}(0.5)$ & \textbf{0.0000} & 0.8880 & \textbf{0.0206} & 0.5522 & \textbf{0.0006} & 0.2728 & 0.3404 & \textbf{0.0000} & 0.0668 & 0.2998 \\
$\widetilde{S}_{\mathsf{R}}(0.5)$ & \textbf{0.0018} & 0.8978 & 0.0534 & 0.5286 & \textbf{0.0004} & 0.3222 & 0.3972 & \textbf{0.0008} & 0.0912 & 0.3086 \\
\addlinespace[0.3em]
\multicolumn{11}{c}{\textit{Post-announcement curve}} \\
$\widetilde{S}(0)$ & 0.0676 & 0.1954 & 0.1140 & \textbf{0.0494} & 0.2868 & 0.3274 & 0.2094 & 0.0534 & 0.5098 & 0.1108 \\
$\widetilde{S}_{\mathsf{T}}(0.5)$ & \textbf{0.0420} & 0.1954 & 0.1166 & 0.0526 & 0.3642 & 0.3426 & 0.2334 & 0.0976 & 0.4978 & 0.1302 \\
$\widetilde{S}_{\mathsf{R}}(0.5)$ & 0.1566 & 0.2034 & 0.1162 & \textbf{0.0496} & 0.2522 & 0.3150 & 0.1888 & 0.1276 & 0.5098 & 0.1216 \\
\addlinespace[0.3em]\midrule
$T$ & 207 & 207 & 207 & 207 & 207 & 207 & 207 & 207 & 207 & 207 \\
\midrule
Test & DFR & SVAR & log VIX & log VIX9D & log VVIX & log OVX & MPU 6m & MPU 12m & MPU 18m & MPU 24m \\
\midrule
\multicolumn{11}{c}{\textit{Full curve}} \\
$\widetilde{S}(0)$ & 0.3194 & 0.5010 & \textbf{0.0282} & 0.1912 & 0.0996 & 0.0530 & \textbf{0.0314} & \textbf{0.0066} & \textbf{0.0010} & \textbf{0.0028} \\
$\widetilde{S}_{\mathsf{T}}(0.5)$ & 0.3554 & 0.5578 & \textbf{0.0404} & 0.2864 & 0.1444 & 0.0514 & 0.0728 & \textbf{0.0080} & \textbf{0.0010} & \textbf{0.0028} \\
$\widetilde{S}_{\mathsf{R}}(0.5)$ & 0.3072 & 0.4816 & \textbf{0.0248} & 0.1496 & 0.0744 & 0.0538 & \textbf{0.0230} & \textbf{0.0052} & \textbf{0.0010} & \textbf{0.0032} \\
\addlinespace[0.3em]
\multicolumn{11}{c}{\textit{Pre-announcement curve}} \\
$\widetilde{S}(0)$ & 0.1228 & 0.0832 & \textbf{0.0002} & \textbf{0.0028} & 0.2472 & \textbf{0.0002} & \textbf{0.0090} & \textbf{0.0002} & \textbf{0.0002} & \textbf{0.0020} \\
$\widetilde{S}_{\mathsf{T}}(0.5)$ & 0.1012 & 0.0968 & \textbf{0.0002} & \textbf{0.0020} & 0.2146 & \textbf{0.0002} & \textbf{0.0082} & \textbf{0.0002} & \textbf{0.0002} & \textbf{0.0026} \\
$\widetilde{S}_{\mathsf{R}}(0.5)$ & 0.1284 & 0.0796 & \textbf{0.0002} & \textbf{0.0030} & 0.2732 & \textbf{0.0004} & \textbf{0.0092} & \textbf{0.0002} & \textbf{0.0002} & \textbf{0.0018} \\
\addlinespace[0.3em]
\multicolumn{11}{c}{\textit{Post-announcement curve}} \\
$\widetilde{S}(0)$ & 0.1704 & 0.5412 & 0.7558 & 0.1160 & \textbf{0.0088} & 0.4826 & 0.1634 & 0.4024 & 0.1028 & 0.1456 \\
$\widetilde{S}_{\mathsf{T}}(0.5)$ & 0.1902 & 0.5196 & 0.7828 & 0.1178 & \textbf{0.0084} & 0.5412 & 0.3172 & 0.5492 & 0.1890 & 0.2198 \\
$\widetilde{S}_{\mathsf{R}}(0.5)$ & 0.1800 & 0.5544 & 0.7190 & 0.1164 & \textbf{0.0096} & 0.4596 & 0.1036 & 0.2468 & 0.0782 & 0.1174 \\
\addlinespace[0.3em] \midrule
$T$ & 207 & 207 & 207 & 119 & 156 & 130 & 207 & 207 & 207 & 207 \\
\bottomrule
\end{tabular}}
\par\smallskip
\begin{minipage}{\linewidth}
\footnotesize
\footnotesize
\textit{Note:} P-values are computed as in Section~\ref{subsec_feasible_critical_values} using 5000 iterations, and values below 0.05 are shown in bold. $\widetilde{\ST}(0)$ does not depend on $k$. $T$ is the number of FOMC announcements used for each predictor. The full, pre-announcement, and post-announcement analyses cover the announcement-day intervals \([1/3,2/3]\), \([1/3,1/2]\), and \([1/2,2/3]\), respectively, within the normalized three-day window shown in Figure~\ref{fig:fomc-window-24h}. The full and pre-announcement curves are rebased to zero at the first observation of the announcement day, while the post-announcement curve is rebased to zero at the announcement as \(y_t(s)-y_t(1/2)\). Predictors are observed before the start of the three-day window. The overall sample period runs from January 2000 to December 2025.
\end{minipage}
\end{table}

\begin{table}[h!]
\centering
\caption{Directional SPY excess-return results:  Announcement-day predictability in three-day windows  }
\footnotesize
\setlength{\tabcolsep}{4pt}
\renewcommand{\arraystretch}{1.1}
\resizebox{\ifdim\width>\linewidth\linewidth\else\width\fi}{!}{%
\begin{tabular}{lcccccccccc}
\toprule 
Test & DE & B/M & NTIS & TBL & LTY & TMS & 10y-3m & DFY & INFL & LTR \\
\midrule
\multicolumn{11}{c}{\textit{Pre-announcement curve}} \\
Estimate & 0.2757 & -0.0811 & -3.0352 & 1.7044 & 6.0701 & 1.8169 & 1.8907 & 26.6803 & 11.4003 & 1.9741 \\
$\widetilde{S}(0)$ & \textbf{0.0003} & 0.9063 & \textbf{0.0264} & 0.5650 & \textbf{0.0014} & 0.2372 & 0.2843 & \textbf{0.0009} & 0.0658 & 0.2616 \\
$\widetilde{S}_{\mathsf{T}}(0.5)$ & \textbf{0.0000} & 0.9039 & \textbf{0.0172} & 0.5736 & \textbf{0.0013} & 0.2309 & 0.2770 & \textbf{0.0001} & 0.0640 & 0.2648 \\
$\widetilde{S}_{\mathsf{R}}(0.5)$ & \textbf{0.0014} & 0.9069 & 0.0524 & 0.5631 & \textbf{0.0015} & 0.2392 & 0.2865 & \textbf{0.0020} & 0.0662 & 0.2608 \\
$W_{\mathrm{IVX}}$ & \textbf{0.0000} & 0.2014 & \textbf{0.0003} & 0.8250 & \textbf{0.0141} & 0.0692 & 0.0904 & \textbf{0.0000} & \textbf{0.0441} & \textbf{0.0265} \\
\addlinespace[0.3em]
\multicolumn{11}{c}{\textit{Post-announcement curve}} \\
Estimate & 0.1221 & 1.3315 & -3.6397 & -3.8305 & -2.9670 & 3.6439 & 4.6917 & 20.1632 & 6.3817 & -1.6723 \\
$\widetilde{S}(0)$ & 0.0794 & 0.1618 & 0.0806 & 0.0572 & 0.2883 & 0.3588 & 0.2605 & 0.0569 & 0.7920 & 0.1248 \\
$\widetilde{S}_{\mathsf{T}}(0.5)$ & 0.0512 & 0.1523 & 0.0636 & 0.0524 & 0.3297 & 0.3625 & 0.2627 & 0.0957 & 0.7998 & 0.1257 \\
$\widetilde{S}_{\mathsf{R}}(0.5)$ & 0.1418 & 0.1677 & 0.0858 & 0.0607 & 0.2725 & 0.3532 & 0.2562 & 0.1215 & 0.7887 & 0.1555 \\
$W_{\mathrm{IVX}}$ & 0.3171 & 0.0926 & 0.2229 & 0.1468 & 0.3415 & 0.2188 & 0.1710 & 0.1380 & 0.6580 & 0.2584 \\
\addlinespace[0.3em]\midrule
$T$ & 207 & 207 & 207 & 207 & 207 & 207 & 207 & 207 & 207 & 207 \\
\midrule
Test & DFR & SVAR & log VIX & log VIX9D & log VVIX & log OVX & MPU 6m & MPU 12m & MPU 18m & MPU 24m \\
\midrule
\multicolumn{11}{c}{\textit{Pre-announcement curve}} \\
Estimate & -2.0213 & 13.5543 & 0.3644 & 0.2198 & -0.1503 & 0.1765 & 0.3555 & 0.2528 & 0.2269 & 0.2156 \\
$\widetilde{S}(0)$ & 0.9819 & 0.2032 & 0.1489 & 0.9640 & 0.2697 & \textbf{0.0033} & 0.7931 & \textbf{0.0000} & \textbf{0.0000} & \textbf{0.0000} \\
$\widetilde{S}_{\mathsf{T}}(0.5)$ & 0.9799 & 0.2193 & 0.1427 & 0.9639 & 0.2085 & \textbf{0.0024} & 0.7935 & \textbf{0.0000} & \textbf{0.0000} & \textbf{0.0000} \\
$\widetilde{S}_{\mathsf{R}}(0.5)$ & 0.9823 & 0.1998 & 0.1502 & 0.9640 & 0.3111 & \textbf{0.0035} & 0.7930 & \textbf{0.0000} & \textbf{0.0000} & \textbf{0.0000} \\
$W_{\mathrm{IVX}}$ & 0.3588 & \textbf{0.0002} & \textbf{0.0000} & \textbf{0.0004} & 0.4253 & \textbf{0.0031} & \textbf{0.0016} & \textbf{0.0007} & \textbf{0.0003} & \textbf{0.0002} \\
\addlinespace[0.3em]
\multicolumn{11}{c}{\textit{Post-announcement curve}} \\
Estimate & 1.8706 & 1.5661 & -0.0010 & -0.2092 & -0.4620 & -0.1615 & -0.0268 & -0.0174 & -0.0040 & 0.0229 \\
$\widetilde{S}(0)$ & 0.2635 & 0.4716 & 0.8390 & 0.1176 & \textbf{0.0340} & 0.1348 & 0.5614 & 0.9689 & 0.5755 & 0.9705 \\
$\widetilde{S}_{\mathsf{T}}(0.5)$ & 0.2658 & 0.4632 & 0.8405 & 0.1180 & \textbf{0.0376} & 0.1291 & 0.5622 & 0.9684 & 0.6059 & 0.9735 \\
$\widetilde{S}_{\mathsf{R}}(0.5)$ & 0.2949 & 0.4778 & 0.8419 & 0.1195 & \textbf{0.0332} & 0.1360 & 0.5600 & 0.9678 & 0.5643 & 0.9691 \\
$W_{\mathrm{IVX}}$ & 0.5270 & 0.7598 & 0.7759 & 0.0535 & 0.1416 & 0.2868 & 0.9831 & 0.9471 & 0.9978 & 0.9179 \\
\addlinespace[0.3em] \midrule
$T$ & 207 & 207 & 207 & 119 & 156 & 130 & 207 & 207 & 207 & 207 \\
\bottomrule
\end{tabular}}
\par\smallskip
\begin{minipage}{\linewidth}
\footnotesize
\textit{Note:} Pre- and post-announcement refer to the announcement-day intervals \((1/3,1/2]\) and \((1/2,2/3]\), respectively, within the normalized three-day window shown in Figure~\ref{fig:fomc-window-24h}. The pre-announcement curve is rebased to zero at the first observation of the announcement day, while the post-announcement curve is rebased to zero at the announcement as \(y_t(s)-y_t(1/2)\). Predictors are observed before the start of the three-day window. Estimate reports the weighted slope for the corresponding interval, computed as in the note to Table~2. Rows below Estimate report \(p\)-values, with values below 0.05 shown in bold. IVX uses the intercept correction of \citet{KostakisMagdalinosStamatogiannis2015}, and its \(p\)-values are computed using the \(\chi_1^2\) distribution.
\end{minipage}
\end{table}

\begin{table}[h!]
\centering
\caption{Global p-values for SPY excess returns: announcement date window (1994--2025)}\label{table3ref}
\footnotesize
\setlength{\tabcolsep}{4pt}
\renewcommand{\arraystretch}{1.1}
\resizebox{\ifdim\width>\linewidth\linewidth\else\width\fi}{!}{%
\begin{tabular}{lcccccccccc}
\toprule  
Test & DE & B/M & NTIS & TBL & LTY & TMS & 10y-3m & DFY & INFL & LTR \\
\midrule
\multicolumn{11}{c}{\textit{Full curve}} \\
$\widetilde{S}(0)$ & \textbf{0.0002} & 0.1164 & 0.0808 & 0.1582 & \textbf{0.0070} & 0.1440 & 0.1396 & \textbf{0.0000} & 0.4034 & 0.1212 \\
$\widetilde{S}_{\mathsf{T}}(0.5)$ & \textbf{0.0000} & 0.1046 & 0.0558 & 0.1514 & \textbf{0.0098} & 0.1352 & 0.1350 & \textbf{0.0000} & 0.4742 & 0.0926 \\
$\widetilde{S}_{\mathsf{R}}(0.5)$ & \textbf{0.0002} & 0.1414 & 0.0982 & 0.1606 & \textbf{0.0064} & 0.1532 & 0.1432 & \textbf{0.0000} & 0.3814 & 0.1370 \\
\addlinespace[0.3em]
\multicolumn{11}{c}{\textit{Pre-announcement curve}} \\
$\widetilde{S}(0)$ & \textbf{0.0004} & 0.4510 & 0.1678 & 0.3782 & \textbf{0.0060} & 0.5560 & 0.7862 & \textbf{0.0002} & 0.0746 & 0.7168 \\
$\widetilde{S}_{\mathsf{T}}(0.5)$ & \textbf{0.0000} & 0.4560 & 0.1210 & 0.4036 & \textbf{0.0084} & 0.4798 & 0.7274 & \textbf{0.0000} & 0.0612 & 0.6922 \\
$\widetilde{S}_{\mathsf{R}}(0.5)$ & \textbf{0.0018} & 0.4484 & 0.1910 & 0.3738 & \textbf{0.0050} & 0.5866 & 0.8028 & \textbf{0.0010} & 0.0790 & 0.7212 \\
\addlinespace[0.3em]
\multicolumn{11}{c}{\textit{Post-announcement curve}} \\
$\widetilde{S}(0)$ & \textbf{0.0450} & 0.1968 & \textbf{0.0382} & 0.1488 & 0.0924 & 0.2098 & 0.1422 & \textbf{0.0286} & 0.4004 & 0.0988 \\
$\widetilde{S}_{\mathsf{T}}(0.5)$ & \textbf{0.0264} & 0.2112 & \textbf{0.0412} & 0.1584 & 0.1186 & 0.2046 & 0.1422 & \textbf{0.0488} & 0.4080 & 0.1246 \\
$\widetilde{S}_{\mathsf{R}}(0.5)$ & 0.1178 & 0.1926 & \textbf{0.0440} & 0.1450 & 0.0816 & 0.2050 & 0.1380 & 0.0798 & 0.3978 & 0.1172 \\
\addlinespace[0.3em]\midrule
$T$ & 255 & 255 & 255 & 255 & 255 & 255 & 255 & 255 & 255 & 255 \\
\midrule
Test & DFR & SVAR & log VIX & log VIX9D & log VVIX & log OVX & MPU 6m & MPU 12m & MPU 18m & MPU 24m \\
\midrule
\multicolumn{11}{c}{\textit{Full curve}} \\
$\widetilde{S}(0)$ & 0.2784 & 0.5662 & 0.0610 & 0.1850 & 0.0652 & 0.0638 & 0.0726 & \textbf{0.0070} & \textbf{0.0004} & \textbf{0.0004} \\
$\widetilde{S}_{\mathsf{T}}(0.5)$ & 0.3108 & 0.6206 & 0.1598 & 0.2586 & 0.0886 & 0.0630 & 0.1188 & \textbf{0.0084} & \textbf{0.0004} & \textbf{0.0004} \\
$\widetilde{S}_{\mathsf{R}}(0.5)$ & 0.2676 & 0.5446 & \textbf{0.0380} & 0.1426 & 0.0520 & 0.0648 & 0.0554 & \textbf{0.0054} & \textbf{0.0004} & \textbf{0.0004} \\
\addlinespace[0.3em]
\multicolumn{11}{c}{\textit{Pre-announcement curve}} \\
$\widetilde{S}(0)$ & 0.1048 & 0.1246 & \textbf{0.0002} & \textbf{0.0008} & 0.2560 & \textbf{0.0002} & \textbf{0.0046} & \textbf{0.0000} & \textbf{0.0000} & \textbf{0.0004} \\
$\widetilde{S}_{\mathsf{T}}(0.5)$ & 0.0736 & 0.1354 & \textbf{0.0004} & \textbf{0.0006} & 0.2694 & \textbf{0.0002} & \textbf{0.0046} & \textbf{0.0000} & \textbf{0.0000} & \textbf{0.0004} \\
$\widetilde{S}_{\mathsf{R}}(0.5)$ & 0.1120 & 0.1216 & \textbf{0.0002} & \textbf{0.0010} & 0.2508 & \textbf{0.0004} & \textbf{0.0046} & \textbf{0.0000} & \textbf{0.0000} & \textbf{0.0004} \\
\addlinespace[0.3em]
\multicolumn{11}{c}{\textit{Post-announcement curve}} \\
$\widetilde{S}(0)$ & 0.1230 & 0.5876 & 0.4292 & \textbf{0.0410} & \textbf{0.0114} & 0.2962 & 0.4112 & 0.5094 & 0.1290 & \textbf{0.0436} \\
$\widetilde{S}_{\mathsf{T}}(0.5)$ & 0.1354 & 0.5910 & 0.4334 & \textbf{0.0378} & \textbf{0.0084} & 0.2814 & 0.5802 & 0.6462 & 0.1780 & \textbf{0.0460} \\
$\widetilde{S}_{\mathsf{R}}(0.5)$ & 0.1284 & 0.5886 & 0.4386 & \textbf{0.0428} & \textbf{0.0138} & 0.3008 & 0.2768 & 0.3482 & 0.1108 & \textbf{0.0428} \\
\addlinespace[0.3em]\midrule
$T$ & 255 & 255 & 255 & 119 & 156 & 130 & 255 & 255 & 255 & 255 \\
\bottomrule
\end{tabular}}
\par\smallskip
\begin{minipage}{\linewidth}
\footnotesize
\textit{Note:} P-values are computed as in Section~\ref{subsec_feasible_critical_values} using 5000 iterations, and values below 0.05 are shown in bold.  $\widetilde{\ST}(0)$ does not depend on $k$. $T$ is the number of FOMC announcements used for each predictor. The full, pre-announcement, and post-announcement analyses cover $s \in [0,1]$, $[0,1/2]$, and $[1/2,1]$, respectively, with the announcement time normalized to $s=1/2$.   The post-announcement curve is rebased at the announcement as $y_t(s)-y_t(1/2)$. The overall sample period runs from January 1994 to December 2025.
\end{minipage}
\end{table}
 
\begin{table}[h!]
\centering
\caption{Directional SPY excess-return results: Pre/post Announcements (1994--2025)}\footnotesize
\setlength{\tabcolsep}{4pt}
\renewcommand{\arraystretch}{1.1}
\resizebox{\ifdim\width>\linewidth\linewidth\else\width\fi}{!}{%
\begin{tabular}{lcccccccccc}
\toprule 
Test & DE & B/M & NTIS & TBL & LTY & TMS & 10y-3m & DFY & INFL & LTR \\
\midrule
\multicolumn{11}{c}{\textit{Pre-announcement curve}} \\
Estimate & 0.2647 & -0.3245 & -1.6785 & 1.6963 & 3.6486 & 1.3078 & 1.1028 & 22.1694 & 9.7169 & 1.4839 \\
$\widetilde{S}(0)$ & \textbf{0.0004} & 0.8055 & 0.1388 & 0.4845 & \textbf{0.0172} & 0.3954 & 0.5377 & \textbf{0.0003} & 0.0600 & 0.5179 \\
$\widetilde{S}_{\mathsf{T}}(0.5)$ & \textbf{0.0000} & 0.8001 & 0.0800 & 0.4908 & \textbf{0.0206} & 0.3829 & 0.5232 & \textbf{0.0000} & 0.0580 & 0.5205 \\
$\widetilde{S}_{\mathsf{R}}(0.5)$ & \textbf{0.0015} & 0.8067 & 0.1631 & 0.4831 & \textbf{0.0164} & 0.3996 & 0.5418 & \textbf{0.0012} & 0.0604 & 0.5174 \\
$W_{\mathrm{IVX}}$ & \textbf{0.0000} & 0.5437 & \textbf{0.0002} & 0.3579 & \textbf{0.0148} & 0.3901 & 0.5301 & \textbf{0.0000} & 0.0653 & 0.0722 \\
\addlinespace[0.3em]
\multicolumn{11}{c}{\textit{Post-announcement curve}} \\
Estimate & 0.1297 & 1.4594 & -3.4649 & -3.4408 & -2.8573 & 3.3784 & 4.3803 & 20.2588 & 10.5846 & -1.6786 \\
$\widetilde{S}(0)$ & 0.0620 & 0.1230 & \textbf{0.0486} & 0.0573 & 0.0779 & 0.2236 & 0.1623 & \textbf{0.0364} & 0.6396 & 0.0996 \\
$\widetilde{S}_{\mathsf{T}}(0.5)$ & \textbf{0.0372} & 0.1177 & \textbf{0.0345} & 0.0628 & 0.1060 & 0.2199 & 0.1598 & 0.0509 & 0.6440 & 0.1159 \\
$\widetilde{S}_{\mathsf{R}}(0.5)$ & 0.1172 & 0.1246 & 0.0601 & 0.0559 & 0.0690 & 0.2156 & 0.1567 & 0.0841 & 0.6382 & 0.1308 \\
$W_{\mathrm{IVX}}$ & 0.1695 & \textbf{0.0071} & 0.1921 & 0.0589 & 0.1912 & 0.1126 & 0.0890 & 0.0775 & 0.4088 & 0.2398 \\
\addlinespace[0.3em]\midrule
$T$ & 255 & 255 & 255 & 255 & 255 & 255 & 255 & 255 & 255 & 255 \\
\midrule
Test & DFR & SVAR & log VIX & log VIX9D & log VVIX & log OVX & MPU 6m & MPU 12m & MPU 18m & MPU 24m \\
\midrule
\multicolumn{11}{c}{\textit{Pre-announcement curve}} \\
Estimate & -1.8079 & 13.2553 & 0.3478 & 0.1948 & -0.1269 & 0.1797 & 0.2945 & 0.2104 & 0.1961 & 0.1881 \\
$\widetilde{S}(0)$ & 0.7617 & 0.2508 & \textbf{0.0219} & 0.0720 & 0.2995 & \textbf{0.0228} & 0.2662 & \textbf{0.0000} & \textbf{0.0000} & \textbf{0.0000} \\
$\widetilde{S}_{\mathsf{T}}(0.5)$ & 0.7389 & 0.2646 & \textbf{0.0194} & 0.0704 & 0.2695 & \textbf{0.0203} & 0.2671 & \textbf{0.0000} & \textbf{0.0000} & \textbf{0.0000} \\
$\widetilde{S}_{\mathsf{R}}(0.5)$ & 0.7668 & 0.2480 & \textbf{0.0225} & 0.0723 & 0.3118 & \textbf{0.0233} & 0.2660 & \textbf{0.0000} & \textbf{0.0000} & \textbf{0.0000} \\
$W_{\mathrm{IVX}}$ & 0.1384 & \textbf{0.0000} & \textbf{0.0000} & \textbf{0.0017} & 0.4208 & \textbf{0.0018} & \textbf{0.0042} & \textbf{0.0018} & \textbf{0.0004} & \textbf{0.0002} \\
\addlinespace[0.3em]
\multicolumn{11}{c}{\textit{Post-announcement curve}} \\
Estimate & 2.1809 & 1.3389 & -0.0745 & -0.2256 & -0.4881 & -0.1547 & 0.0008 & -0.0153 & -0.0106 & 0.0507 \\
$\widetilde{S}(0)$ & 0.1843 & 0.5646 & 0.4124 & \textbf{0.0499} & 0.0776 & 0.0990 & 0.8294 & 0.8961 & 0.6572 & 0.8653 \\
$\widetilde{S}_{\mathsf{T}}(0.5)$ & 0.1861 & 0.5585 & 0.4186 & \textbf{0.0495} & 0.0833 & 0.0915 & 0.8282 & 0.8925 & 0.6811 & 0.8737 \\
$\widetilde{S}_{\mathsf{R}}(0.5)$ & 0.2079 & 0.5722 & 0.4225 & 0.0505 & 0.0764 & 0.1008 & 0.8250 & 0.8897 & 0.6502 & 0.8632 \\
$W_{\mathrm{IVX}}$ & 0.3055 & 0.9413 & 0.3837 & \textbf{0.0435} & 0.1091 & 0.2903 & 0.7036 & 0.8679 & 0.9468 & 0.6198 \\
\addlinespace[0.3em]\midrule
$T$ & 255 & 255 & 255 & 119 & 156 & 130 & 255 & 255 & 255 & 255 \\
\bottomrule
\end{tabular}}
\par\smallskip
\begin{minipage}{\linewidth}
\footnotesize
\textit{Note:} Rows below Estimate report p-values. P-values below 0.05 are bold. Estimate uses the weighted-slope formula in the note to Table~\ref{table_directional_1day}. IVX uses the intercept correction of \citet{KostakisMagdalinosStamatogiannis2015}. IVX p-values use the $\chi^2_1$ distribution.    
\end{minipage}
\end{table}

\clearpage

\section{Monte Carlo results}\label{sec_simulation}

This section examines the finite-sample size and power of the tests proposed in Section~\ref{sec_tests}, varying predictor persistence, stabilization, and signal direction.\par

We consider the unknown-intercept statistic $\widetilde{\ST}_k(\varpi)$, based on the centered and projected score $G_T^P$. Here $G_T^P=\widehat P G_T$, where $P$ projects orthogonally off $\spn\{\psi_\varepsilon\}$ and $\widehat P$ is its estimator in \eqref{eq_P_hat}. Also, $h_t^c=\omega(x_{t-1})-\bar\omega_T$, $\bar\omega_T=T^{-1}\sum_t\omega(x_{t-1})$, and $Q_T=\sum_t(h_t^c)^2$, as in \eqref{eq_applied_score}.

For comparison, let $\widehat{\ST}_k(\varpi)$ denote the known-intercept counterpart of $\widetilde{\ST}_k(\varpi)$. It uses the same quadratic-form construction but subtracts the known $\gamma$ from each response, uses uncentered weights $\omega(x_{t-1})$, and omits projection. Its score and second moment use $\sum_t\omega^2(x_{t-1})$ in place of $Q_T$ in their respective normalizations. The formal definition is given in Section~\ref{app_known_statistics} below.

We use the regression and predictor dynamics introduced in Section~\ref{sec_framework}, specifically \eqref{eq:outcome} and \eqref{eq:predictor}. At each $t$, we draw $u_{x,t}$ and $\varkappa_{t1},\ldots,\varkappa_{t,31}$ independently from $N(0,1)$, with independence also across $t$, and set
\begin{equation*}
\varepsilon_t=\psi_\varepsilon u_{x,t}+\zeta_t, \qquad
\zeta_t=\sum_{k=1}^{31}(0.6)^{k-1}\varkappa_{tk}\ell_k,
\end{equation*}
where $\ell_k$ is the $k$-th normalized Legendre polynomial basis function. The simulation represents the functional quantities in the span of these 31 basis functions. The predictor level $\mu_x$ is set to zero. We define $\gamma=\sum_{k=1}^{31}0.3^k\dot e_k\ell_k$ and $\beta=d_\beta\beta^\ast$, where
\begin{equation*}
\beta^\ast
=\sum_{k=1}^{5}0.5^k\ddot{\varkappa}_k\ell_{1:5,(k)}
+\sum_{k=6}^{31}0.5^k\ddot{\varkappa}_k\ell_{6:31,(k)}.
\end{equation*}
Here, $\dot e_k\overset{iid}{\sim}\mathrm{Unif}[0,1]$ and $\ddot{\varkappa}_k\overset{iid}{\sim}\mathcal N(0,1)$. The constant $d_\beta$ is chosen to obtain a specified value of $\Vert\beta\Vert$ in our investigation of power. We examine the cases where $\|\beta\|\in\{0,0.02,0.06,0.10\}$. In the definition of $\beta^\ast$, $\ell_{1:5,(k)}$ and $\ell_{6:31,(k)}$ denote randomly permuted basis functions within the sets $\{\ell_1,\ldots,\ell_5\}$ and $\{\ell_6,\ldots,\ell_{31}\}$, respectively. This construction, adapted from \cite{SeongSeo2025}, mitigates dependence of the results on particular functional forms for $\gamma$ and $\beta$.

Our baseline implementation uses the canonical weight $\omega(x)=x/(1+x^2)^{1/2}$.  We also experimented with a different weight,  $\omega(x)=\tanh(x/10)$, motivated by the alternative weighting scheme considered by \citet{CaiChenHongTsvetanov2026}, but the results are qualitatively similar. The results are omitted for brevity. We set $\psi_\varepsilon=0.5\ell_1$.  The sample size is either $T=250$ or $T=500$, and all results are based on 1,000 replications. For the Monte Carlo design, we set $\rho_T=1+\kappa/T$ with $\kappa\in\{-50,-10,-5,0,1,3\}$, following the local-to-unity simulation parameterization of \citet{phillips2016}. The grid covers a range of finite-sample persistence, from mean-reverting dynamics to an exact unit root and slightly explosive behavior. Persistence depends jointly on $\kappa$ and $T$: for example, $\kappa=-50$ gives $\rho_T=0.8$ at $T=250$ and $0.9$ at $T=500$. 

As in Section~\ref{subsec_applied_tests}, $k=\TikhIdx$ denotes Tikhonov weighting and $k=\RidgeIdx$ denotes ridge weighting. We consider five test statistics: the norm benchmark at $\varpi=0$ and the four combinations of $k\in\{\TikhIdx,\RidgeIdx\}$ and $\varpi\in\{0.5,0.9\}$. Positive values of $\varpi$ combine the penalized and norm components. At $\varpi=0$, the known-intercept statistic reduces to $\widehat{\ST}(0)$, the squared norm of its uncentered score, while the unknown-intercept statistic reduces to $\widetilde{\ST}(0)=\Vert G_T^P\Vert^2$. We suppress $k$ for these norm benchmarks.

 Tables~\ref{tab:size:known}--\ref{tab:size:unknown:ols} summarize the empirical size and power of the global tests across different values of the persistence parameter $\kappa$ at the nominal 5\% level. We compute global critical values using all 31 estimated eigenvalues and 200 draws from the reference distributions in Section~\ref{subsec_feasible_critical_values} (unknown intercept) and  Section~\ref{app_known_calibration} (known intercept).  The rows with $\|\beta\|=0$ report empirical size. The known-intercept benchmark is well calibrated, with empirical size ranging from 3.1\% to 6.1\%. For the centered projected procedure, empirical size is generally close to the nominal level when $\kappa<0$, although some underrejection is observed when $\kappa\geq 0$, particularly for $T=500$. Increasing $\varpi$ from $0.5$ to $0.9$ also tends to reduce empirical size slightly.

The results are broadly similar across the two choices of $\widetilde{\gamma}$, although $\widetilde{S}_{\mathsf R}(\varpi)$ tends to exhibit lower power when the sample mean is used, particularly for positive values of $\kappa$. For instance, when $T=250$, $\kappa=3$ and $\|\beta\|=0.02$, the empirical power of $\widetilde{S}_{\mathsf R}(0.9)$ is 54.1\% with the unrestricted OLS intercept and 45.1\% with the sample mean. Across all specifications, power increases with $\|\beta\|$ and $T$. When $\|\beta\|=0.10$ and $T=500$, empirical power exceeds 93\% in all cases and is close to unity for $\kappa\geq-10$. These findings are consistent with the consistency results established above.

\begin{table}[h!]
\centering
\caption{Global Predictability  Size and Power (Known Intercept)}
\footnotesize
\setlength{\tabcolsep}{2pt}
\begin{tabular*}{\linewidth}{@{\extracolsep{\fill}} c c *{10}{c} @{}}
\toprule
 & & \multicolumn{5}{c}{$T=250$} & \multicolumn{5}{c}{$T=500$} \\
\cmidrule(lr){3-7}\cmidrule(lr){8-12}
$\kappa$ & $\|\beta\|$ & $\widehat{S}(0)$ & $\widehat{S}_{\mathsf T}(0.5)$ & $\widehat{S}_{\mathsf R}(0.5)$ & $\widehat{S}_{\mathsf T}(0.9)$ & $\widehat{S}_{\mathsf R}(0.9)$ & $\widehat{S}(0)$ & $\widehat{S}_{\mathsf T}(0.5)$ & $\widehat{S}_{\mathsf R}(0.5)$ & $\widehat{S}_{\mathsf T}(0.9)$ & $\widehat{S}_{\mathsf R}(0.9)$ \\
\midrule 
\multirow{4}{*}{$-50$} & 0 & 0.047 & 0.051 & 0.051 & 0.051 & 0.045 & 0.052 & 0.058 & 0.054 & 0.049 & 0.050 \\
 & 0.02 & 0.068 & 0.079 & 0.068 & 0.074 & 0.068 & 0.124 & 0.124 & 0.128 & 0.129 & 0.123 \\
 & 0.06 & 0.233 & 0.241 & 0.237 & 0.240 & 0.251 & 0.749 & 0.799 & 0.795 & 0.812 & 0.815 \\
 & 0.10 & 0.621 & 0.673 & 0.673 & 0.678 & 0.685 & 0.998 & 0.998 & 0.999 & 0.999 & 0.998 \\
\addlinespace[4pt] \midrule
\multirow{4}{*}{$-10$} & 0 & 0.042 & 0.040 & 0.036 & 0.031 & 0.033 & 0.051 & 0.052 & 0.051 & 0.046 & 0.044 \\
 & 0.02 & 0.120 & 0.131 & 0.121 & 0.124 & 0.128 & 0.389 & 0.419 & 0.418 & 0.433 & 0.423 \\
 & 0.06 & 0.794 & 0.831 & 0.835 & 0.825 & 0.826 & 0.999 & 0.999 & 1.000 & 0.999 & 0.999 \\
 & 0.10 & 0.996 & 0.997 & 0.997 & 0.999 & 0.998 & 1.000 & 1.000 & 1.000 & 1.000 & 1.000 \\
\addlinespace[4pt] \midrule
\multirow{4}{*}{$-5$} & 0 & 0.043 & 0.046 & 0.041 & 0.042 & 0.047 & 0.051 & 0.055 & 0.055 & 0.051 & 0.045 \\
 & 0.02 & 0.201 & 0.217 & 0.210 & 0.206 & 0.206 & 0.639 & 0.679 & 0.677 & 0.683 & 0.673 \\
 & 0.06 & 0.943 & 0.956 & 0.954 & 0.948 & 0.954 & 1.000 & 1.000 & 1.000 & 1.000 & 1.000 \\
 & 0.10 & 1.000 & 1.000 & 1.000 & 1.000 & 1.000 & 1.000 & 1.000 & 1.000 & 1.000 & 1.000 \\
\addlinespace[4pt] \midrule
\multirow{4}{*}{$0$} & 0 & 0.051 & 0.061 & 0.048 & 0.051 & 0.050 & 0.056 & 0.056 & 0.054 & 0.056 & 0.051 \\
 & 0.02 & 0.650 & 0.674 & 0.671 & 0.666 & 0.665 & 0.943 & 0.948 & 0.949 & 0.946 & 0.944 \\
 & 0.06 & 0.997 & 0.998 & 0.996 & 0.995 & 0.995 & 1.000 & 1.000 & 1.000 & 1.000 & 1.000 \\
 & 0.10 & 1.000 & 1.000 & 1.000 & 1.000 & 1.000 & 1.000 & 1.000 & 1.000 & 1.000 & 1.000 \\
\addlinespace[4pt] \midrule
\multirow{4}{*}{$1$} & 0 & 0.053 & 0.061 & 0.052 & 0.048 & 0.046 & 0.056 & 0.051 & 0.055 & 0.057 & 0.051 \\
 & 0.02 & 0.773 & 0.782 & 0.782 & 0.778 & 0.772 & 0.973 & 0.973 & 0.973 & 0.971 & 0.972 \\
 & 0.06 & 0.999 & 0.999 & 1.000 & 0.998 & 0.999 & 1.000 & 1.000 & 1.000 & 1.000 & 1.000 \\
 & 0.10 & 1.000 & 1.000 & 1.000 & 1.000 & 1.000 & 1.000 & 1.000 & 1.000 & 1.000 & 1.000 \\
\addlinespace[4pt] \midrule
\multirow{4}{*}{$3$} & 0 & 0.054 & 0.060 & 0.054 & 0.049 & 0.050 & 0.054 & 0.057 & 0.059 & 0.058 & 0.057 \\
 & 0.02 & 0.939 & 0.942 & 0.942 & 0.945 & 0.938 & 0.993 & 0.995 & 0.996 & 0.994 & 0.994 \\
 & 0.06 & 1.000 & 1.000 & 1.000 & 1.000 & 1.000 & 1.000 & 1.000 & 1.000 & 1.000 & 1.000 \\
 & 0.10 & 1.000 & 1.000 & 1.000 & 1.000 & 1.000 & 1.000 & 1.000 & 1.000 & 1.000 & 1.000 \\
\bottomrule
\end{tabular*}
\flushleft{\footnotesize \textit{Notes:} Entries are empirical rejection frequencies at the 5\% nominal level based on 1,000 Monte Carlo replications. The weight function is specified as $\omega(x)=x/(1+x^2)^{1/2}$. The statistics $\widehat{S}_{\mathsf T}(\varpi)$ and $\widehat{S}_{\mathsf R}(\varpi)$ are considered for $\varpi=0.5$ and $0.9$, with regularization parameters $0.05$ and $\sqrt{0.05}$, respectively.}
\label{tab:size:known}
\end{table}

\begin{table}[h!]
\centering
\caption{Global Predictability  Size and Power ($\widetilde\gamma = \overline{y}$)}
\footnotesize
\setlength{\tabcolsep}{2pt}
\begin{tabular*}{\linewidth}{@{\extracolsep{\fill}} c c *{10}{c} @{}}
\toprule
 & & \multicolumn{5}{c}{$T=250$} & \multicolumn{5}{c}{$T=500$} \\
\cmidrule(lr){3-7}\cmidrule(lr){8-12}
$\kappa$ & $\|\beta\|$ & $\widetilde{S}(0)$ & $\widetilde{S}_{\mathsf T}(0.5)$ & $\widetilde{S}_{\mathsf R}(0.5)$ & $\widetilde{S}_{\mathsf T}(0.9)$ & $\widetilde{S}_{\mathsf R}(0.9)$ & $\widetilde{S}(0)$ & $\widetilde{S}_{\mathsf T}(0.5)$ & $\widetilde{S}_{\mathsf R}(0.5)$ & $\widetilde{S}_{\mathsf T}(0.9)$ & $\widetilde{S}_{\mathsf R}(0.9)$ \\
\midrule 
\multirow{4}{*}{$-50$} & 0 & 0.059 & 0.056 & 0.059 & 0.055 & 0.055 & 0.049 & 0.044 & 0.056 & 0.042 & 0.051 \\
 & 0.02 & 0.067 & 0.063 & 0.063 & 0.072 & 0.065 & 0.112 & 0.102 & 0.112 & 0.120 & 0.114 \\
 & 0.06 & 0.194 & 0.191 & 0.191 & 0.192 & 0.190 & 0.578 & 0.565 & 0.575 & 0.575 & 0.573 \\
 & 0.10 & 0.468 & 0.459 & 0.452 & 0.454 & 0.446 & 0.938 & 0.937 & 0.935 & 0.935 & 0.933 \\
\addlinespace[4pt]\midrule
\multirow{4}{*}{$-10$} & 0 & 0.050 & 0.047 & 0.044 & 0.045 & 0.044 & 0.040 & 0.039 & 0.044 & 0.040 & 0.037 \\
 & 0.02 & 0.106 & 0.103 & 0.102 & 0.102 & 0.097 & 0.268 & 0.267 & 0.247 & 0.270 & 0.239 \\
 & 0.06 & 0.519 & 0.516 & 0.512 & 0.519 & 0.508 & 0.931 & 0.927 & 0.936 & 0.925 & 0.926 \\
 & 0.10 & 0.872 & 0.864 & 0.870 & 0.869 & 0.872 & 0.998 & 0.999 & 0.998 & 0.998 & 0.997 \\
\addlinespace[4pt]\midrule
\multirow{4}{*}{$-5$} & 0 & 0.043 & 0.041 & 0.043 & 0.038 & 0.038 & 0.045 & 0.045 & 0.044 & 0.041 & 0.039 \\
 & 0.02 & 0.133 & 0.120 & 0.119 & 0.127 & 0.113 & 0.341 & 0.341 & 0.333 & 0.339 & 0.335 \\
 & 0.06 & 0.635 & 0.625 & 0.630 & 0.628 & 0.632 & 0.942 & 0.935 & 0.940 & 0.939 & 0.946 \\
 & 0.10 & 0.919 & 0.914 & 0.914 & 0.908 & 0.917 & 0.997 & 0.996 & 0.997 & 0.996 & 0.997 \\
\addlinespace[4pt]\midrule
\multirow{4}{*}{$0$} & 0 & 0.051 & 0.050 & 0.044 & 0.044 & 0.047 & 0.041 & 0.040 & 0.039 & 0.035 & 0.035 \\
 & 0.02 & 0.190 & 0.178 & 0.172 & 0.167 & 0.158 & 0.468 & 0.455 & 0.458 & 0.448 & 0.446 \\
 & 0.06 & 0.700 & 0.673 & 0.674 & 0.675 & 0.655 & 0.941 & 0.936 & 0.937 & 0.925 & 0.927 \\
 & 0.10 & 0.921 & 0.909 & 0.914 & 0.896 & 0.901 & 0.993 & 0.994 & 0.993 & 0.986 & 0.989 \\
\addlinespace[4pt] \midrule
\multirow{4}{*}{$1$} & 0 & 0.055 & 0.050 & 0.047 & 0.041 & 0.042 & 0.040 & 0.035 & 0.031 & 0.036 & 0.030 \\
 & 0.02 & 0.221 & 0.195 & 0.197 & 0.195 & 0.176 & 0.518 & 0.505 & 0.507 & 0.497 & 0.493 \\
 & 0.06 & 0.771 & 0.745 & 0.747 & 0.720 & 0.718 & 0.953 & 0.945 & 0.949 & 0.936 & 0.943 \\
 & 0.10 & 0.932 & 0.920 & 0.920 & 0.908 & 0.899 & 0.992 & 0.991 & 0.992 & 0.989 & 0.987 \\
\addlinespace[4pt] \midrule
\multirow{4}{*}{$3$} & 0 & 0.051 & 0.044 & 0.035 & 0.041 & 0.034 & 0.037 & 0.031 & 0.024 & 0.028 & 0.024 \\
 & 0.02 & 0.535 & 0.509 & 0.497 & 0.472 & 0.451 & 0.770 & 0.756 & 0.758 & 0.745 & 0.742 \\
 & 0.06 & 0.934 & 0.919 & 0.929 & 0.916 & 0.916 & 0.989 & 0.983 & 0.986 & 0.986 & 0.981 \\
 & 0.10 & 0.989 & 0.988 & 0.990 & 0.981 & 0.984 & 0.999 & 0.998 & 0.998 & 0.998 & 0.997 \\ 
\bottomrule
\end{tabular*}
\flushleft{\footnotesize \textit{Notes:} Entries are empirical rejection frequencies at the 5\% nominal level based on 1,000 Monte Carlo replications. The sample mean $\bar{y}$ is used as the first-step estimator of the intercept. The weight function is specified as $\omega(x)=x/(1+x^2)^{1/2}$. The statistics $\widetilde{S}_{\mathsf T}(\varpi)$ and $\widetilde{S}_{\mathsf R}(\varpi)$ are considered for $\varpi=0.5$ and $0.9$, with regularization parameters $0.05$ and $\sqrt{0.05}$, respectively.}
\label{tab:size:unknown:mean}
\end{table}

\begin{table}[h!]
\centering
\caption{Global Predictability  Size and Power ($\widetilde\gamma = \widehat \gamma_{\mathrm{OLS}}$)}
\footnotesize
\setlength{\tabcolsep}{2pt}
\begin{tabular*}{\linewidth}{@{\extracolsep{\fill}} c c *{10}{c} @{}}
\toprule
 & & \multicolumn{5}{c}{$T=250$} & \multicolumn{5}{c}{$T=500$} \\
\cmidrule(lr){3-7}\cmidrule(lr){8-12}
$\kappa$ & $\|\beta\|$ & $\widetilde{S}(0)$ & $\widetilde{S}_{\mathsf T}(0.5)$ & $\widetilde{S}_{\mathsf R}(0.5)$ & $\widetilde{S}_{\mathsf T}(0.9)$ & $\widetilde{S}_{\mathsf R}(0.9)$ & $\widetilde{S}(0)$ & $\widetilde{S}_{\mathsf T}(0.5)$ & $\widetilde{S}_{\mathsf R}(0.5)$ & $\widetilde{S}_{\mathsf T}(0.9)$ & $\widetilde{S}_{\mathsf R}(0.9)$ \\
\midrule 
\multirow{4}{*}{$-50$} & 0 & 0.059 & 0.058 & 0.058 & 0.055 & 0.055 & 0.049 & 0.044 & 0.056 & 0.042 & 0.052 \\
 & 0.02 & 0.067 & 0.063 & 0.063 & 0.072 & 0.066 & 0.112 & 0.102 & 0.113 & 0.120 & 0.114 \\
 & 0.06 & 0.194 & 0.191 & 0.191 & 0.191 & 0.189 & 0.578 & 0.565 & 0.575 & 0.575 & 0.573 \\
 & 0.10 & 0.468 & 0.459 & 0.452 & 0.454 & 0.448 & 0.938 & 0.937 & 0.935 & 0.935 & 0.933 \\
\addlinespace[4pt] \midrule
\multirow{4}{*}{$-10$} & 0 & 0.050 & 0.048 & 0.044 & 0.045 & 0.045 & 0.040 & 0.040 & 0.044 & 0.040 & 0.037 \\
 & 0.02 & 0.106 & 0.103 & 0.102 & 0.102 & 0.097 & 0.268 & 0.267 & 0.247 & 0.270 & 0.239 \\
 & 0.06 & 0.519 & 0.518 & 0.514 & 0.519 & 0.510 & 0.931 & 0.927 & 0.937 & 0.925 & 0.926 \\
 & 0.10 & 0.872 & 0.864 & 0.872 & 0.869 & 0.873 & 0.998 & 0.999 & 0.998 & 0.998 & 0.997 \\
\addlinespace[4pt] \midrule
\multirow{4}{*}{$-5$} & 0 & 0.043 & 0.041 & 0.045 & 0.038 & 0.038 & 0.045 & 0.045 & 0.045 & 0.043 & 0.039 \\
 & 0.02 & 0.133 & 0.122 & 0.122 & 0.128 & 0.116 & 0.341 & 0.341 & 0.333 & 0.340 & 0.338 \\
 & 0.06 & 0.635 & 0.627 & 0.632 & 0.626 & 0.635 & 0.942 & 0.937 & 0.941 & 0.940 & 0.947 \\
 & 0.10 & 0.919 & 0.912 & 0.917 & 0.910 & 0.921 & 0.997 & 0.996 & 0.997 & 0.995 & 0.997 \\
\addlinespace[4pt] \midrule
\multirow{4}{*}{$0$} & 0 & 0.051 & 0.050 & 0.047 & 0.046 & 0.054 & 0.041 & 0.041 & 0.041 & 0.036 & 0.037 \\
 & 0.02 & 0.190 & 0.181 & 0.180 & 0.171 & 0.173 & 0.468 & 0.456 & 0.475 & 0.455 & 0.465 \\
 & 0.06 & 0.700 & 0.681 & 0.709 & 0.685 & 0.703 & 0.941 & 0.936 & 0.949 & 0.931 & 0.953 \\
 & 0.10 & 0.921 & 0.909 & 0.930 & 0.902 & 0.931 & 0.993 & 0.989 & 0.995 & 0.985 & 0.996 \\
\addlinespace[4pt] \midrule
\multirow{4}{*}{$1$} & 0 & 0.055 & 0.050 & 0.049 & 0.041 & 0.051 & 0.040 & 0.035 & 0.033 & 0.036 & 0.033 \\
 & 0.02 & 0.221 & 0.202 & 0.216 & 0.210 & 0.217 & 0.518 & 0.508 & 0.525 & 0.504 & 0.528 \\
 & 0.06 & 0.771 & 0.739 & 0.779 & 0.730 & 0.767 & 0.953 & 0.944 & 0.959 & 0.937 & 0.956 \\
 & 0.10 & 0.932 & 0.920 & 0.936 & 0.916 & 0.942 & 0.992 & 0.989 & 0.994 & 0.990 & 0.996 \\
\addlinespace[4pt] \midrule
\multirow{4}{*}{$3$} & 0 & 0.051 & 0.045 & 0.035 & 0.040 & 0.039 & 0.037 & 0.031 & 0.027 & 0.031 & 0.026 \\
 & 0.02 & 0.535 & 0.507 & 0.549 & 0.497 & 0.541 & 0.770 & 0.754 & 0.781 & 0.739 & 0.778 \\
 & 0.06 & 0.934 & 0.922 & 0.932 & 0.923 & 0.935 & 0.989 & 0.985 & 0.990 & 0.982 & 0.990 \\
 & 0.10 & 0.989 & 0.986 & 0.991 & 0.984 & 0.990 & 0.999 & 0.999 & 0.999 & 0.998 & 1.000 \\
\bottomrule
\end{tabular*}
\flushleft{\footnotesize\textit{Notes:} Entries are empirical rejection frequencies at the 5\% nominal level based on 1,000 Monte Carlo replications. The unrestrictive OLS intercept $\widehat{\gamma}_{\mathrm{OLS}}$ is used as the first-step estimator of the intercept. The weight function is specified as $\omega(x)=x/(1+x^2)^{1/2}$. The statistics $\widetilde{S}_{\mathsf T}(\varpi)$ and $\widetilde{S}_{\mathsf R}(\varpi)$ are considered for $\varpi=0.5$ and $0.9$, with regularization parameters $0.05$ and $\sqrt{0.05}$, respectively.}
\label{tab:size:unknown:ols}
\end{table}

\begin{table}[h!]
\centering
\caption{Directional Size and Power  ($\varphi = \ell_2; \widetilde{\gamma} = \overline y$) }\label{tab:directional:mean:ell2}
\footnotesize
\setlength{\tabcolsep}{2pt}
\begingroup\small\setlength{\tabcolsep}{2pt}
\begin{tabular*}{\linewidth}{@{\extracolsep{\fill}} c c *{10}{c} @{}}
\toprule
 & & \multicolumn{5}{c}{$T=250$} & \multicolumn{5}{c}{$T=500$} \\
\cmidrule(lr){3-7}\cmidrule(lr){8-12}
$\kappa$ & $\|\beta\|$ & $\widetilde{S}(0)$ & $\widetilde{S}_{\mathsf T}(0.5)$ & $\widetilde{S}_{\mathsf R}(0.5)$ & $\widetilde{S}_{\mathsf T}(0.9)$ & $\widetilde{S}_{\mathsf R}(0.9)$ & $\widetilde{S}(0)$ & $\widetilde{S}_{\mathsf T}(0.5)$ & $\widetilde{S}_{\mathsf R}(0.5)$ & $\widetilde{S}_{\mathsf T}(0.9)$ & $\widetilde{S}_{\mathsf R}(0.9)$ \\
\midrule 
\multirow{4}{*}{$-50$} & 0 & 0.056 & 0.057 & 0.057 & 0.057 & 0.057 & 0.039 & 0.039 & 0.039 & 0.039 & 0.040 \\
 & 0.02 & 0.064 & 0.063 & 0.063 & 0.063 & 0.065 & 0.105 & 0.104 & 0.103 & 0.103 & 0.103 \\
 & 0.06 & 0.186 & 0.186 & 0.184 & 0.184 & 0.185 & 0.554 & 0.552 & 0.551 & 0.551 & 0.551 \\
 & 0.10 & 0.436 & 0.433 & 0.431 & 0.431 & 0.430 & 0.925 & 0.924 & 0.923 & 0.923 & 0.923 \\
\addlinespace[2pt]\midrule
\multirow{4}{*}{$-10$} & 0 & 0.039 & 0.038 & 0.039 & 0.039 & 0.040 & 0.036 & 0.035 & 0.035 & 0.035 & 0.035 \\
 & 0.02 & 0.096 & 0.094 & 0.096 & 0.095 & 0.095 & 0.268 & 0.268 & 0.268 & 0.268 & 0.268 \\
 & 0.06 & 0.508 & 0.502 & 0.500 & 0.499 & 0.498 & 0.921 & 0.924 & 0.924 & 0.924 & 0.925 \\
 & 0.10 & 0.858 & 0.855 & 0.855 & 0.856 & 0.855 & 0.997 & 0.997 & 0.997 & 0.997 & 0.997 \\
\addlinespace[2pt]\midrule
\multirow{4}{*}{$-5$} & 0 & 0.040 & 0.040 & 0.040 & 0.040 & 0.041 & 0.041 & 0.041 & 0.041 & 0.041 & 0.041 \\
 & 0.02 & 0.123 & 0.122 & 0.124 & 0.124 & 0.125 & 0.329 & 0.330 & 0.329 & 0.328 & 0.327 \\
 & 0.06 & 0.607 & 0.602 & 0.601 & 0.599 & 0.597 & 0.936 & 0.934 & 0.937 & 0.936 & 0.937 \\
 & 0.10 & 0.903 & 0.900 & 0.901 & 0.901 & 0.900 & 0.997 & 0.996 & 0.996 & 0.996 & 0.996 \\
\addlinespace[2pt]\midrule
\multirow{4}{*}{$0$} & 0 & 0.047 & 0.042 & 0.044 & 0.041 & 0.040 & 0.035 & 0.033 & 0.032 & 0.031 & 0.033 \\
 & 0.02 & 0.184 & 0.171 & 0.171 & 0.167 & 0.167 & 0.443 & 0.440 & 0.444 & 0.438 & 0.442 \\
 & 0.06 & 0.685 & 0.673 & 0.676 & 0.661 & 0.670 & 0.935 & 0.932 & 0.939 & 0.928 & 0.936 \\
 & 0.10 & 0.905 & 0.901 & 0.904 & 0.890 & 0.897 & 0.992 & 0.991 & 0.992 & 0.988 & 0.990 \\
\addlinespace[2pt]\midrule
\multirow{4}{*}{$1$} & 0 & 0.048 & 0.040 & 0.041 & 0.038 & 0.038 & 0.044 & 0.037 & 0.036 & 0.033 & 0.033 \\
 & 0.02 & 0.211 & 0.192 & 0.197 & 0.186 & 0.190 & 0.505 & 0.493 & 0.495 & 0.487 & 0.489 \\
 & 0.06 & 0.752 & 0.739 & 0.745 & 0.721 & 0.729 & 0.944 & 0.939 & 0.942 & 0.935 & 0.940 \\
 & 0.10 & 0.926 & 0.923 & 0.923 & 0.912 & 0.915 & 0.991 & 0.992 & 0.994 & 0.991 & 0.993 \\
\addlinespace[2pt]\midrule
\multirow{4}{*}{$3$} & 0 & 0.053 & 0.039 & 0.040 & 0.036 & 0.037 & 0.030 & 0.024 & 0.023 & 0.023 & 0.023 \\
 & 0.02 & 0.522 & 0.501 & 0.503 & 0.477 & 0.483 & 0.757 & 0.747 & 0.750 & 0.740 & 0.753 \\
 & 0.06 & 0.932 & 0.928 & 0.929 & 0.918 & 0.922 & 0.987 & 0.985 & 0.985 & 0.985 & 0.985 \\
 & 0.10 & 0.987 & 0.988 & 0.989 & 0.984 & 0.984 & 0.998 & 0.998 & 0.998 & 0.996 & 0.996 \\
\bottomrule
\end{tabular*}
{\flushleft{\footnotesize\textit{Notes:} Entries are empirical rejection frequencies at the 5\% nominal level based on 1,000 Monte Carlo replications. The test direction is specified as $\varphi=\ell_2$, and the sample mean $\bar{y}$ is used as the first-step estimator of the intercept. The weight function is specified as $\omega(x)=x/(1+x^2)^{1/2}$. The statistics $\widetilde{S}_{\mathsf T}(\varpi)$ and $\widetilde{S}_{\mathsf R}(\varpi)$ are considered for $\varpi=0.5$ and $0.9$, with regularization parameters $0.05$ and $\sqrt{0.05}$, respectively.}}
\endgroup

\end{table} 

\begin{table}[h!]
\caption{Directional Size and Power ($\varphi = \overline\ell_{1:2}; \widetilde{\gamma} = \overline{y}$)}\label{test:directional:mixed}
\footnotesize
\begin{tabular*}{\linewidth}{@{\extracolsep{\fill}} c c *{10}{c} @{}}
\toprule
 & & \multicolumn{5}{c}{$T=250$} & \multicolumn{5}{c}{$T=500$} \\
\cmidrule(lr){3-7}\cmidrule(lr){8-12}
$\kappa$ & $\|\beta\|$ & $\widetilde{S}(0)$ & $\widetilde{S}_{\mathsf T}(0.5)$ & $\widetilde{S}_{\mathsf R}(0.5)$ & $\widetilde{S}_{\mathsf T}(0.9)$ & $\widetilde{S}_{\mathsf R}(0.9)$ & $\widetilde{S}(0)$ & $\widetilde{S}_{\mathsf T}(0.5)$ & $\widetilde{S}_{\mathsf R}(0.5)$ & $\widetilde{S}_{\mathsf T}(0.9)$ & $\widetilde{S}_{\mathsf R}(0.9)$ \\
\midrule 
\multirow{4}{*}{$-50$} & 0 & 0.055 & 0.056 & 0.057 & 0.057 & 0.058 & 0.041 & 0.040 & 0.040 & 0.040 & 0.040 \\
 & 0.02 & 0.062 & 0.063 & 0.064 & 0.064 & 0.064 & 0.106 & 0.103 & 0.104 & 0.104 & 0.104 \\
 & 0.06 & 0.188 & 0.185 & 0.186 & 0.185 & 0.186 & 0.552 & 0.549 & 0.550 & 0.548 & 0.550 \\
 & 0.10 & 0.432 & 0.428 & 0.427 & 0.427 & 0.425 & 0.923 & 0.922 & 0.922 & 0.922 & 0.922 \\
\addlinespace[2pt]\midrule
\multirow{4}{*}{$-10$} & 0 & 0.038 & 0.039 & 0.039 & 0.039 & 0.039 & 0.035 & 0.035 & 0.035 & 0.035 & 0.035 \\
 & 0.02 & 0.094 & 0.096 & 0.096 & 0.095 & 0.094 & 0.265 & 0.265 & 0.265 & 0.265 & 0.265 \\
 & 0.06 & 0.501 & 0.499 & 0.499 & 0.497 & 0.496 & 0.920 & 0.923 & 0.923 & 0.923 & 0.924 \\
 & 0.10 & 0.851 & 0.848 & 0.849 & 0.849 & 0.848 & 0.997 & 0.997 & 0.997 & 0.997 & 0.997 \\
\addlinespace[2pt]\midrule
\multirow{4}{*}{$-5$} & 0 & 0.040 & 0.040 & 0.040 & 0.040 & 0.040 & 0.041 & 0.039 & 0.041 & 0.041 & 0.041 \\
 & 0.02 & 0.126 & 0.122 & 0.124 & 0.122 & 0.124 & 0.330 & 0.330 & 0.330 & 0.329 & 0.328 \\
 & 0.06 & 0.599 & 0.595 & 0.597 & 0.594 & 0.594 & 0.934 & 0.934 & 0.936 & 0.934 & 0.937 \\
 & 0.10 & 0.900 & 0.900 & 0.901 & 0.900 & 0.898 & 0.997 & 0.996 & 0.996 & 0.996 & 0.996 \\
\addlinespace[2pt]\midrule
\multirow{4}{*}{$0$} & 0 & 0.044 & 0.041 & 0.043 & 0.040 & 0.043 & 0.035 & 0.034 & 0.033 & 0.031 & 0.031 \\
 & 0.02 & 0.183 & 0.172 & 0.172 & 0.167 & 0.167 & 0.442 & 0.438 & 0.442 & 0.437 & 0.439 \\
 & 0.06 & 0.683 & 0.671 & 0.672 & 0.658 & 0.666 & 0.934 & 0.931 & 0.935 & 0.925 & 0.935 \\
 & 0.10 & 0.901 & 0.897 & 0.900 & 0.888 & 0.893 & 0.992 & 0.990 & 0.992 & 0.988 & 0.990 \\
\addlinespace[2pt]\midrule
\multirow{4}{*}{$1$} & 0 & 0.049 & 0.039 & 0.041 & 0.037 & 0.039 & 0.040 & 0.036 & 0.035 & 0.032 & 0.032 \\
 & 0.02 & 0.209 & 0.193 & 0.196 & 0.187 & 0.189 & 0.498 & 0.491 & 0.494 & 0.486 & 0.486 \\
 & 0.06 & 0.749 & 0.735 & 0.740 & 0.716 & 0.722 & 0.946 & 0.940 & 0.943 & 0.935 & 0.941 \\
 & 0.10 & 0.924 & 0.920 & 0.921 & 0.911 & 0.914 & 0.991 & 0.992 & 0.994 & 0.991 & 0.993 \\
\addlinespace[2pt]\midrule
\multirow{4}{*}{$3$} & 0 & 0.051 & 0.041 & 0.041 & 0.037 & 0.037 & 0.032 & 0.026 & 0.026 & 0.024 & 0.024 \\
 & 0.02 & 0.519 & 0.495 & 0.501 & 0.475 & 0.484 & 0.755 & 0.747 & 0.750 & 0.739 & 0.753 \\
 & 0.06 & 0.931 & 0.927 & 0.929 & 0.914 & 0.921 & 0.986 & 0.985 & 0.985 & 0.985 & 0.985 \\
 & 0.10 & 0.987 & 0.987 & 0.987 & 0.982 & 0.983 & 0.998 & 0.998 & 0.998 & 0.996 & 0.996 \\
\bottomrule
\end{tabular*}
\par\smallskip{\footnotesize 
\textit{Notes:} Entries are empirical rejection frequencies at the 5\% nominal level based on 1,000 Monte Carlo replications. The test direction is specified as $\varphi=\overline{\ell}_{1:2}$, and the sample mean $\bar{y}$ is used as the first-step estimator of the intercept. The weight function is specified as $\omega(x)=x/(1+x^2)^{1/2}$. The statistics $\widetilde{S}_{\mathsf T}(\varpi)$ and $\widetilde{S}_{\mathsf R}(\varpi)$ are considered for $\varpi=0.5$ and $0.9$, with regularization parameters $0.05$ and $\sqrt{0.05}$, respectively.}
\end{table}
  Tables~\ref{tab:directional:mean:ell2} and~\ref{test:directional:mixed} report rejection frequencies for the directional tests with $\varphi=\ell_2$ and $\varphi=\bar\ell_{1:2}\equiv(\ell_1+\ell_2)/\sqrt{2}$, respectively. In both tables, we set $\widetilde\gamma=\bar y$. We use the unit direction $\widehat\varphi_P=\widehat P\varphi/\|\widehat P\varphi\|$ to compute the score, the weighted second moment, and the variance estimate used for studentization. This normalization fixes the scale of the penalty and leaves the studentized norm test unchanged. Since $\psi_\varepsilon=0.5\ell_1$, we have $P\ell_2=\ell_2$ and $P\bar\ell_{1:2}=\ell_2/\sqrt{2}$. Both population projections therefore yield the same unit direction, $\ell_2$. With $\widehat P$, the rejection frequencies in corresponding cells of the two tables differ by at most 0.8 percentage points.

At $T=500$, empirical size is below the nominal 5\% level for all five tests in both tables, ranging from 2.3\% to 3.2\% when $\kappa=3$. Power increases with both $T$ and $\|\beta\|$ and reaches at least 92.2\% when $T=500$ and $\|\beta\|=0.10$. Differences across the five tests are generally small, although the regularized tests tend to have lower power than the norm test when $\kappa>0$ and the signal is weak.

\begin{landscape}
\begin{table}[p]
\centering
\caption{Rejection Frequencies of Global and Directional Tests ($T=250$)}
\label{orthogonal:directional:mixed:designA}
\begingroup\small\renewcommand{\arraystretch}{1.15}\setlength{\tabcolsep}{1.5pt}
\begin{tabular*}{\linewidth}{@{\extracolsep{\fill}} c *{5}{@{\hspace{0.8em}} *{4}{c}} @{}}
\toprule
 & \multicolumn{4}{c}{$\widetilde{S}(0)$} & \multicolumn{4}{c}{$\widetilde{S}_{\mathsf T}(0.5)$} & \multicolumn{4}{c}{$\widetilde{S}_{\mathsf R}(0.5)$} & \multicolumn{4}{c}{$\widetilde{S}_{\mathsf T}(0.9)$} & \multicolumn{4}{c}{$\widetilde{S}_{\mathsf R}(0.9)$} \\
\cmidrule(lr){2-5}\cmidrule(lr){6-9}\cmidrule(lr){10-13}\cmidrule(lr){14-17}\cmidrule(lr){18-21}
$\|\beta\|$ & $w_e{=}0$ & $0.3$ & $0.6$ & $0.9$ & $w_e{=}0$ & $0.3$ & $0.6$ & $0.9$ & $w_e{=}0$ & $0.3$ & $0.6$ & $0.9$ & $w_e{=}0$ & $0.3$ & $0.6$ & $0.9$ & $w_e{=}0$ & $0.3$ & $0.6$ & $0.9$ \\
\midrule
\multicolumn{21}{c}{Global tests} \\
\addlinespace[2pt]
0 & 0.067 & 0.060 & 0.056 & 0.052 & 0.061 & 0.053 & 0.049 & 0.043 & 0.054 & 0.050 & 0.043 & 0.045 & 0.052 & 0.051 & 0.047 & 0.045 & 0.053 & 0.051 & 0.046 & 0.039 \\
0.05 & 0.772 & 0.729 & 0.638 & 0.374 & 0.762 & 0.718 & 0.618 & 0.360 & 0.762 & 0.716 & 0.611 & 0.357 & 0.752 & 0.698 & 0.596 & 0.359 & 0.738 & 0.688 & 0.586 & 0.325 \\
0.10 & 0.980 & 0.964 & 0.934 & 0.728 & 0.977 & 0.961 & 0.929 & 0.723 & 0.978 & 0.965 & 0.929 & 0.718 & 0.967 & 0.952 & 0.914 & 0.703 & 0.965 & 0.952 & 0.911 & 0.695 \\
\midrule
\multicolumn{21}{c}{Directional tests ($\varphi=v$)} \\
\addlinespace[2pt]
0 & 0.058 & 0.054 & 0.055 & 0.050 & 0.055 & 0.050 & 0.050 & 0.045 & 0.056 & 0.049 & 0.050 & 0.045 & 0.050 & 0.049 & 0.044 & 0.041 & 0.053 & 0.047 & 0.047 & 0.041 \\
0.05 & 0.781 & 0.725 & 0.631 & 0.372 & 0.772 & 0.725 & 0.617 & 0.357 & 0.774 & 0.723 & 0.621 & 0.363 & 0.760 & 0.704 & 0.599 & 0.356 & 0.762 & 0.710 & 0.603 & 0.357 \\
0.10 & 0.979 & 0.963 & 0.932 & 0.734 & 0.979 & 0.967 & 0.932 & 0.733 & 0.981 & 0.967 & 0.932 & 0.731 & 0.970 & 0.960 & 0.918 & 0.714 & 0.979 & 0.963 & 0.927 & 0.723 \\
\midrule
\multicolumn{21}{c}{Directional tests ($\varphi=q$)} \\
\addlinespace[2pt]
0 & 0.056 & 0.055 & 0.055 & 0.050 & 0.048 & 0.049 & 0.050 & 0.043 & 0.047 & 0.050 & 0.051 & 0.043 & 0.043 & 0.046 & 0.044 & 0.041 & 0.043 & 0.044 & 0.046 & 0.043 \\
0.05 & 0.714 & 0.719 & 0.631 & 0.358 & 0.703 & 0.711 & 0.614 & 0.354 & 0.707 & 0.712 & 0.617 & 0.354 & 0.689 & 0.693 & 0.596 & 0.343 & 0.694 & 0.700 & 0.606 & 0.345 \\
0.10 & 0.936 & 0.964 & 0.931 & 0.729 & 0.932 & 0.964 & 0.932 & 0.727 & 0.936 & 0.964 & 0.933 & 0.728 & 0.922 & 0.958 & 0.919 & 0.709 & 0.933 & 0.964 & 0.924 & 0.718 \\
\midrule
\multicolumn{21}{c}{Directional tests ($\varphi=(v+q)/\sqrt{2}$)} \\
\addlinespace[2pt]
0 & 0.058 & 0.055 & 0.051 & 0.046 & 0.055 & 0.051 & 0.051 & 0.043 & 0.055 & 0.051 & 0.051 & 0.042 & 0.050 & 0.048 & 0.044 & 0.040 & 0.050 & 0.047 & 0.046 & 0.043 \\
0.05 & 0.782 & 0.723 & 0.592 & 0.339 & 0.772 & 0.723 & 0.579 & 0.340 & 0.776 & 0.724 & 0.584 & 0.337 & 0.759 & 0.702 & 0.566 & 0.329 & 0.762 & 0.713 & 0.567 & 0.332 \\
0.10 & 0.979 & 0.965 & 0.908 & 0.720 & 0.979 & 0.967 & 0.907 & 0.715 & 0.981 & 0.967 & 0.906 & 0.718 & 0.970 & 0.956 & 0.894 & 0.699 & 0.977 & 0.963 & 0.901 & 0.703 \\
\bottomrule
\end{tabular*}
\endgroup
\par\smallskip
\begin{minipage}{\linewidth}\footnotesize
\textit{Notes.} Entries are rejection frequencies at the nominal 5\% level over 1,000 replications. We set $\kappa=0$ and use $\widetilde\gamma=\bar y$ and $\omega(x)=x/(1+x^2)^{1/2}$. Global critical values are based on 200 draws. The directional tests use the unit direction $\widehat P\varphi/\|\widehat P\varphi\|$. The Tikhonov and ridge parameters are $0.05$ and $\sqrt{0.05}$, respectively. When $w_e=0$ and $\varphi=q$, $Pq=0$ and the reported frequencies are descriptive.
\end{minipage}
\end{table}
\clearpage
\begin{table}[p]
\centering
\caption{Rejection Frequencies of Global and Directional Tests ($T=500$)}
\label{orthogonal:directional:mixed:designA:T500}
\begingroup\small\renewcommand{\arraystretch}{1.15}\setlength{\tabcolsep}{1.5pt}
\begin{tabular*}{\linewidth}{@{\extracolsep{\fill}} c *{5}{@{\hspace{0.8em}} *{4}{c}} @{}}
\toprule
 & \multicolumn{4}{c}{$\widetilde{S}(0)$} & \multicolumn{4}{c}{$\widetilde{S}_{\mathsf T}(0.5)$} & \multicolumn{4}{c}{$\widetilde{S}_{\mathsf R}(0.5)$} & \multicolumn{4}{c}{$\widetilde{S}_{\mathsf T}(0.9)$} & \multicolumn{4}{c}{$\widetilde{S}_{\mathsf R}(0.9)$} \\
\cmidrule(lr){2-5}\cmidrule(lr){6-9}\cmidrule(lr){10-13}\cmidrule(lr){14-17}\cmidrule(lr){18-21}
$\|\beta\|$ & $w_e{=}0$ & $0.3$ & $0.6$ & $0.9$ & $w_e{=}0$ & $0.3$ & $0.6$ & $0.9$ & $w_e{=}0$ & $0.3$ & $0.6$ & $0.9$ & $w_e{=}0$ & $0.3$ & $0.6$ & $0.9$ & $w_e{=}0$ & $0.3$ & $0.6$ & $0.9$ \\
\midrule
\multicolumn{21}{c}{Global tests} \\
\addlinespace[2pt]
0 & 0.058 & 0.058 & 0.054 & 0.046 & 0.047 & 0.047 & 0.054 & 0.044 & 0.046 & 0.047 & 0.052 & 0.042 & 0.045 & 0.043 & 0.044 & 0.040 & 0.045 & 0.045 & 0.047 & 0.042 \\
0.05 & 0.963 & 0.946 & 0.899 & 0.715 & 0.962 & 0.938 & 0.898 & 0.709 & 0.958 & 0.941 & 0.893 & 0.702 & 0.952 & 0.924 & 0.886 & 0.691 & 0.948 & 0.923 & 0.883 & 0.682 \\
0.10 & 1.000 & 0.997 & 0.993 & 0.943 & 1.000 & 0.997 & 0.993 & 0.940 & 1.000 & 0.999 & 0.993 & 0.941 & 0.996 & 0.991 & 0.986 & 0.928 & 0.996 & 0.994 & 0.987 & 0.927 \\
\midrule
\multicolumn{21}{c}{Directional tests ($\varphi=v$)} \\
\addlinespace[2pt]
0 & 0.051 & 0.050 & 0.052 & 0.047 & 0.046 & 0.046 & 0.047 & 0.043 & 0.047 & 0.046 & 0.046 & 0.043 & 0.048 & 0.047 & 0.045 & 0.036 & 0.046 & 0.048 & 0.045 & 0.037 \\
0.05 & 0.964 & 0.944 & 0.901 & 0.713 & 0.965 & 0.946 & 0.899 & 0.709 & 0.966 & 0.943 & 0.901 & 0.711 & 0.963 & 0.937 & 0.889 & 0.699 & 0.965 & 0.941 & 0.891 & 0.705 \\
0.10 & 1.000 & 0.997 & 0.992 & 0.945 & 1.000 & 0.999 & 0.993 & 0.943 & 1.000 & 0.999 & 0.993 & 0.946 & 0.998 & 0.992 & 0.988 & 0.935 & 0.999 & 0.995 & 0.989 & 0.938 \\
\midrule
\multicolumn{21}{c}{Directional tests ($\varphi=q$)} \\
\addlinespace[2pt]
0 & 0.060 & 0.051 & 0.051 & 0.044 & 0.053 & 0.047 & 0.047 & 0.042 & 0.055 & 0.049 & 0.047 & 0.042 & 0.050 & 0.048 & 0.045 & 0.037 & 0.052 & 0.048 & 0.045 & 0.037 \\
0.05 & 0.931 & 0.944 & 0.902 & 0.708 & 0.930 & 0.944 & 0.898 & 0.703 & 0.929 & 0.943 & 0.901 & 0.705 & 0.924 & 0.938 & 0.890 & 0.695 & 0.928 & 0.941 & 0.891 & 0.699 \\
0.10 & 0.974 & 0.997 & 0.992 & 0.943 & 0.973 & 0.998 & 0.993 & 0.943 & 0.975 & 0.998 & 0.993 & 0.944 & 0.971 & 0.992 & 0.988 & 0.930 & 0.973 & 0.995 & 0.989 & 0.937 \\
\midrule
\multicolumn{21}{c}{Directional tests ($\varphi=(v+q)/\sqrt{2}$)} \\
\addlinespace[2pt]
0 & 0.051 & 0.048 & 0.050 & 0.045 & 0.044 & 0.045 & 0.046 & 0.042 & 0.047 & 0.045 & 0.046 & 0.045 & 0.047 & 0.046 & 0.044 & 0.038 & 0.045 & 0.047 & 0.044 & 0.038 \\
0.05 & 0.964 & 0.944 & 0.880 & 0.700 & 0.966 & 0.948 & 0.882 & 0.699 & 0.966 & 0.945 & 0.881 & 0.701 & 0.963 & 0.937 & 0.868 & 0.688 & 0.965 & 0.943 & 0.871 & 0.694 \\
0.10 & 1.000 & 0.998 & 0.987 & 0.944 & 1.000 & 1.000 & 0.984 & 0.942 & 1.000 & 0.999 & 0.987 & 0.943 & 0.998 & 0.993 & 0.980 & 0.928 & 0.999 & 0.996 & 0.983 & 0.934 \\
\bottomrule
\end{tabular*}
\endgroup
\par\smallskip
\begin{minipage}{\linewidth}\footnotesize
\textit{Notes.} Entries are rejection frequencies at the nominal 5\% level over 1,000 replications. We set $\kappa=0$ and use $\widetilde\gamma=\bar y$ and $\omega(x)=x/(1+x^2)^{1/2}$. Global critical values are based on 200 draws. The directional tests use the unit direction $\widehat P\varphi/\|\widehat P\varphi\|$. The Tikhonov and ridge parameters are $0.05$ and $\sqrt{0.05}$, respectively. When $w_e=0$ and $\varphi=q$, $Pq=0$ and the reported frequencies are descriptive.
\end{minipage}
\end{table}
\end{landscape}

\paragraph{Rejection Frequencies When Projection Attenuates the Predictive Signal}
\par
Finally, we examine how the alignment between the slope and the endogeneity direction affects the performance of the global and directional tests. Let \(v\) denote the normalized slope direction used in the preceding simulations and \(q\) the normalized component of \(\ell_1\) orthogonal to \(v\). We set \(\beta=\delta v\) and \(\psi_\varepsilon=0.5(\sqrt{1-w_e^2}\,q+w_e v)\), where \(\delta\in\{0,0.05,0.1\}\) and \(w_e\in\{0,0.3,0.6,0.9\}\). Here, \(w_e\) is the cosine of the angle between \(v\) and \(\psi_\varepsilon\). Since \(\|P\beta\|=\delta\sqrt{1-w_e^2}\), increasing \(w_e\) reduces the magnitude of the predictive signal retained after projection. For the directional tests, we consider \(\notationrev{\varphi}\in\{v,q,(v+q)/\sqrt{2}\}\). Throughout, we fix \(\kappa=0\), use the canonical weight, and set \(\widetilde{\gamma}=\bar{y}\).

Tables~\ref{orthogonal:directional:mixed:designA} and \ref{orthogonal:directional:mixed:designA:T500} report the corresponding rejection frequencies for $T=250$ and $T=500$ respectively. Across the configurations satisfying $P\notationrev{\varphi}\neq0$, empirical size is generally close to the nominal level. At $T=250$, the tests tend to overreject slightly for small values of $w_e$ and underreject slightly when $w_e=0.9$. At $T=500$, the tests are generally somewhat conservative, particularly when $w_e=0.9$. Under the alternative, power tends to decrease as $w_e$ increases, reflecting the reduction in the retained predictive signal. This decline is particularly pronounced at $T=250$ when $w_e=0.9$. At $T=500$, however, power is close to unity for $w_e\leq0.6$ and remains high even when $w_e=0.9$. When the predictive signal is relatively weak ($\|\beta\|=0.05$) and $\beta$ is closely aligned with the endogeneity direction $\psi_\varepsilon$ ($w_e=0.9$), projection reduces the slope norm to approximately $0.022$. Even in this case, power across the global and directional tests increases from 32.5\%--37.4\% at $T=250$ to 68.2\%--71.5\% at $T=500$. Differences across the five tests within each panel are generally small. 

The case $\varphi=q$ illustrates why the projected tests can detect departures from the global null even when $\langle\beta,q\rangle=0$. For $0<w_e<1$, we have $\langle P\beta,q\rangle=-\delta w_e\sqrt{1-w_e^2}$ and $\|Pq\|=w_e$, so the slope along the unit direction $Pq/\|Pq\|$ is $-\delta\sqrt{1-w_e^2}$. When $w_e=0$, however, $Pq=0$, so Corollary~\ref{cor_projected_directional} of the main text and the results in Section~\ref{app_projected_directional_proof} do not apply. The rejection frequencies based on $\widehat Pq/\|\widehat Pq\|$ in this case are purely descriptive. 

In short, Tables~\ref{orthogonal:directional:mixed:designA} and \ref{orthogonal:directional:mixed:designA:T500} show that the global and directional tests generally maintain empirical size close to the nominal level and retain substantial power even when projection removes much of the predictive signal. These findings highlight the broad applicability of our approach. As briefly noted in the main text, our consistency result for the global tests excludes only those fixed alternatives for which $\beta$ lies in the one-dimensional subspace spanned by $\psi_\varepsilon$ in the infinite-dimensional response space. Our simulations further demonstrate that the proposed tests can effectively detect predictability even when $\beta$ is closely aligned with $\psi_\varepsilon$.

\clearpage
\section{Empirical-likelihood construction}\label{app_EL_construction}
\notationrev{As in Section~\ref{sec_model}, $\mathcal H$ is a real separable Hilbert space, with inner product $\langle\cdot,\cdot\rangle$ and norm $\|\cdot\|$; the application uses $\mathcal H=L^2[0,1]$. We use $\mathcal I$ for the identity, $(f\otimes g)h=\langle f,h\rangle g$ for a rank-one operator, and $\mathcal K^\ast$ for the adjoint of $\mathcal K$. For a bounded operator $A$, $\|A\|_{\op}:=\sup_{\|h\|=1}\|Ah\|$.}

This section gives the empirical-likelihood construction underlying Section~\ref{subsec_why_el}. We first recall scalar self-normalization, then derive the functional covariance equation and the quadratic forms $\widetilde{\ST}_{\TikhIdx}(1)$ and $\widetilde{\ST}_{\RidgeIdx}(1)$ using $G_T^P$ and $\widehat\Sigma_P$. The regularity conditions and asymptotic arguments follow in Sections~\ref{app_conditions}--\ref{app_directional}. The same dual calculation applies to the known-intercept special case in Section~\ref{app_known_benchmark}.

\subsection{Scalar directional empirical likelihood}\label{sec:el:average}
For a prespecified nonzero ${\notationrev{\varphi}}\in\mathcal H$, taking inner products gives $y_t^{\notationrev{\varphi}}:=\langle y_t,{\notationrev{\varphi}}\rangle=\gamma_{\notationrev{\varphi}}+\beta_{\notationrev{\varphi}} x_{t-1}+\langle\varepsilon_t,{\notationrev{\varphi}}\rangle$, where $\gamma_{\notationrev{\varphi}}:=\langle\gamma,{\notationrev{\varphi}}\rangle$ and $\beta_{\notationrev{\varphi}}:=\langle\beta,{\notationrev{\varphi}}\rangle$. Existing scalar EL methods address $H_0^{\notationrev{\varphi}}:\beta_{\notationrev{\varphi}}=0$ under their respective conditions; see \citet{ZhuCaiPeng2014,LiLiPeng2017,Yang_et_al2021,CaiChenHongTsvetanov2026}. To explain scalar self-normalization, first take $\gamma_{\notationrev{\varphi}}$ as known. For a candidate coefficient $b$, define
\begin{equation}
z_t(b,{\notationrev{\varphi}}):=(y_t^{\notationrev{\varphi}}-\gamma_{\notationrev{\varphi}}-bx_{t-1})\omega(x_{t-1}). \label{eq:score:average}
\end{equation}
Recall the filtration $\mathfrak F_t=\sigma(\{u_{x,r},\zeta_r\}_{r\leq t})$ from Section~\ref{subsec_predictor_dgp}. At $b=\beta_{\notationrev{\varphi}}$, $\omega(x_{t-1})$ is $\mathfrak F_{t-1}$-measurable, so the martingale-difference condition gives $\mathbb E[z_t(\beta_{\notationrev{\varphi}},{\notationrev{\varphi}})\mid\mathfrak F_{t-1}]=0$. Define $L_T(b)$ as the maximum of $\prod_t(T\pi_t)$ subject to $\pi_t\geq0$, $\sum_t\pi_t=1$, and $\sum_t\pi_tz_t(b,{\notationrev{\varphi}})=0$. If the scores contain both positive and negative values, the maximizing probabilities are $\pi_t=\{T[1+\vartheta(b,{\notationrev{\varphi}})z_t(b,{\notationrev{\varphi}})]\}^{-1}$, where $\vartheta(b,{\notationrev{\varphi}})$ is chosen so that all denominators are positive and
\begin{equation}
\sum_t\frac{z_t(b,{\notationrev{\varphi}})}{1+\vartheta(b,{\notationrev{\varphi}})z_t(b,{\notationrev{\varphi}})}=0. \label{eq:aver:likelihood:1}
\end{equation}
Substituting these probabilities gives
\begin{equation}
\ell_T(b):=-2\log L_T(b)=2\sum_t\log\{1+\vartheta(b,{\notationrev{\varphi}})z_t(b,{\notationrev{\varphi}})\}. \label{eq:aver:likelihood}
\end{equation}
To justify the quadratic expansion at the true coefficient, write $z_t:=z_t(\beta_{\notationrev{\varphi}},{\notationrev{\varphi}})$, $S_{1,T}:=\sum_tz_t$, and $S_{2,T}:=\sum_tz_t^2$. Under Assumptions \ref{assumloc}, \ref{ass_mds}, and \ref{ass_identification}, together with \eqref{k1} under \ref{ass_stationary}, Lemmas \ref{app_lem_clt_mds} and \ref{app_lem_covariance_consistency}, proved later in Section~\ref{app_proof_known}, give
\begin{equation*}
\frac{S_{1,T}}{\sqrt{S_{2,T}}}\to_d N(0,1),\qquad \frac{\max_{t\leq T}|z_t|}{\sqrt{S_{2,T}}}\to_p0.
\end{equation*}
Indeed, $S_{2,T}/T$ has a positive probability limit. For the $\delta>0$ in Assumption~\ref{ass_mds}\ref{ass_mds_c} below, since $|\omega|\leq1$ and ${\notationrev{\varphi}}$ is fixed, the innovation moment bound gives $\mathbb E|z_t|^{2+\delta}\leq\Vert{\notationrev{\varphi}}\Vert^{2+\delta}\mathbb E\Vert\varepsilon_t\Vert^{2+\delta}\leq C$ uniformly in $t$. By the union bound and Markov's inequality, for every $\epsilon>0$,
\begin{equation*}
\mathbb P\{\max_{t\leq T}|z_t|>\epsilon\sqrt T\}
\leq\sum_{t=1}^T \mathbb P\{|z_t|>\epsilon\sqrt T\}
\leq\sum_{t=1}^T\frac{\mathbb E|z_t|^{2+\delta}}{(\epsilon\sqrt T)^{2+\delta}}
\leq\frac{CT}{(\epsilon\sqrt T)^{2+\delta}}
=C\epsilon^{-(2+\delta)}T^{-\delta/2}\to0.
\end{equation*}
These limits also ensure that the scores have both signs with probability tending to one: otherwise $S_{2,T}\leq|S_{1,T}|\max_t|z_t|$, contradicting the displayed limits.\par
Let $\vartheta_T:=\vartheta(\beta_{\notationrev{\varphi}},{\notationrev{\varphi}})$. At an interior solution, $0<1+\vartheta_Tz_t\leq1+|\vartheta_T|\max_t|z_t|$. The multiplier equation therefore gives
\begin{equation*}
|S_{1,T}|=|\vartheta_T|\sum_t\frac{z_t^2}{1+\vartheta_Tz_t}\geq\frac{|\vartheta_T|S_{2,T}}{1+|\vartheta_T|\max_t|z_t|}.
\end{equation*}
Rearranging yields $|\vartheta_T|\{S_{2,T}-|S_{1,T}|\max_t|z_t|\}\leq|S_{1,T}|$. By the preceding limits, $|S_{1,T}|\max_t|z_t|/S_{2,T}=o_p(1)$, so the expression in braces is positive with probability tending to one. Dividing by it gives
\begin{equation*}
|\vartheta_T|\leq\frac{|S_{1,T}|}{S_{2,T}-|S_{1,T}|\max_t|z_t|}=O_p(S_{2,T}^{-1/2}).
\end{equation*}
Thus $\max_t|\vartheta_Tz_t|=o_p(1)$, and the same equation yields $\vartheta_T=S_{1,T}/S_{2,T}+o_p(S_{2,T}^{-1/2})$. The remainder in the quadratic log expansion is bounded by a constant times $\max_t|\vartheta_Tz_t|\vartheta_T^2S_{2,T}=o_p(1)$. Consequently,
\begin{equation*}
\ell_T(\beta_{\notationrev{\varphi}})=2\vartheta_TS_{1,T}-\vartheta_T^2S_{2,T}+o_p(1)=\frac{S_{1,T}^2}{S_{2,T}}+o_p(1)\to_d\chi_1^2.
\end{equation*}
Under $H_0^{\notationrev{\varphi}}$, this gives the expansion at $b=0$ used in \eqref{eq_el_scalar_motivation}. The calculation explains scalar covariance normalization with a known intercept; calibration for the centered and projected functional procedure is established separately in Section~\ref{app_asymptotic_proofs}. We use the canonical weight $\omega(x)=x/\sqrt{1+x^2}$; other weights considered in the scalar literature include $x/(1+|x|)$ and $\tanh(x/c_\omega)$ for fixed $c_\omega>0$ \citep{Ling2005,CaiChenHongTsvetanov2026}. Our arguments extend to such weights when $\omega$ is bounded, strictly increasing and $L$-Lipschitz with $\omega(0)=0$, satisfies $\omega(x)\to\pm1$ as $x\to\pm\infty$, and satisfies $|\omega(x)-\operatorname{sgn}(x)|=O(|x|^{-1})$; the null limits are unchanged, and only the constant in Lemma \ref{lem_centered_ratio} below changes, to $N_T\ge Q_T/L$, \notationrev{where $N_T:=\sum_t x_{t-1}h_t^c$}.

\subsection{The functional dual and covariance equation}\label{sec:el:uniform}
For the normalized moment curves $m_t$ introduced in Section~\ref{subsec_applied_tests}, write $\widehat\mu_m:=T^{-1}\sum_t m_t=G_T^P/\sqrt T$ and recall that $T^{-1}\sum_t m_t\otimes m_t=\widehat\Sigma_P$. Set $\mathcal M_T:=\spn\{m_1,\ldots,m_T\}$. As discussed in Section \ref{subsec_why_el}, if a bounded linear operator $\mathcal K$ is injective on $\mathcal M_T$, then $\sum_t\pi_t\mathcal K m_t=0$ is equivalent to $\sum_t\pi_t m_t=0$. Both $\mathcal K=\mathcal I$ and $\mathcal K=\widehat\Sigma_P^{1/2}$ satisfy this condition. For the latter, observe that
\begin{equation*}
\Vert\widehat\Sigma_P^{1/2}h\Vert^2=\langle\widehat\Sigma_Ph,h\rangle=T^{-1}\sum_t\langle m_t,h\rangle^2,\qquad h\in\mathcal M_T.
\end{equation*}
If this expression is zero, then $h$ is orthogonal to every $m_t$; since $h\in\mathcal M_T$, it follows that $h=0$.\par
The transformed EL problem is
\begin{equation}
\sup_{\pi_1,\ldots,\pi_T}\prod_t(T\pi_t)\quad\text{subject to}\quad\pi_t\geq0,\quad\sum_t\pi_t=1,\quad\sum_t\pi_t\mathcal K m_t=0. \label{eq:max:obj:K}
\end{equation}
If the constraints admit strictly positive probabilities, minus twice the logarithm of the maximum in \eqref{eq:max:obj:K} equals the maximum of $2\sum_t\log\{1+\langle\vartheta,\mathcal K m_t\rangle\}$ over $\vartheta\in\mathcal H$ satisfying $1+\langle\vartheta,\mathcal K m_t\rangle>0$ for every $t$. The maximizing probabilities are $\pi_t=\{T(1+\langle\vartheta,\mathcal K m_t\rangle)\}^{-1}$, where the multiplier satisfies
\begin{equation}
T^{-1}\sum_t\frac{\mathcal K m_t}{1+\langle\vartheta,\mathcal K m_t\rangle}=0. \label{eq:uniform:vartheta}
\end{equation}
To linearize \eqref{eq:uniform:vartheta} at zero, use $(1+r)^{-1}=1-r+O(r^2)$ and note that
\begin{equation*}
T^{-1}\sum_t\langle\vartheta,\mathcal K m_t\rangle\mathcal K m_t
=\mathcal K\left(T^{-1}\sum_t m_t\otimes m_t\right)\mathcal K^\ast\vartheta
=\mathcal K\widehat\Sigma_P\mathcal K^\ast\vartheta.
\end{equation*}
Retaining the constant and linear terms therefore gives the approximate multiplier equation
\begin{equation}
\mathcal K\widehat\Sigma_P\mathcal K^\ast\vartheta=\mathcal K\widehat\mu_m. \label{eq:inv:problem}
\end{equation}
This is the counterpart of \eqref{eq_el_functional_inverse} for the normalized, projected moments $m_t$. Although $\widehat\Sigma_P$ is invertible on $\mathcal M_T=\ran\widehat\Sigma_P$, small positive eigenvalues can make its inverse unstable. Under the maintained assumptions, $\Sigma_P\notationrev{:=P\Lambda_\varepsilon P}$, viewed as an operator on $\ran P$, is injective and trace-class. When $\ran P$ is infinite-dimensional, its positive eigenvalues tend to zero, so its inverse is unbounded on its range.\par
The next subsection regularizes the local quadratic dual to define $\widetilde{\ST}_{\TikhIdx}(1)$ and $\widetilde{\ST}_{\RidgeIdx}(1)$. Their asymptotic justification follows directly from the limits of $G_T^P$ and $\widehat\Sigma_P$ in Section~\ref{app_asymptotic_proofs}. This argument does not require positive feasibility of \eqref{eq:max:obj:K}, which is not guaranteed for functional moments, or establish asymptotic equivalence to its nonlinear EL ratio.

\subsection{Penalized quadratic duals and normalization}\label{app_PLR_construction}
For fixed $\alpha>0$, taking the quadratic approximation to the dual in Section~\ref{sec:el:uniform} and subtracting $T\alpha\Vert\vartheta\Vert^2$ gives $2T\langle\mathcal K\widehat\mu_m,\vartheta\rangle-T\langle\mathcal K\widehat\Sigma_P\mathcal K^\ast\vartheta,\vartheta\rangle-T\alpha\Vert\vartheta\Vert^2$. Since $\sqrt{T}\,\widehat{\mu}_m=G_T^P$, setting
$v=\sqrt{T}\,\vartheta$ gives
\begin{equation}
\mathcal{D}_{T,\alpha}(\mathcal{K};v)
:=2\langle\mathcal{K}G_T^P,v\rangle
-\langle\mathcal{K}\widehat{\Sigma}_P\mathcal{K}^{\ast}v,v\rangle
-\alpha\lVert v\rVert^2.
\label{eq_el_dual_quad}
\end{equation} The factor $T$ in the penalty therefore leaves the fixed coefficient $\alpha$ on $\Vert v\Vert^2$ after normalization.\par
Since $\mathcal K\widehat\Sigma_P\mathcal K^\ast$ is nonnegative and self-adjoint, $\Vert(\mathcal K\widehat\Sigma_P\mathcal K^\ast+\alpha\mathcal I)^{-1}\Vert_{\op}\leq\alpha^{-1}$. The quadratic criterion is strictly concave, and its unique maximizer satisfies $(\mathcal K\widehat\Sigma_P\mathcal K^\ast+\alpha\mathcal I)v_\ast=\mathcal K G_T^P$. Substituting this solution gives the maximized value
\begin{equation}
\mathcal L_T(\mathcal K,\alpha):=\langle\mathcal K^\ast(\mathcal K\widehat\Sigma_P\mathcal K^\ast+\alpha\mathcal I)^{-1}\mathcal K G_T^P,G_T^P\rangle. \label{eq:plr:likelihood}
\end{equation}
This maximization does not require injectivity of $\mathcal K$.\par
For $\mathcal K=\widehat\Sigma_P^{1/2}$, the transformed second moment is $\mathcal K\widehat\Sigma_P\mathcal K^\ast=\widehat\Sigma_P^2$. The square root and the regularized inverse are functions of the same operator and hence commute, giving
\begin{equation*}
\widehat\Sigma_P^{1/2}(\widehat\Sigma_P^2+\alpha\mathcal I)^{-1}\widehat\Sigma_P^{1/2}
=(\widehat\Sigma_P^2+\alpha\mathcal I)^{-1}\widehat\Sigma_P
=A_{\TikhIdx,\alpha}(\widehat\Sigma_P).
\end{equation*}
For $\mathcal K=\mathcal I$, the weighting operator is directly $(\widehat\Sigma_P+\alpha\mathcal I)^{-1}=A_{\RidgeIdx,\alpha}(\widehat\Sigma_P)$. Thus
\begin{equation}
\mathcal L_T(\widehat\Sigma_P^{1/2},\alpha)=\widetilde{\ST}_{\TikhIdx}(1),\qquad \mathcal L_T(\mathcal I,\alpha)=\widetilde{\ST}_{\RidgeIdx}(1). \label{eq:plr:test:pop}
\end{equation}
The two choices regularize $\widehat\Sigma_P^2$ and $\widehat\Sigma_P$, respectively. The known-intercept formulas in Section~\ref{app_known_statistics} follow from the same calculation with $G_T^\xi$ and $\widehat\Sigma_\xi$, defined there using uncentered weights.\par
Under the conditions of Theorem~\ref{thm_unif_gammaest}, its proof in Section~\ref{app_proof_centered} below establishes $G_T^P\to_d\mathcal Z_P$ and $\Vert\widehat\Sigma_P-\Sigma_P\Vert_{\op}\to_p0$ under $H_0$, where $\mathcal Z_P$ is centered Gaussian with covariance $\Sigma_P$. Lemma~\ref{app_lem_Rk_consistency}, proved in Section~\ref{app_common_tools} below, therefore gives $\widetilde{\ST}_k(1)\to_d\langle A_{k,\alpha}(\Sigma_P)\mathcal Z_P,\mathcal Z_P\rangle$. For a unit eigenfunction $g\in\ran P$ with eigenvalue $\lambda>0$, $\langle\mathcal Z_P,g\rangle\overset{d}{=}\sqrt{\lambda}\varkappa$, where $\varkappa\sim N(0,1)$. The two operator weights, $\lambda/(\lambda^2+\alpha)$ and $1/(\lambda+\alpha)$, therefore give contributions $\{\lambda^2/(\lambda^2+\alpha)\}\varkappa^2$ and $\{\lambda/(\lambda+\alpha)\}\varkappa^2$, respectively. The norm component contributes $\lambda\varkappa^2$ with the same $\varkappa$, so their weighted combination is $w_{k,\alpha,\varpi}(\lambda)\varkappa^2$, \notationrev{with $w_{k,\alpha,\varpi}$ defined in \eqref{eq_wk_def}}. Gaussian coordinates along an orthonormal eigenbasis are independent; summing their contributions yields \eqref{eq_tilde_Sk_null_limit}. For fixed $\varpi<1$, Proposition~\ref{prop_shrinkage_consistency} establishes consistency against fixed alternatives with $P\beta\neq0$ using the lower bound \eqref{eq_Rk_lower_bound}.\par

\section{Unknown intercept: notation and regularity conditions}\label{app_statistic_definitions}\label{app_conditions}
This section collects the definitions and assumptions for the tests constructed from centered predictor weights to accommodate an unknown intercept. We first define $\widehat\varepsilon_{t,\mathrm{OLS}}$ and the sample moments, then state the innovation conditions and establish the properties of $\widehat P$ and $\widehat\Lambda_\varepsilon^{\mathrm{OLS}}$. Sections~\ref{app_asymptotic_proofs} and~\ref{app_directional} establish the global and directional results. The known-intercept procedure is treated separately in Section~\ref{app_known_benchmark}.

\subsection{Scores and unrestricted residuals}\label{app_centered_notation}

\subsubsection{Unrestricted OLS residuals}\label{app_residual_definitions}
Define $\bar x_T:=T^{-1}\sum_t x_{t-1}$, $\bar y_T:=T^{-1}\sum_t y_t$, $\widetilde x_{t-1}:=x_{t-1}-\bar x_T$, and $D_T^c:=T^{-1}\sum_t\widetilde x_{t-1}^2$. On $\{D_T^c>0\}$, the unrestricted OLS estimators are
\begin{equation}
\widehat\beta_{\mathrm{OLS}}:=(D_T^c)^{-1}T^{-1}\sum_t\widetilde x_{t-1}y_t,\qquad \widehat\gamma_{\mathrm{OLS}}:=\bar y_T-\widehat\beta_{\mathrm{OLS}}\bar x_T. \label{eq_OLS_unknown_def}
\end{equation}
The response need not be centered in the slope numerator because $\sum_t\widetilde x_{t-1}=0$. If $D_T^c=0$, set $\widehat\beta_{\mathrm{OLS}}=0$ and $\widehat\gamma_{\mathrm{OLS}}=\bar y_T$.\par
The residuals are $\widehat\varepsilon_{t,\mathrm{OLS}}=y_t-\widehat\gamma_{\mathrm{OLS}}-\widehat\beta_{\mathrm{OLS}}x_{t-1}$, and their covariance $\widehat\Lambda_\varepsilon^{\mathrm{OLS}}$ is defined in \eqref{eq_OLS_covariance_def}. The predictor residuals $\widehat u_{x,t}$ used in \eqref{eq_P_hat} come from the separate OLS regression of $x_t$ on $(1,x_{t-1})'$.

\subsubsection{Centered scores and sample moments}\label{subsec_projected_statistics}
Recall $h_t^c$ and $Q_T$ from \eqref{eq_applied_score}. To express the statistics in terms of sample moments, define the dispersion per observation by
\begin{equation}
\widetilde\eta:=T^{-1}\sum_t(h_t^c)^2=Q_T/T. \label{eq_centered_eta}
\end{equation}
The formulas below are understood on the event $\{Q_T>0\}$, whose probability tends to one by Lemma~\ref{lem_weight_dispersion} below. \notationrev{With $\widetilde\gamma$ denoting the first-step intercept estimator}, let $\widetilde\xi_t:=(y_t-\widetilde\gamma)h_t^c$, with sample mean $\widehat\mu_{\widetilde\xi}:=T^{-1}\sum_t\widetilde\xi_t$ and second moment $\widehat{\mathcal C}_{\widetilde\xi}:=T^{-1}\sum_t\widetilde\xi_t\otimes\widetilde\xi_t$. Since $\sum_t h_t^c=0$, $\widehat\mu_{\widetilde\xi}=T^{-1}\sum_t h_t^c y_t$ does not depend on $\widetilde\gamma$, whereas $\widehat{\mathcal C}_{\widetilde\xi}$ generally does. Write $\widehat{\mathcal C}_P:=\widehat P\widehat{\mathcal C}_{\widetilde\xi}\widehat P$. Substituting $Q_T=T\widetilde\eta$ into \eqref{eq_applied_score} and \notationrev{the covariance definitions in Section~\ref{subsec_applied_tests}} gives
\begin{equation}
G_T=\sqrt{T/\widetilde\eta}\,\widehat\mu_{\widetilde\xi},\quad G_T^P=\widehat P G_T,\quad \widehat\Sigma=\widetilde\eta^{-1}\widehat{\mathcal C}_{\widetilde\xi},\quad \widehat\Sigma_P=\widetilde\eta^{-1}\widehat{\mathcal C}_P. \label{eq_score_notation_bridge}
\end{equation}
Consequently, the statistics in Section~\ref{subsec_applied_tests} have the exact representations
\begin{equation}
\widetilde{\ST}(0)=\frac{T}{\widetilde\eta}\Vert\widehat P\widehat\mu_{\widetilde\xi}\Vert^2,\qquad \widetilde{\ST}_k(1)=\frac{T}{\widetilde\eta}\langle A_{k,\alpha}(\widetilde\eta^{-1}\widehat{\mathcal C}_P)\widehat P\widehat\mu_{\widetilde\xi},\widehat P\widehat\mu_{\widetilde\xi}\rangle. \label{eq_tilde_PLR1_def}
\end{equation}
To express the regularization in terms of $\widehat{\mathcal C}_P$, factor out $\widetilde\eta^{-2}$ and $\widetilde\eta^{-1}$ inside the respective inverses. This gives $A_{\TikhIdx,\alpha}(\widetilde\eta^{-1}\widehat{\mathcal C}_P)=\widetilde\eta(\widehat{\mathcal C}_P^2+\widetilde\eta^2\alpha\mathcal I)^{-1}\widehat{\mathcal C}_P$ and $A_{\RidgeIdx,\alpha}(\widetilde\eta^{-1}\widehat{\mathcal C}_P)=\widetilde\eta(\widehat{\mathcal C}_P+\widetilde\eta\alpha\mathcal I)^{-1}$. The factor $\widetilde\eta$ cancels the denominator in $T/\widetilde\eta$, leaving a factor $T$ in both quadratic forms. Thus fixed regularization $\alpha$ for the normalized second moment corresponds to $\widetilde\eta^2\alpha$ and $\widetilde\eta\alpha$, respectively, for the unnormalized formulas.

\subsection{Innovation and covariance conditions}\label{app_innovation_conditions}\label{rem_fixed_drift}
The regression, predictor dynamics, and persistence regimes are defined in Section \ref{sec_framework}. As stated in Section \ref{subsec_predictor_dgp}, we assume throughout that $x_0=O_p(1)$, which includes $x_0=0$, in line with \citet{Phillips2015}, and suppose $x_0$ is $\mathfrak{F}_0$-measurable. \notationrev{Recall $\Lambda_{\varepsilon,t}:=\mathbb E[\varepsilon_t\otimes\varepsilon_t\mid\mathfrak F_{t-1}]$ and $\Lambda_\varepsilon:=\mathbb E[\varepsilon_t\otimes\varepsilon_t]$, the conditional and unconditional covariance operators in Section~\ref{subsec_predictor_dgp}.} The following conditions formalize the decomposition and conditional moment structure in \eqref{eq_endogeneity_dgp}.
\medskip
\begin{assumption}[Martingale difference and moment conditions]
\label{ass_mds}
The innovations satisfy the following conditions.
\begin{enumerate*}[label=(\alph*)]
    \item The decomposition in \eqref{eq_endogeneity_dgp} holds with fixed $\psi_{\varepsilon}\in\mathcal H$, and $\mathbb E[\zeta_tu_{x,t}|\mathfrak F_{t-1}]=0$. \label{ass_mds_a}
    \item $\mathbb E[u_{x,t}|\mathfrak F_{t-1}]=0$ and $\mathbb E[\zeta_t|\mathfrak F_{t-1}]=0$. \label{ass_mds_b}
    \item For some $\delta>0$ and deterministic $K<\infty$, $\mathbb E[|u_{x,t}|^{2+\delta}+\Vert\zeta_t\Vert^{2+\delta}\mid\mathfrak F_{t-1}]\leq K$ almost surely, uniformly in $t$. \label{ass_mds_c}
    \item The process $\{(u_{x,t},\Lambda_{\varepsilon,t})\}_{t\in\mathbb Z}$ is strictly stationary and ergodic, with a law that does not depend on $T$.\label{ass_mds_d}
    \item Under \ref{ass_stationary}, $\mathbb E[P\Lambda_{\varepsilon,t}P\mid x_{t-1}']=\Sigma_P$ almost surely, where $x_t'=\mu_x+\sum_{j=0}^{\infty}\rho_T^j u_{x,t-j}$ is the stationary solution of \eqref{eq:predictor}. \label{ass_mds_e}
    \item $\sigma_u^2:=\mathbb E[u_{x,0}^2]\in(0,\infty)$. \label{ass_mds_f}
    \item $\sup_{t\geq 1}\mathbb{E}[u_{x,t}^2\|\zeta_t\|^2]<\infty$.\label{ass_mds_g}
\end{enumerate*}
\end{assumption}
\begin{assumption}[Identification]
\label{ass_identification}
  $\ker \Lambda_{\varepsilon} = \{0\}$.
\end{assumption}
\notationrev{Write $\sigma_t^2:=\mathbb E[u_{x,t}^2\mid\mathfrak F_{t-1}]$.} The moment bound in Assumption~\ref{ass_mds}\ref{ass_mds_c} implies $\sigma_t^2\leq K^{2/(2+\delta)}$ by conditional Jensen's inequality, so $\mathbb E[\sigma_t^4]<\infty$ follows automatically. 
The decomposition and conditional orthogonality give $\Lambda_{\varepsilon,t}=\sigma_t^2(\psi_\varepsilon\otimes\psi_\varepsilon)+\mathbb E[\zeta_t\otimes\zeta_t\mid\mathfrak F_{t-1}]$. Under \ref{ass_stationary}, condition \ref{ass_mds_e} gives $\mathbb E[g(x_0')P\Lambda_{\varepsilon,1}P]=\mathbb E[g(x_0')]\Sigma_P$ for every bounded Borel function $g$, which retains the covariance factorization used for the projected weighted innovations. Condition \ref{ass_mds_g} controls the second moment of the innovation cross product used to estimate $\psi_{\varepsilon}$. It does not impose conditional moment restrictions given future predictor innovations. 
The covariance restrictions in Assumption~\ref{ass_mds}\ref{ass_mds_d}--\ref{ass_mds_e} accommodate both conditional homoskedasticity, $\Lambda_{\varepsilon,t}=\Lambda_\varepsilon$, and certain forms of conditional heteroskedasticity that persist after projection. For example, the residual innovation may follow an ARCH-type process, $\zeta_t=s_t\eta_t$, where $s_t^2=b_0+b_1\min\{\langle\zeta_{t-1},g\rangle^2,M\}$. Here $\{\eta_t\}$ is a centered i.i.d.\ sequence in $\mathcal H$ independent of the predictor innovations, $g\in\mathcal H$ is fixed, and $b_0,b_1,M>0$.
In regime~\ref{ass_stationary}, the conditional variance of the predictor innovation may also depend on the predictor level, provided that the predictor is stationary and ergodic. Specifically, we allow $\sigma_t^2:=\mathbb E[u_{x,t}^2\mid\mathfrak F_{t-1}]=h(x_{t-1}')$, where $h$ is a bounded positive function and $x_t'$ denotes the stationary version of the predictor. This dependence is permissible because projection eliminates the term $\sigma_t^2(\psi_\varepsilon\otimes\psi_\varepsilon)$ from the conditional covariance operator of $\varepsilon_t$.

Assumption~\ref{ass_identification} is equivalent to $\langle\Lambda_\varepsilon h,h\rangle>0$ for every nonzero $h\in\mathcal H$. It excludes error-free directions and ensures nondegeneracy for directional calibration. Let $\{(\lambda_j,f_j)\}_{j\geq1}$ denote the eigenpairs of $\Lambda_\varepsilon$, with $\lambda_1\geq\lambda_2\geq\cdots>0$ and $\{f_j\}_{j\geq1}$ an orthonormal basis of $\mathcal H$. Then
\begin{equation}\label{eq_eigen_01}
    \Lambda_\varepsilon=\sum_{j=1}^\infty\lambda_j f_j\otimes f_j.
\end{equation}
The moment conditions give $\tr(\Lambda_\varepsilon)=\mathbb E\Vert\varepsilon_t\Vert^2<\infty$. Thus $\sum_j\lambda_j<\infty$ and, in infinite dimension, $\lambda_j\to0$. The inverse multiplies the $f_j$ coordinate by $\lambda_j^{-1}$ and is therefore unbounded on $\ran\Lambda_\varepsilon$.\par
The null-distribution proof in Theorem~\ref{thm_unif_gammaest} requires the centered predictor weights $h_t^c$ to satisfy $Q_T\to_p\infty$, as established in Lemma~\ref{lem_weight_dispersion} below. In \eqref{eq:predictor}, $\mu_x$ is a fixed level and the autoregressive intercept is $\mu_x(1-\rho_T)$. This specification excludes a fixed nonzero autoregressive intercept as $\rho_T\to1$. To see why this distinction matters, consider $x_t=x_{t-1}+d+u_{x,t}$ with fixed $d\neq0$ and $x_0=0$. Ergodicity gives $x_t/t\to d$ almost surely. For the canonical weight, $1-|\omega(x)|=O(|x|^{-2})$ as $|x|\to\infty$, so $\omega(x_{t-1})-\sgn(d)=O(t^{-2})$ almost surely. Since centering minimizes the sum of squared deviations, $Q_T\leq\sum_t\{\omega(x_{t-1})-\sgn(d)\}^2=O_p(1)$. Thus $Q_T\to_p\infty$ fails in this example. When the outcome intercept $\gamma$ is known, the procedure instead uses $\sum_t\omega^2(x_{t-1})$, whose ratio to $T$ converges to one along this drifting path.\par

\subsection{Feasible projection: Estimation of the endogeneity direction}\label{app_projection_conditions}
 
The estimator in \eqref{eq_P_hat} does not require a separate rate assumption. OLS orthogonality removes the fitted outcome coefficients, and the conditional orthogonality and moment conditions in Assumption \ref{ass_mds} yield the required convergence rate.
\begin{lemma}[Rate for the OLS endogeneity coefficient]\label{lem_psi_rate}
Suppose Assumptions \ref{assumloc} and \ref{ass_mds} hold. Then, the estimator in \eqref{eq_P_hat} satisfies
\begin{equation}
\Vert\widehat\psi_\varepsilon-\psi_\varepsilon\Vert\,=\,O_p(T^{-1/2})\label{eqc6}
\end{equation}
under both $H_0$ and every fixed alternative, in all five persistence regimes. If $\psi_\varepsilon\neq0$, it follows that $\Vert\widehat P-P\Vert_{\op}=O_p(T^{-1/2})$.
\end{lemma}

\begin{proof}
Set $\widehat\psi_\varepsilon=0$ if $\sum_t\widehat u_{x,t}^2=0$, and $\widehat P=\mathcal I$ if $\widehat\psi_\varepsilon=0$. Both OLS regressions use $(1,x_{t-1})'$, so $\sum_t\widehat u_{x,t}\widehat\varepsilon_{t,\mathrm{OLS}}=\sum_t\widehat u_{x,t}\varepsilon_t$ and $\sum_t\widehat u_{x,t}u_{x,t}=\sum_t\widehat u_{x,t}^2$. Substitution of \eqref{eq_endogeneity_dgp} therefore gives
\begin{equation}
\widehat\psi_\varepsilon-\psi_\varepsilon\,=\,\left(\sum_{t=1}^{T}\widehat u_{x,t}^2\right)^{-1}\sum_{t=1}^T\widehat u_{x,t}\zeta_t\label{eqc7}
\end{equation}
on the event $\{\sum_t\widehat u_{x,t}^2>0\}$. For the denominator, let $R_{u,T}$ be the residual sum of squares from regressing $u_{x,t}$ on $(1,u_{x,t-1})'$ for $t=2,\ldots,T$. Since $\widehat u_{x,t}-u_{x,t}$ is linear in $x_{t-1}$, the predictor recursion gives $\widehat u_{x,t}-\rho_T\widehat u_{x,t-1}=u_{x,t}-a_T-b_Tu_{x,t-1}$ for scalar $a_T,b_T$. The least-squares property and the triangle inequality then give
\begin{equation}
R_{u,T}\,\leq\,\sum_{t=2}^T(\widehat u_{x,t}-\rho_T\widehat u_{x,t-1})^2\leq(1+|\rho_T|)^2\sum_t\widehat u_{x,t}^2.\label{eqc8}
\end{equation}
The martingale-difference property gives $\mathbb E[u_{x,t}]=\mathbb E[u_{x,t}u_{x,t-1}]=0$. Stationarity and ergodicity therefore make both coefficients in this auxiliary regression converge to zero, yielding $R_{u,T}/T\to_p\sigma_u^2>0$. Since $\rho_T$ is bounded, there is a constant $c_0>0$ such that $\mathbb{P}(\sum_t\widehat u_{x,t}^2\geq c_0T)\to1$. 

Now, on the event $\{D_T^c>0\}$, the OLS normal equations give
\begin{equation}
\sum_{t=1}^T\widehat u_{x,t}\zeta_t
=\sum_{t=1}^T u_{x,t}\zeta_t
-\frac{1}{T}\left(\sum_{t=1}^T u_{x,t}\right)\left(\sum_{t=1}^T\zeta_t\right)-\frac{\left(\sum_{t=1}^T\widetilde x_{t-1}u_{x,t}\right)\left(\sum_{t=1}^T\widetilde x_{t-1}\zeta_t\right)}{TD_T^c}. \label{eqc9}
\end{equation}
By Assumptions \ref{ass_mds}\ref{ass_mds_a} and \ref{ass_mds}\ref{ass_mds_g}, martingale orthogonality gives
\begin{equation*}
\mathbb E\left\|\sum_{t=1}^T u_{x,t}\zeta_t\right\|^2=\sum_{t=1}^T\mathbb E[u_{x,t}^2\|\zeta_t\|^2]=O(T).
\end{equation*}
Assumption \ref{ass_mds}\ref{ass_mds_b}-\ref{ass_mds_c} also gives $\sum_t u_{x,t}=O_p(\sqrt T)$ and $\|\sum_t\zeta_t\|=O_p(\sqrt T)$, so the second term in \eqref{eqc9} is $O_p(1)$.

For the last term, the predictor second-moment bounds and the corresponding lower bounds for $TD_T^c$ have orders $T$, $T^{1+a}$, $T^2$, and $T^{2a}\rho_T^{2T}$ under \ref{ass_stationary}, \ref{assumloc_mild}, \ref{assumloc_nearunit}-\ref{assumloc_unit}, and \ref{assumloc_milde}, respectively. More precisely, the ratio of $\sum_t x_{t-1}^2$ to the corresponding order and the ratio of that order to $TD_T^c$ are both bounded in probability. The lower bounds under \ref{ass_stationary}, \ref{assumloc_nearunit}, and \ref{assumloc_unit} follow from the ergodic theorem and the diffusion limit used in Lemma \ref{lem_weight_dispersion} below. Under \ref{assumloc_mild}, the predictor argument in the proof of Theorem 6 of Cai et al. (2026) gives
\begin{equation*}
T^{-1-a/2}\sum_t|x_{t-1}|\xrightarrow{p}\frac{\sigma_u}{\sqrt{-\pi c_x}},
\qquad T^{-a/2}\bar x_T=o_p(1).
\end{equation*}
The lower bound follows from $D_T^c\ge (T^{-1}\sum_t|x_{t-1}|)^2-\bar x_T^2$. Under \ref{assumloc_milde}, the discounted predictor argument following (107) in Cai et al. (2026) gives a nondegenerate Gaussian limit for $T^{-a/2}\rho_T^{-T}(x_T-\mu_x)$; over the last $\lfloor T^a\rfloor$ observations, the discounted and normalized predictor differs from its terminal value by $o_p(1)$ uniformly. This gives the lower bound for $\sum_t x_{t-1}^2$, while the predictor sum bound in the proof of their Theorem 6 gives $T\bar x_T^2=O_p(T^{3a-1}\rho_T^{2T})=o_p(T^{2a}\rho_T^{2T})$.

After truncating the initial condition at a fixed level, the same upper orders hold for $\sum_t\mathbb E x_{t-1}^2$ by the predictor recursion. Since $x_{t-1}$ is predictable and the conditional second moments of $u_{x,t}$ and $\zeta_t$ are uniformly bounded, martingale orthogonality bounds the second moments of $\sum_t x_{t-1}u_{x,t}$ and $\sum_t x_{t-1}\zeta_t$ by a constant times $\sum_t\mathbb E x_{t-1}^2$. Removing the truncation using $x_0=O_p(1)$, and using $\sqrt T|\bar x_T|\le (\sum_t x_{t-1}^2)^{1/2}$ to account for demeaning, we obtain
\begin{equation*}
\frac{|\sum_t\widetilde x_{t-1}u_{x,t}|}{\sqrt{TD_T^c}}=O_p(1),
\qquad
\frac{\|\sum_t\widetilde x_{t-1}\zeta_t\|}{\sqrt{TD_T^c}}=O_p(1).
\end{equation*}
Consequently, the last term in \eqref{eqc9} is $O_p(1)$, and $\|\sum_t\widehat u_{x,t}\zeta_t\|=O_p(\sqrt T)$. Combining this with \eqref{eqc7} and \eqref{eqc8} proves \eqref{eqc6}. The argument applies under both the null and fixed alternatives because \eqref{eqc7} does not depend on $\gamma$ or $\beta$. For $\psi_\varepsilon\ne0$, local Lipschitz continuity of $\psi\mapsto I-\psi\otimes\psi/\|\psi\|^2$ gives $\|\widehat P-P\|_{\mathrm{op}}=O_p(T^{-1/2})$; the event $\{\widehat\psi_\varepsilon=0\}$ has probability tending to zero. This completes the proof.
\end{proof}

For $\psi_\varepsilon\neq0$, the projection operator removes $\psi_\varepsilon V_T$ from the null score in \eqref{eq_score_decomposition}, while replacing the slope by $P\beta$. Theorem~\ref{thm_unif_gammaest} uses the projection rate to justify replacing $P$ by $\widehat P$, and Proposition~\ref{prop_shrinkage_consistency} establishes consistency when $P\beta\neq0$. Changing the covariance weighting through $k$ or $\varpi$ does not restore the removed slope component.\par
The coefficient rate also holds when $\psi_\varepsilon=0$, but $\widehat\psi_\varepsilon/\Vert\widehat\psi_\varepsilon\Vert$ need not converge in that case. If $\psi_\varepsilon=0$ is known, set $\widehat P=P=\mathcal I$ and retain $h_t^c$ to remove the unknown intercept; Section~\ref{app_zero_endogeneity} gives the corresponding null distributions, feasible calibration, and consistency results. A data-dependent decision about whether to project requires separate justification.\par

\subsection{Residual covariance for calibration}\label{app_proof_residual_covariance}\label{rem_OLS_covariance_rates}
To compute the critical values of our tests, we need to estimate the unknown eigenvalues $\lambda_j^P$ of $\Sigma_P$ that appear in the limiting distribution in Theorem~\ref{thm_unif_gammaest}. Let $\widehat\lambda_j^P$ be the eigenvalues of $\widehat P\widehat\Lambda_\varepsilon^{\mathrm{OLS}}\widehat P$, arranged in nonincreasing order with zeros appended as needed. For the OLS residual covariance estimator $\widehat\Lambda_\varepsilon^{\mathrm{OLS}}$ introduced in \eqref{eq_OLS_covariance_def}, we establish below its Hilbert-Schmidt and trace consistency under both the null and fixed alternatives. Together with the projection consistency in Lemma~\ref{lem_psi_rate}, this gives $\sum_{j\geq1}|\widehat\lambda_j^P-\lambda_j^P|=o_p(1)$, which is used in Corollary~\ref{cor_unif_dist} to justify the use of the estimated eigenvalues in computing critical values. No convergence rate is required for this step. Under the predictor conditions of Lemma~\ref{lem_weight_dispersion} below, $\mathbb{P}(D_T^c>0)\to1$ because $D_T^c=0$ implies $Q_T=0$.

\medskip
We write $\|\cdot\|_{\HS}$ for the Hilbert--Schmidt norm: $\|A\|_{\HS}^2=\sum_j\|Ae_j\|^2$, where $\{e_j\}$ is any orthonormal basis of $\mathcal H$.

\begin{lemma}[OLS residual covariance estimator]
\label{lem_OLS_covariance_consistency}
Suppose Assumptions \ref{assumloc} and \ref{ass_mds} hold. Then, under both $H_0$ and every fixed alternative,
\begin{equation}
\left\|\widehat\Lambda_{\varepsilon}^{\mathrm{OLS}}-\Lambda_\varepsilon\right\|_{\HS}+\left|\operatorname{tr}(\widehat\Lambda_{\varepsilon}^{\mathrm{OLS}})-\operatorname{tr}(\Lambda_\varepsilon)\right|\to_p0.
\label{eq_OLS_covariance_rootT}
\end{equation}
\end{lemma}

\begin{proof}[Proof of Lemma~\ref{lem_OLS_covariance_consistency}]
Recall that $D_T^c=T^{-1}\sum_t(x_{t-1}-\bar x_T)^2$ from Section~\ref{app_residual_definitions} and $\widehat\Lambda_\varepsilon^{\mathrm{OLS}}=T^{-1}\sum_t\widehat\varepsilon_{t,\mathrm{OLS}}\otimes\widehat\varepsilon_{t,\mathrm{OLS}}$ from \eqref{eq_OLS_covariance_def}. We work on the event $\{D_T^c>0\}$, whose probability tends to one as aforementioned. 

Let $\bar\varepsilon_T:=T^{-1}\sum_t\varepsilon_t$ and $\overline\Lambda_{\varepsilon,T}:=T^{-1}\sum_t\varepsilon_t\otimes\varepsilon_t$. The OLS normal equations give $\widehat\varepsilon_{t,\mathrm{OLS}}=\varepsilon_t-\bar\varepsilon_T-\widetilde x_{t-1}(\widehat\beta_{\mathrm{OLS}}-\beta)$. Expanding the residual second moment and using $\sum_t\widetilde x_{t-1}=0$ and $T^{-1}\sum_t\widetilde x_{t-1}\varepsilon_t=D_T^c(\widehat\beta_{\mathrm{OLS}}-\beta)$ yields the exact identity
\begin{equation}
    \widehat\Lambda_{\varepsilon}^{\mathrm{OLS}}=\overline\Lambda_{\varepsilon,T}-\bar\varepsilon_T\otimes\bar\varepsilon_T-D_T^c(\widehat\beta_{\mathrm{OLS}}-\beta)\otimes(\widehat\beta_{\mathrm{OLS}}-\beta).
    \label{eq_OLS_identity_unknown}
\end{equation}
Since $\varepsilon_t$ is a martingale difference, the cross terms in $\mathbb E\Vert\bar\varepsilon_T\Vert^2$ vanish, giving $\mathbb E\Vert\bar\varepsilon_T\Vert^2=T^{-1}\tr(\Lambda_\varepsilon)$. Markov's inequality therefore gives $\Vert\bar\varepsilon_T\Vert=O_p(T^{-1/2})$. The predictor bounds in the proof of Lemma \ref{lem_psi_rate}, under the maintained Assumption \ref{assumloc}, yield $\sqrt{TD_T^c}\|\widehat\beta_{\mathrm{OLS}}-\beta\|=(TD_T^c)^{-1/2}\|\sum_t\widetilde x_{t-1}\varepsilon_t\|=O_p(1)$, so $D_T^c\|\widehat\beta_{\mathrm{OLS}}-\beta\|^2=O_p(T^{-1})$. The two correction terms in \eqref{eq_OLS_identity_unknown} have both Hilbert-Schmidt norm and absolute trace $O_p(T^{-1})$.

We put $M_t:=\varepsilon_t\otimes\varepsilon_t-\Lambda_{\varepsilon,t}$ and $H_t:=\Lambda_{\varepsilon,t}-\Lambda_\varepsilon$, so $\overline\Lambda_{\varepsilon,T}-\Lambda_\varepsilon=T^{-1}\sum_t(M_t+H_t)$. The operators $M_t$ are martingale differences in the Hilbert space of Hilbert-Schmidt operators, and $\|\varepsilon_t\|^2-\operatorname{tr}(\Lambda_{\varepsilon,t})$ is a scalar martingale difference. For $p:=\min\{1+\delta/2,2\}>1$, Assumption \ref{ass_mds}\ref{ass_mds_c} bounds their conditional $p$th moments. Theorem 3.1 of \citet{Pinelis2022} gives
$\mathbb{E}\|\frac1T\sum_{t=1}^{T}M_t\|_{\HS}^p+\mathbb E|\frac{1}{T}\sum_{t=1}^{T}\{\|\varepsilon_t\|^2-\operatorname{tr}(\Lambda_{\varepsilon,t})\}|^p\leq CT^{1-p}\to0.$

The operator and trace ergodic limits in \eqref{v16}, established in the proof of Lemma~\ref{newlemmaSY} below, also give
\begin{equation*}
\left\|\frac{1}{T}\sum_{t=1}^{T}H_t\right\|_{\HS}+\left|\frac{1}{T}\sum_{t=1}^{T}\operatorname{tr}(H_t)\right|\to_p0.
\end{equation*}
Thus $\overline\Lambda_{\varepsilon,T}$ is consistent in Hilbert-Schmidt norm and trace. Combining these convergences with the $O_p(T^{-1})$ residual corrections proves \eqref{eq_OLS_covariance_rootT}.
\end{proof}
To verify the intercept condition in Theorem~\ref{thm_unif_gammaest} for $\widetilde\gamma=\widehat\gamma_{\mathrm{OLS}}$, we use the predictor dynamics in \eqref{eq:predictor}, Assumption~\ref{assumloc}, and $x_0=O_p(1)$. These give $|\bar x_T|/(D_T^c)^{1/2}=O_p(1)$: under~\ref{ass_stationary}, $\bar x_T=O_p(1)$ and $(D_T^c)^{-1}=O_p(1)$; under~\ref{assumloc_mild}, $\bar x_T=\mu_x+O_p(T^{a-1/2})$ and $(D_T^c)^{-1}=O_p(T^{-a})$; under~\ref{assumloc_nearunit} and~\ref{assumloc_unit}, $\bar x_T=O_p(T^{1/2})$ and $(D_T^c)^{-1}=O_p(T^{-1})$; and under~\ref{assumloc_milde}, $|\bar x_T|/(D_T^c)^{1/2}=O_p(T^{(a-1)/2})$. The bounds under~\ref{assumloc_nearunit} and~\ref{assumloc_unit} follow from the path limit used in Lemma~\ref{lem_weight_dispersion} below, whose limiting path has positive centered variance almost surely. The orders under~\ref{assumloc_mild} and~\ref{assumloc_milde} follow from the first and second sample moments of $x_t-\mu_x=\rho_T^t(x_0-\mu_x)+\sum_{s=1}^t\rho_T^{t-s}u_{x,s}$. Thus $\widehat\gamma_{\mathrm{OLS}}-\gamma=\bar\varepsilon_T-\bar x_T(\widehat\beta_{\mathrm{OLS}}-\beta)$ gives
\begin{equation*}
\Vert\widehat\gamma_{\mathrm{OLS}}-\gamma\Vert\leq\Vert\bar\varepsilon_T\Vert+\frac{|\bar x_T|}{(D_T^c)^{1/2}}(D_T^c)^{1/2}\Vert\widehat\beta_{\mathrm{OLS}}-\beta\Vert=O_p(T^{-1/2}).
\end{equation*}
Thus the unrestricted OLS intercept is a valid choice of $\widetilde\gamma$ under the conditions used here.\par

\section{Asymptotic theory with an unknown intercept}\label{app_asymptotic_proofs}
This section proves the null distribution, feasible calibration, and fixed-alternative consistency stated in Section~\ref{sec_asymptotic_properties}. We first establish divergence of $Q_T$ and continuity of the weighting operators. We then prove the results using the estimated projection operator, followed by a separate subsection for a known zero endogeneity coefficient. The centered weights remove the outcome intercept from $G_T$, while $G_T^P=\widehat P G_T$ adjusts the score for endogeneity.

\subsection{Preliminary results}\label{app_common_tools}
\begin{lemma}[Divergence of centered weight dispersion]\label{lem_weight_dispersion}
Under \eqref{eq:predictor}, Assumptions \ref{assumloc} and \ref{ass_mds}\ref{ass_mds_a}-\ref{ass_mds_f}, and $x_0=O_p(1)$, the canonical weight satisfies $Q_T\to_p\infty$ in all five persistence regimes. This conclusion holds under the null and fixed alternatives.
\end{lemma}
\begin{proof}
Under~\ref{ass_stationary}, the predictor recursion admits a stationary and ergodic solution $x_t'$ driven by the same innovations as $x_t$. The martingale-difference property gives $\operatorname{Var}(x_0')=\sigma_u^2/(1-\rho_T^2)>0$. Moreover, $x_t-x_t'=\rho_T^t(x_0-x_0')$. Since $|\rho_T|<1$ is fixed and both $\omega$ and $\omega^2$ are bounded and Lipschitz, their sample averages evaluated at $x_t$ and $x_t'$ differ by $o_p(1)$. The ergodic theorem therefore gives
\begin{equation*}
T^{-1}Q_T=\frac{1}{T}\sum_{t=1}^T\omega^2(x_{t-1})-\left\{\frac{1}{T}\sum_{t=1}^T\omega(x_{t-1})\right\}^2\to_p\operatorname{Var}\{\omega(x_0')\}>0.
\end{equation*}
The strict positivity follows from the strict monotonicity of $\omega$ and the nondegeneracy of $x_0'$.\par
\notationrev{Hereafter, let $D[0,1]$ denote the space of real-valued right-continuous paths with left limits, equipped with the usual Skorokhod topology.} Under~\ref{assumloc_mild}, \ref{assumloc_nearunit}, \ref{assumloc_unit}, and~\ref{assumloc_milde}, consider only the first $n_T:=\lfloor T^a\rfloor$ observations. Then $n_T\to\infty$, $n_T\leq T$, and $n_T(\rho_T-1)\to c_x$, so all four regimes have the same local-to-unity scaling on this initial block. The martingale FCLT for the stationary ergodic innovations, applied to their natural filtration, gives $n_T^{-1/2}\sum_{t=1}^{\lfloor n_Tr\rfloor}u_{x,t}\Rightarrow B_u(r)$ in $D[0,1]$, where $B_u$ is Brownian motion with $\mathbb E[B_u(r)^2]=\sigma_u^2r$. Since $\max_{t\leq n_T}|\rho_T|^t=O(1)$ and $x_0=O_p(1)$,
\begin{equation*}
n_T^{-1/2}\max_{0\leq t\leq n_T}\left|\mu_x+\rho_T^t(x_0-\mu_x)\right|=o_p(1).
\end{equation*}
Applying the near-integrated recursion argument of \citet{Phillips1987} over this initial block therefore yields
\begin{equation*}
n_T^{-1/2}x_{\lfloor n_Tr\rfloor}\Rightarrow J_c(r):=\int_0^r e^{c_x(r-s)}\,dB_u(s)\quad\text{in }D[0,1].
\end{equation*}
For each $r>0$, $J_c(r)$ has a nondegenerate Gaussian distribution, so $\mathbb{P}\{J_c(r)=0\}=0$. By Fubini's theorem,
\begin{equation*}
\mathbb{E}\left[\int_0^1 1\{J_c(r)=0\}\,dr\right]=\int_0^1 \mathbb{P}\{J_c(r)=0\}\,dr=0.
\end{equation*}
The integral measures the total time spent at zero. It is nonnegative with expectation zero, so almost surely $J_c(r)\neq0$ for almost every $r$. Because $J_c$ has continuous paths, the Skorokhod representation theorem allows us to realize the scaled predictor paths on a common probability space where they converge uniformly almost surely. At every $r$ with $J_c(r)\neq0$, this gives $\omega(x_{\lfloor n_Tr\rfloor})\to\sgn\{J_c(r)\}$. The sample averages are integrals of these step paths, so bounded convergence applied to the weights and their squares yields
\begin{equation*}
n_T^{-1}\sum_{t=1}^{n_T}\omega(x_{t-1})\to_d\int_0^1\sgn\{J_c(r)\}\,dr,\qquad n_T^{-1}\sum_{t=1}^{n_T}\omega^2(x_{t-1})\to_p1.
\end{equation*}
Consequently,
\begin{equation*}
q_T^\circ:=n_T^{-1}\min_{m\in\mathbb R}\sum_{t=1}^{n_T}\{\omega(x_{t-1})-m\}^2\to_d q_c^\circ:=1-\left\{\int_0^1\sgn\{J_c(r)\}\,dr\right\}^2.
\end{equation*}
The process $J_c$ has the same law as $e^{c_xr}B_u(\tau_c(r))$, where $\tau_c(r):=\int_0^r e^{-2c_xs}\,ds$. To see this, note that $e^{-c_xr}J_c(r)=\int_0^r e^{-c_xs}\,dB_u(s)$ is a centered Gaussian process with independent increments and variance $\sigma_u^2\tau_c(r)$, exactly as for the time-changed Brownian motion $B_u(\tau_c(r))$. Brownian motion starting at zero takes both positive and negative values arbitrarily close to zero almost surely. Since $\tau_c$ is continuous and strictly increasing, continuity of $J_c$ implies that it takes both signs on sets of positive Lebesgue measure in $[0,1]$. Hence $q_c^\circ>0$ almost surely. Finally, retaining only the first $n_T$ nonnegative terms and then minimizing their sum over the center gives
\begin{equation*}
Q_T\geq\sum_{t=1}^{n_T}\{\omega(x_{t-1})-\bar\omega_T\}^2\geq\min_{m\in\mathbb R}\sum_{t=1}^{n_T}\{\omega(x_{t-1})-m\}^2=n_Tq_T^\circ.
\end{equation*}
For every fixed $M>0$, it follows that $\mathbb P(Q_T\leq M)\leq \mathbb P(q_T^\circ\leq M/n_T)\to0$, since $q_T^\circ\to_d q_c^\circ$ and $\mathbb P(q_c^\circ>0)=1$. This proves $Q_T\to_p\infty$. The argument applies under the null and fixed alternatives because $Q_T$ depends only on the predictor sample.
\end{proof}
 
{
\begingroup
\addtocounter{lemma}{-1}
\renewcommand{\thelemma}{\arabic{lemma}A}
\providecommand{\theHlemma}{\arabic{lemma}}
\renewcommand{\theHlemma}{\arabic{lemma}A}

\begin{lemma}[Asymptotic normality and covariance consistency]
\label{newlemmaSY}
Suppose that \eqref{eq:predictor}, Assumption \ref{assumloc}, and Assumption \ref{ass_mds}\ref{ass_mds_a}-\ref{ass_mds_f} hold. 
For the canonical weight, in each of the five persistence regimes, we have
\begin{equation}
PZ_T=\frac{1}{\sqrt{Q_T}}\sum_{t=1}^T h_t^cP\zeta_t\to_d\mathcal Z_P\label{eqcpc}
\end{equation}
where $\mathcal Z_P\sim\mathcal N_{\mathcal H}(0,\Sigma_P)$ and $\Sigma_P=P\Lambda_\varepsilon P$. Here $\mathcal N_{\mathcal H}(0,\Sigma_P)$ denotes the Gaussian law on $\mathcal H$ with mean zero and covariance operator $\Sigma_P$.  Moreover,
\begin{align}
&\left\|\frac{1}{Q_T}\sum_{t=1}^T(h_t^c)^2 (P\zeta_t)\otimes(P\zeta_t)-\Sigma_P \right\|_{\HS}\to_p0, \label{eqcpcc}\\
&\frac{1}{Q_T}\sum_{t=1}^T(h_t^c)^2\|P\zeta_t\|^2\to_p\tr(\Sigma_P).
\label{eqcpte}
\end{align}
These conclusions hold under the null and every fixed alternative.
\end{lemma}
\endgroup

\begin{proof}
All ratios involving $Q_T$ are understood on the event $\{Q_T>0\}$, whose probability tends to one by Lemma \ref{lem_weight_dispersion}. 
We put $C_t=P\Lambda_{\varepsilon,t}P$. Since $P\psi_\varepsilon=0$, Assumption \ref{ass_mds} gives $P\varepsilon_t=P\zeta_t$ and
\begin{equation}
\mathbb E[P\zeta_t\mid\mathfrak F_{t-1}]=0,\quad\mathbb E[u_{x,t}P\zeta_t\mid\mathfrak F_{t-1}]=0,\quad\mathbb E[(P\zeta_t)\otimes(P\zeta_t)\mid\mathfrak F_{t-1}]=C_t.
\label{eq_projected_conditional_moments}
\end{equation}
In particular, $\mathbb E[C_t]=\Sigma_P$. The conditional moment bound also gives $\operatorname{tr}(\Lambda_{\varepsilon,t})\leq K_2$ almost surely for a deterministic $K_2<\infty$.

We first establish the operator and trace averages. In the partial-sum arguments below, $n$ denotes a positive integer tending to infinity and $R>0$ is fixed. We take $n=T$ and $R=1$ for the full sample. Under~\ref{assumloc_milde}, we also use $n=n_T=\lfloor T^a\rfloor$ on each fixed interval $[0,R]$. 
Let $\Pi_m$ project onto the first $m$ elements of a fixed orthonormal basis. For every nonnegative trace-class operator $C$, its diagonal and off-diagonal blocks give
\begin{align*}
\|C-\Pi_m C\Pi_m\|_{\HS}
&\leq\operatorname{tr}\{(\mathcal I-\Pi_m)C(\mathcal I-\Pi_m)\}+2\left[\operatorname{tr}(C)\operatorname{tr}\{(\mathcal I-\Pi_m)C(\mathcal I-\Pi_m)\}\right]^{1/2}.
\end{align*}
For each fixed $m$, the scalar ergodic theorem \citep[Theorem 6.2.1]{Durrett2019} applied to the finitely many entries of $\Pi_m\Lambda_{\varepsilon,t}\Pi_m$ gives convergence of their averages. For each centered entry, \notationrev{let $S_k$ be its partial sum through time $k$. Then} $S_k/k\to0$ almost surely implies $\max_{k\leq nR}|S_k|/n\to0$, which makes the convergence uniform over compact time intervals. If $d_m:=\operatorname{tr}\{(\mathcal I-\Pi_m)\Lambda_\varepsilon(\mathcal I-\Pi_m)\}$, stationarity and the preceding bound imply, for every fixed $R<\infty$,
\begin{align*}
\mathbb E\left[\frac1n\sum_{t=1}^{\lfloor nR\rfloor}\|\Lambda_{\varepsilon,t}-\Pi_m\Lambda_{\varepsilon,t}\Pi_m\|_{\HS}\right]
&\leq R\{d_m+2[\operatorname{tr}(\Lambda_\varepsilon)d_m]^{1/2}\}\to0
\end{align*}
as $m\to\infty$, uniformly in $n$. This also bounds all partial sums up to $\lfloor nR\rfloor$. Removing the finite-dimensional projection and applying the scalar ergodic theorem to the traces yields
\begin{align}
&\sup_{0\leq r\leq R}\left\|\frac1n\sum_{t=1}^{\lfloor nr\rfloor}\Lambda_{\varepsilon,t}-r\Lambda_\varepsilon\right\|_{\HS}
+\sup_{0\leq r\leq R}\left|\frac1n\sum_{t=1}^{\lfloor nr\rfloor}\operatorname{tr}(\Lambda_{\varepsilon,t})-r\operatorname{tr}(\Lambda_\varepsilon)\right|\to_p0.
\label{v16}
\end{align}
The same finite-projection argument applies to $C_t$, with limit $\Sigma_P$, including its trace.

We fix $f\in\mathcal H$ and put $p=\min\{1+\delta/2,2\}>1$. By Doob's maximal inequality \citep[Theorem 4.4.4]{Durrett2019} and the martingale moment inequality of \citet[Theorem 3.1]{Pinelis2022}, for every fixed $R<\infty$, we have
$\mathbb E\max_{k\leq\lfloor nR\rfloor}|\frac{1}{n}\sum_{t=1}^k(u_{x,t}^2-\sigma_t^2)|^p\leq C_R n^{1-p}\to0.$ Combining this bound with the ergodic theorem for $u_{x,t}^2$ yields $\sup_{0\leq r\leq R}|\frac{1}{n}\sum_{t=1}^{\lfloor nr\rfloor}\sigma_t^2-r\sigma_u^2|\to_p0.$ The remaining predictable covariance entries follow from \eqref{eq_projected_conditional_moments} and the projected version of \eqref{v16}. The conditional moment bound makes each normalized predictable covariance jump $O(n^{-1})$ and gives
\begin{align*}
\mathbb E\max_{t\leq\lfloor nR\rfloor}\frac{|u_{x,t}|^2+|\langle P\zeta_t,f\rangle|^2}{n}
&\leq C_{R,f}n^{-\delta/(2+\delta)}\to0.
\end{align*}
These covariance and maximal-jump bounds also hold for every finite collection of response directions. Consequently, the multidimensional martingale FCLT of \citet[Theorem 2.1(ii)]{Whitt2007} gives
\begin{equation}
\frac{1}{\sqrt n}\sum_{t=1}^{\lfloor nr\rfloor}
\begin{pmatrix}
u_{x,t}\\
\langle P\zeta_t,f\rangle
\end{pmatrix}
\Rightarrow
\begin{pmatrix}
B_u(r)\\
W_f(r)
\end{pmatrix}
\quad\text{in }D([0,R],\mathbb R^2),\label{eqpjft}
\end{equation}
where $B_u$ and $W_f$ are independent Brownian motions with variance rates $\sigma_u^2$ and $\langle\Sigma_Pf,f\rangle$, respectively. Thus the joint limit used in (45) of \citet{CaiChenHongTsvetanov2026} holds here without requiring joint stationarity of $u_{x,t}$ and $\zeta_t$.

\paragraph{Cases \ref{ass_stationary} and \ref{assumloc_mild}.} Under \ref{ass_stationary}, Lemma~\ref{lem_weight_dispersion} gives
\begin{equation}
\bar\omega_T\to_p\mathbb E\omega(x_0'),\qquad\frac{Q_T}{T}\to_p\operatorname{Var}\{\omega(x_0')\}>0.\label{lala}
\end{equation}
Under \ref{assumloc_mild}, the stationary approximation and bivariate Gaussian argument preceding (100) in the proof of Theorem 5 of \citet{CaiChenHongTsvetanov2026} give $\bar\omega_T=o_p(1), \frac{1}{T}\sum_{t=1}^T\omega^2(x_{t-1})\to_p1,\frac{Q_T}{T}\to_p1.$ That argument concerns only the predictor innovations; the fixed level $\mu_x$ vanishes under the $T^{a/2}$ normalization. Since $T^{-1/2}\sum_tP\zeta_t=O_p(1)$, it follows that
\begin{equation*}
\langle PZ_T,f\rangle=
\begin{cases}
\displaystyle
\left(\frac{T}{Q_T}\right)^{1/2}\frac{1}{\sqrt T}\sum_{t=1}^T\{\omega(x_{t-1})-\mathbb E\omega(x_0')\}
\langle P\zeta_t,f\rangle+o_p(1),&\text{under \ref{ass_stationary}},\\
\displaystyle
\frac{1}{\sqrt T}\sum_{t=1}^T\omega(x_{t-1})\langle P\zeta_t,f\rangle+o_p(1),
&\text{under \ref{assumloc_mild}}.
\end{cases}
\end{equation*}
The summands on the right are martingale differences. Under \ref{ass_stationary}, $(x'_{t-1},C_t)'$ is stationary and ergodic because $x'_{t-1}$ is a measurable function of the past predictor innovations. The geometric initialization error is negligible for the bounded Lipschitz weights, since $\operatorname{tr}(C_t)\leq K_2$. Applying the preceding finite-projection and trace argument to the bounded nonnegative stationary weight, the covariance restriction in Assumption \ref{ass_mds}\ref{ass_mds_e} gives
\begin{equation*}
\frac{1}{T}\sum_{t=1}^T\{\omega(x_{t-1})-\mathbb E\omega(x'_0)\}^2C_t
\to_p\mathbb E[\{\omega(x'_0)-\mathbb E\omega(x'_0)\}^2C_1]=\operatorname{Var}\{\omega(x'_0)\}\Sigma_P
\end{equation*}
in Hilbert-Schmidt norm and for traces; the trace identity follows by conditional monotone convergence along an orthonormal basis. Under \ref{assumloc_mild}, the projected version of \eqref{v16} and
\begin{align*}
\left\|\frac1T\sum_{t=1}^T\{\omega^2(x_{t-1})-1\}C_t\right\|_{\HS}
+\left|\frac1T\sum_{t=1}^T\{\omega^2(x_{t-1})-1\}\operatorname{tr}(C_t)\right|
&\leq\frac{2K_2}{T}\sum_{t=1}^T\{1-\omega^2(x_{t-1})\}\to_p0
\end{align*}
give the covariance limit $\Sigma_P$. The same calculations over initial fractions of the sample give the corresponding linear quadratic-variation limits. The conditional moment bound verifies the maximal-jump conditions used above. The finite-dimensional martingale CLT and the displayed centering remainders consequently give
\begin{equation}
\langle PZ_T,f\rangle\to_d N(0,\langle\Sigma_Pf,f\rangle).
\label{eqpsct}
\end{equation}
The argument for the projected innovation parallels that for C1 and C2 in (51)–(56) of \citet{CaiChenHongTsvetanov2026}.

\paragraph{Cases \ref{assumloc_nearunit} and \ref{assumloc_unit}.} We use $J_c$ and $q_c^\circ$ from the proof of Lemma \ref{lem_weight_dispersion}. We first establish a compact-interval argument that also applies under \ref{assumloc_milde}, with $n=\lfloor T^a\rfloor$ in place of $T$. Write $X_n(r)=n^{-1/2}x_{\lfloor nr\rfloor}$, so that $X_n\Rightarrow J_c$ on each relevant fixed interval $[0,R]$.

For a bounded Lipschitz function $g$ and $j=0,1,2$, consider $n^{-1}\sum_{t=1}^{\lfloor nR\rfloor}g^j(X_n((t-1)/n))(C_t-\Sigma_P)$ and its trace. Partition $[0,R]$ at deterministic points $0=r_0<\cdots<r_L=R$. On the block $\lfloor nr_i\rfloor<t\leq\lfloor nr_{i+1}\rfloor$, replace the multiplier by $g^j(n^{-1/2}x_{\lfloor nr_i\rfloor})$. The projected version of \eqref{v16} makes each resulting covariance increment $o_p(1)$, while its multiplier is bounded. The approximation error is bounded by a constant times the modulus of continuity of $g(X_n)$ over the partition, because $n^{-1}\sum_{t\leq nR}\operatorname{tr}(C_t)\leq RK_2$. This modulus vanishes in probability as $n\to\infty$ and then the mesh tends to zero, since the limiting predictor has continuous paths.

Let $g_\eta:\mathbb R\to[-1,1]$ be Lipschitz and equal to $\operatorname{sgn}$ outside $[-\eta,\eta]$. Outside $|X_n((t-1)/n)|\leq\eta$, the difference between $\omega(x_{t-1})$ and $g_\eta(X_n((t-1)/n))$ is at most $C/(n\eta^2)$; on the remaining dates it is at most two. The zero occupation time of $J_c$ at zero and boundedness of the weights imply
\begin{align*}
\lim_{\eta\downarrow0}\limsup_{n\to\infty}\mathbb E\left[\frac1n\sum_{t=1}^{\lfloor nR\rfloor}|\omega(x_{t-1})-g_\eta(X_n((t-1)/n))|^2\right]=0.
\end{align*}
The conditional trace bound therefore removes the smoothing from the preceding covariance calculation. For $j=0,1,2$, we obtain
\begin{align}
&\left\|\frac1n\sum_{t=1}^{\lfloor nR\rfloor}\omega^j(x_{t-1})(C_t-\Sigma_P)\right\|_{\HS}
+\left|\frac1n\sum_{t=1}^{\lfloor nR\rfloor}\omega^j(x_{t-1})\{\operatorname{tr}(C_t)-\operatorname{tr}(\Sigma_P)\}\right|\to_p0.
\label{v17}
\end{align}

For the weighted innovation sum, freeze $g_\eta(X_n)$ on the same blocks. The frozen value is $\mathfrak F_{\lfloor nr_i\rfloor}$-measurable and is therefore predictable for every summand in its block. Equation \eqref{eqpjft} gives convergence of the resulting finite sum. Martingale orthogonality bounds its mean squared approximation error by a constant times the expected squared modulus of $g_\eta(X_n)$. This modulus is at most two; hence boundedness and convergence to a continuous predictor limit make the expectation vanish as $n\to\infty$ and then the mesh tends to zero. The limiting sums converge to $\int_0^R g_\eta(J_c(r))\,dW_f(r)$. The same martingale-isometry bound and the preceding smoothing estimate then permit $\eta\downarrow0$. Thus the normalized weighted sum converges to the integral with $\operatorname{sgn}(J_c)$. Using $n=T$ and $R=1$, the predictor limits and this argument give, jointly,
\begin{align*}
\left(\bar\omega_T,\frac{Q_T}{T}\right)
&\to_d\left(\int_0^1\sgn\{J_c(r)\}\,dr,\ q_c^\circ\right),\\
\langle PZ_T,f\rangle
&\to_d
\frac{\displaystyle\int_0^1\sgn\{J_c(r)\}\,dW_f(r)-\displaystyle\left(\int_0^1\sgn\{J_c(r)\}\,dr\right)W_f(1)}{\sqrt{q_c^\circ}}.
\end{align*}
Since $W_f$ is independent of $B_u$, the second limit is conditionally Gaussian given $B_u$, with mean zero and variance
$\frac{\langle\Sigma_Pf,f\rangle}{q_c^\circ}\int_0^1\left\{\sgn\{J_c(r)\}-\int_0^1\sgn\{J_c(s)\}\,ds
\right\}^2 dr=\langle\Sigma_Pf,f\rangle.$ Hence \eqref{eqpsct} also holds in these two cases.

\paragraph{Case \ref{assumloc_milde}.} We retain $n_T=\lfloor T^a\rfloor$ and extend $J_c(r)=\int_0^r e^{c_x(r-s)}\,dB_u(s)$ to $r\geq0$. Define the limiting sign and weight dispersion by
$S_c=\sgn\left\{\int_0^\infty e^{-c_xs}\,dB_u(s)\right\}$ and $
q_c^+=\int_0^\infty\{\sgn(J_c(r))-S_c\}^2\,dr$, respectively. 
The discounted diffusion converges almost surely to a nonzero Gaussian variable, so its sign is eventually $S_c$. Its oscillation near zero also implies $q_c^+>0$. Thus $q_c^+\in(0,\infty)$ almost surely. The results in (68) of \citet{CaiChenHongTsvetanov2026}, together with the discounted predictor argument following their equation (107), give
\begin{equation}
\frac{Q_T}{n_T}\to_d q_c^+, \qquad\bar\omega_T-\sgn(x_T)=O_p(n_T/T),\qquad\sgn(x_T)\to_d S_c,
\label{eqpmws}
\end{equation}
jointly with the compact-interval limits in \eqref{eqpjft} on the $n_T$ time scale.

The required tail bounds follow from the same discounted-predictor localization. For fixed $R,\eta>0$, let $m_T=\lfloor n_TR\rfloor$ and define
\begin{equation*}
\mathcal E_{T,R,\eta}=\left\{
\begin{aligned}
&|\rho_T^{-m_T}(x_{m_T}-\mu_x)|>2\eta\sqrt{n_T},\\
&\max_{m_T\leq k\leq T}\left|\sum_{t=m_T+1}^k\rho_T^{-t}u_{x,t}\right|\leq\eta\sqrt{n_T}
\end{aligned}
\right\}.
\end{equation*}

Doob's $L^p$ maximal inequality, see, for example, Theorem 4.4.4 of \citet{Durrett2019}, yields
$n_T^{-1}\mathbb{E}\max_{m_T\leq k\leq T}|\sum_{t=m_T+1}^k\rho_T^{-t}u_{x,t}|^2\leq\frac{4\sigma_u^2}{n_T}\sum_{t=m_T+1}^T\rho_T^{-2t}\leq C\rho_T^{-2m_T}.$
The compact-interval diffusion limit and this bound imply
$\lim_{\eta\downarrow0}\lim_{R\to\infty}\limsup_{T\to\infty}\mathbb P(\mathcal E_{T,R,\eta}^c)=0.$ On $\mathcal E_{T,R,\eta}$, for all sufficiently large $T$, $x_{t-1}$ has the sign of $x_T$ for $t>m_T$ and $
|\omega(x_{t-1})-\sgn(x_T)|\leq C_\eta n_T^{-1}\rho_T^{-2(t-1)}.$
The canonical weight therefore gives
\begin{align}
&\mathbb E\left[1_{\mathcal E_{T,R,\eta}}\,\frac{1}{\sqrt{n_T}}\left\|\sum_{t=m_T+1}^T\{\omega(x_{t-1})-\sgn(x_T)\}P\zeta_t\right\|\right]
\nonumber\\
&\qquad\qquad\leq
C_\eta n_T^{-3/2}\sum_{t=m_T+1}^T\rho_T^{-2(t-1)}=O_\eta(n_T^{-1/2}\rho_T^{-2m_T}), \label{eq_me_score_tail}
\end{align}
and
\begin{align}
&\mathbb E\left[1_{\mathcal E_{T,R,\eta}}\,\frac{1}{n_T}\sum_{t=m_T+1}^T
\{\omega(x_{t-1})-\sgn(x_T)\}^2(1+\|P\zeta_t\|^2)\right]
\nonumber\\
&\qquad\qquad\leq C_\eta n_T^{-3}\sum_{t=m_T+1}^T\rho_T^{-4(t-1)}=O_\eta(n_T^{-2}\rho_T^{-4m_T}).
\label{eqpmts}
\end{align}
Taking $T\to\infty$, then $R\to\infty$, and finally $\eta\downarrow0$ removes the localization and makes both tails
negligible. These bounds use deterministic upper bounds on $\mathcal E_{T,R,\eta}$ and do not require conditioning on future predictor innovations.

On each compact interval, the stochastic-integral argument used under \ref{assumloc_nearunit}-\ref{assumloc_unit} applies on the $n_T$ time scale. Combining it with \eqref{eq_me_score_tail}, as in (69)-(74) of \citet{CaiChenHongTsvetanov2026}, gives
\begin{equation*}
\frac{1}{\sqrt{n_T}}\sum_{t=1}^T\{\omega(x_{t-1})-\sgn(x_T)\}\langle P\zeta_t,f\rangle
\to_d\lim_{R\to\infty}\left[
\int_0^R\sgn\{J_c(r)\}\,dW_f(r)-S_cW_f(R)\right].
\end{equation*}
Moreover,
\begin{equation*}
\left\|\frac{\bar\omega_T-\sgn(x_T)}{\sqrt{n_T}}\sum_{t=1}^T P\zeta_t\right\|=O_p\left(\sqrt{\frac{n_T}{T}}\right)=o_p(1).
\end{equation*}
Thus replacing $\sgn(x_T)$ by $\bar\omega_T$ does not change this limit. Given $B_u$, the limiting expression is Gaussian with variance $q_c^+\langle\Sigma_Pf,f\rangle$. Division by the jointly convergent $(Q_T/n_T)^{1/2}$ proves \eqref{eqpsct} under \ref{assumloc_milde}.

We next verify tightness in $\mathcal H$. Let $\Pi_m$ project onto the first $m$ elements of a fixed orthonormal basis. Martingale orthogonality, $|\omega|\leq1$, and $\mathbb E[(P\zeta_t)\otimes(P\zeta_t)]=\Sigma_P$ give, for $j=0,1$ and $\lfloor nR\rfloor\leq T$,
\begin{equation*}
\mathbb E\left\|\frac{1}{\sqrt n}\sum_{t=1}^{\lfloor nR\rfloor}\omega^j(x_{t-1})(\mathcal I-\Pi_m)P\zeta_t\right\|^2 \leq R\,\tr\{(\mathcal I-\Pi_m)\Sigma_P(\mathcal I-\Pi_m)\}.
\end{equation*}
The RHS tends to zero as $m\to\infty$. Under \ref{ass_stationary}-\ref{assumloc_unit}, we use $n=T$, $R=1$, $T/Q_T=O_p(1)$, and $|\bar\omega_T|\leq1$. Under \ref{assumloc_milde}, we use $n=n_T$ on each compact interval, followed by \eqref{eq_me_score_tail} and the preceding centering bound; the tail bounds remain valid with $P\zeta_t$ replaced by $(\mathcal I-\Pi_m)P\zeta_t$,
uniformly in $m$. Localizing to $\{Q_T/n>b\}$ and then letting $b\downarrow0$ gives, in every regime and for every $\epsilon>0$, $\lim_{m\to\infty}\limsup_{T\to\infty}
\mathbb P\{\|(\mathcal I-\Pi_m)PZ_T\|>\epsilon\}=0.$ Together with \eqref{eqpsct} and the Cramér-Wold device, this proves \eqref{eqcpc}.

It remains to prove \eqref{eqcpcc} and \eqref{eqcpte}. We put $R_t=(P\zeta_t)\otimes(P\zeta_t)-C_t$. By \eqref{eq_projected_conditional_moments}, $R_t$ is a martingale difference in the Hilbert space of Hilbert-Schmidt operators. The scalar sequence $\|P\zeta_t\|^2-\operatorname{tr}(C_t)$ is also a martingale difference. Since $2p\leq2+\delta$, their conditional $p$th moments are uniformly bounded. Theorem 3.1 of \citet{Pinelis2022} therefore gives, for $j=0,1,2$,
\begin{align}
&\mathbb E\left\|\frac1n\sum_{t=1}^{\lfloor nR\rfloor}\omega^j(x_{t-1})R_t\right\|_{\HS}^p
+\mathbb E\left|\frac1n\sum_{t=1}^{\lfloor nR\rfloor}\omega^j(x_{t-1})\{\|P\zeta_t\|^2-\operatorname{tr}(C_t)\}\right|^p
\leq C_R n^{1-p}\to0.
\label{eqpcmt}
\end{align}
Under \ref{ass_stationary}-\ref{assumloc_unit}, expansion of the centered squared weights yields
\begin{align*}
\frac1{Q_T}\sum_{t=1}^T(h_t^c)^2R_t
&=\frac{T}{Q_T}\sum_{j=0}^2\binom{2}{j}(-\bar\omega_T)^{2-j}\frac1T\sum_{t=1}^T\omega^j(x_{t-1})R_t=o_p(1)
\end{align*}
in Hilbert-Schmidt norm, since $T/Q_T=O_p(1)$. The same expansion proves the scalar trace assertion.

For the predictable component, the stationary weighted covariance calculation above and $\bar\omega_T\to_p\mathbb E\omega(x'_0)$ give $Q_T^{-1}\sum_t(h_t^c)^2(C_t-\Sigma_P)=o_p(1)$ under \ref{ass_stationary}, in Hilbert-Schmidt norm and for traces. Under \ref{assumloc_mild}, the uncentered squared-weight covariance limit gives the constant term after expansion; the linear-weight average is bounded, so its coefficient $\bar\omega_T=o_p(1)$ makes it negligible. Under \ref{assumloc_nearunit}-\ref{assumloc_unit}, \eqref{v17} controls all three terms in that expansion. Thus the predictable component is $o_p(1)$ in the same two senses in all four regimes. Adding it to the martingale component proves \eqref{eqcpcc} and \eqref{eqcpte} under \ref{ass_stationary}-\ref{assumloc_unit}.

Under \ref{assumloc_milde}, we first replace $\bar\omega_T$ by $\sgn(x_T)$. On the first $m_T$ observations, expand $\{\omega(x_{t-1})-\sgn(x_T)\}^2=\omega^2(x_{t-1})-2\sgn(x_T)\omega(x_{t-1})+\{\sgn(x_T)\}^2$. Equation \eqref{eqpcmt}, with $n=n_T$, controls the three sums involving $R_t$, while \eqref{v17} controls those involving $C_t-\Sigma_P$. The terminal sign is a bounded common multiplier in these expansions and is not treated as a predictable weight. Equation \eqref{eqpmts} controls the remaining empirical terms; the same bound and $\operatorname{tr}(C_t)\leq K_2$ control the conditional covariance terms. Both components are therefore $o_p(1)$ after normalization by $n_T$, in Hilbert-Schmidt norm and for traces, in the ordered limits used above. In particular,
$\sum_{t=1}^T\{\omega(x_{t-1})-\sgn(x_T)\}^2
(1+\|P\zeta_t\|^2)=O_p(n_T)$, and 
$\sum_{t=1}^T(1+\|P\zeta_t\|^2)=O_p(T).$ Applying the Cauchy-Schwarz inequality as in (76) of \citet{CaiChenHongTsvetanov2026}, we obtain
\begin{align*}
&\frac{1}{n_T}\sum_{t=1}^T\left|(h_t^c)^2-\{\omega(x_{t-1})-\sgn(x_T)\}^2\right|
(1+\|P\zeta_t\|^2)\\
&\quad\leq
\frac{2|\bar\omega_T-\sgn(x_T)|}{n_T}\left[\sum_{t=1}^T\{\omega(x_{t-1})-\sgn(x_T)\}^2
(1+\|P\zeta_t\|^2)\right]^{1/2}\left[\sum_{t=1}^T(1+\|P\zeta_t\|^2)\right]^{1/2}\\
&\qquad+\frac{|\bar\omega_T-\sgn(x_T)|^2}{n_T}\sum_{t=1}^T(1+\|P\zeta_t\|^2)\,=\,O_p\left(\sqrt{\frac{n_T}{T}}+\frac{n_T}{T}\right)=o_p(1).
\end{align*}
Thus sample-mean centering preserves both limits. Since $n_T/Q_T=O_p(1)$ by \eqref{eqpmws},
\eqref{eqcpcc} and \eqref{eqcpte} follow under \ref{assumloc_milde} as well.
The argument concerns only the innovations and predictors and therefore applies under the null and fixed alternatives, completing the proof.
\end{proof}
}

\begin{lemma}[Continuity of the weighting operators]\label{app_lem_Rk_consistency}
Let $C_T$ and $C$ be bounded nonnegative self-adjoint operators with $\Vert C_T-C\Vert_{\op}\to_p0$. For fixed $\alpha>0$, $\varpi\in[0,1]$, and $k\in\{\TikhIdx,\RidgeIdx\}$, the maps defined in Section~\ref{subsec_applied_tests} satisfy
\begin{equation}
\Vert A_{k,\alpha}(C_T)-A_{k,\alpha}(C)\Vert_{\op}\to_p0,\qquad \Vert R_{k,\alpha,\varpi}(C_T)-R_{k,\alpha,\varpi}(C)\Vert_{\op}\to_p0. \label{eq_Rk_consistency}
\end{equation}
\end{lemma}
\begin{proof}
Since $\alpha>0$, the inverses of $C+\alpha\mathcal I$ and $C^2+\alpha\mathcal I$, and their sample counterparts, have operator norms at most $\alpha^{-1}$. Continuity of addition, multiplication, and inversion in operator norm therefore gives continuity of $A_{k,\alpha}$ and, by \eqref{eq_weighting_operator}, of $R_{k,\alpha,\varpi}$. The conclusion follows from the continuous mapping theorem.
\end{proof}

\subsection{Null distribution}\label{app_proof_centered}
The proof of Theorem~\ref{thm_unif_gammaest} establishes the Gaussian limit of the projected score and consistency of its covariance estimator, then applies continuity of the weighting operators.
\begin{proof}[Proof of Theorem~\ref{thm_unif_gammaest}]
By Lemma \ref{lem_weight_dispersion}, $Q_T\to_p\infty$. {Throughout the proof, all ratios involving $Q_T^{-1}$ are understood on the event $\{Q_T>0\}$, whose probability tends to 1. Then $\sum_t(h_t^c/\sqrt{Q_T})^2=1$ and $(h_t^c/\sqrt{Q_T})^2\leq4/Q_T$ on $\{Q_T>0\}$. Lemma~\ref{newlemmaSY} gives $PZ_T\to_d\mathcal Z_P$, where $\mathcal Z_P\sim\mathcal N_{\mathcal H}(0,\Sigma_P)$ is centered Gaussian in $\mathcal H$ with covariance operator $\Sigma_P$.
Since $\varepsilon_t$ is a martingale difference with respect to $\mathfrak{F}_t$ and $\omega(x_{t-1})$ is predictable and bounded, martingale orthogonality yields
\begin{equation*}
\mathbb{E}\left\|\sum_{t=1}^T\omega(x_{t-1})\varepsilon_t\right\|^2+\mathbb{E}\left\|\sum_{t=1}^T\varepsilon_t\right\|^2\leq2T\tr(\Lambda_\varepsilon).
\end{equation*}
Consequently, using $|\bar\omega_T|\leq1$,
\begin{equation*}
\left\|\psi_\varepsilon V_T+Z_T\right\|=\frac{1}{\sqrt{Q_T}}\left\|\sum_{t=1}^T\omega(x_{t-1})\varepsilon_t-\bar\omega_T\sum_{t=1}^T\varepsilon_t\right\|=Q_T^{-1/2}O_p(\sqrt T).
\end{equation*}
Lemma \ref{lem_psi_rate} gives $\|\widehat P-P\|_{\op}=O_p(T^{-1/2})$. Under $H_0$, $P\psi_\varepsilon=0$ therefore implies
$G_T^P=PZ_T+(\widehat P-P)(\psi_\varepsilon V_T+Z_T),$ and $
\|(\widehat P-P)(\psi_\varepsilon V_T+Z_T)\|\leq\|\widehat P-P\|_{\op}\|\psi_\varepsilon V_T+Z_T\|=Q_T^{-1/2}O_p(1)=o_p(1).$ It follows that $G_T^P\to_d\mathcal Z_P$. The bound for the innovation sum and the projection remainder also hold under fixed alternatives.

We next establish consistency of $\widehat\Sigma_P$. Under $H_0$,
$\widehat P(y_t-\widetilde\gamma)-P\zeta_t=(\widehat P-P)\varepsilon_t+\widehat P(\gamma-\widetilde\gamma).$ Since $\sum_t\|\varepsilon_t\|^2=O_p(T)$, $\|\widehat P\|_{\op}\leq1$, and $\|\widetilde\gamma-\gamma\|=o_p(1)$,
\begin{align*}
\sum_{t=1}^T(h_t^c/\sqrt{Q_T})^2\|\widehat P(y_t-\widetilde\gamma)-P\zeta_t\|^2
&\leq\frac{8}{Q_T}\|\widehat P-P\|_{\text{op}}^2\sum_{t=1}^T\|\varepsilon_t\|^2+2\|\gamma-\widetilde\gamma\|^2\\
&=Q_T^{-1}O_p(1)+o_p(1)=o_p(1).
\end{align*}
By \eqref{eqcpte}, $\sum_t(h_t^c/\sqrt{Q_T})^2\|P\zeta_t\|^2=O_p(1)$. \notationrev{Expanding the outer products in the definition of $\widehat\Sigma_P$ in Section~\ref{subsec_applied_tests}} and applying the Cauchy-Schwarz inequality gives
\begin{align*}
&\left\|\widehat\Sigma_P-\sum_{t=1}^T(h_t^c/\sqrt{Q_T})^2(P\zeta_t)\otimes(P\zeta_t)\right\|_{\HS}\\
&\qquad\leq\,2\left(\sum_{t=1}^T(h_t^c/\sqrt{Q_T})^2\|P\zeta_t\|^2\right)^{1/2}\left(\sum_{t=1}^T(h_t^c/\sqrt{Q_T})^2\|\widehat P(y_t-\widetilde\gamma)-P\zeta_t\|^2\right)^{1/2}\\
&\qquad\qquad+~\sum_{t=1}^T(h_t^c/\sqrt{Q_T})^2\|\widehat P(y_t-\widetilde\gamma)-P\zeta_t\|^2=o_p(1).
\end{align*}
Combining this bound with \eqref{eqcpcc} yields $\|\widehat\Sigma_P-\Sigma_P\|_{\HS}\to_p0$, and hence $\|\widehat\Sigma_P-\Sigma_P\|_{\text{op}}\to_p0$.}

Lemma \ref{app_lem_Rk_consistency} now gives $\Vert R_{k,\alpha,\varpi}(\widehat\Sigma_P)-R_{k,\alpha,\varpi}(\Sigma_P)\Vert_{\op}=o_p(1)$. Since $\Vert G_T^P\Vert=O_p(1)$, the quadratic representation following \eqref{eq_weighting_operator} implies
\begin{equation*}
\widetilde{\ST}_k(\varpi)=\langle R_{k,\alpha,\varpi}(\Sigma_P)G_T^P,G_T^P\rangle+o_p(1)\to_d\langle R_{k,\alpha,\varpi}(\Sigma_P)\mathcal Z_P,\mathcal Z_P\rangle.
\end{equation*}
For every nonzero $h\in\ran P$, Assumption~\ref{ass_identification} gives $\langle\Sigma_Ph,h\rangle=\langle\Lambda_\varepsilon h,h\rangle>0$, so $\Sigma_P$ is injective on $\ran P$. The spectral representation of $\mathcal Z_P$, together with \eqref{eq_wk_def}, identifies the limiting quadratic form with the weighted chi-square series in \eqref{eq_tilde_Sk_null_limit}. This series is finite almost surely because $w_{k,\alpha,\varpi}(r)\leq C_{\alpha,\varpi}r$ and $\Sigma_P$ is trace-class.
\end{proof}

\subsection{Feasible critical values}\label{app_proof_calibration}
To prove Corollary~\ref{cor_unif_dist}, we control the eigenvalue estimation error and the omitted spectral tail, then establish convergence of the resulting critical value.
\begin{proof}[Proof of Corollary~\ref{cor_unif_dist}]
{Lemma \ref{lem_OLS_covariance_consistency} gives Hilbert-Schmidt and trace consistency of $\widehat\Lambda_\varepsilon^{\mathrm{OLS}}$, while Lemma \ref{lem_psi_rate} gives $\|\widehat P-P\|_{\op}=o_p(1)$. Consequently,
$\|\widehat P\widehat\Lambda_\varepsilon^{\mathrm{OLS}}\widehat P-\Sigma_P\|_{\op}\leq\|\widehat\Lambda_\varepsilon^{\mathrm{OLS}}-\Lambda_\varepsilon\|_{\op}+2\|\widehat P-P\|_{\op}\|\Lambda_\varepsilon\|_{\op}=o_p(1).$
Since $\widehat\Lambda_\varepsilon^{\mathrm{OLS}}$ is nonnegative and $\mathcal I-P$ has rank at most one, cyclicity of the trace and trace duality also give
\begin{align*}
\left|\operatorname{tr}(\widehat P\widehat\Lambda_\varepsilon^{\mathrm{OLS}}\widehat P)-\operatorname{tr}(\Sigma_P)\right|
&\leq\|\widehat P-P\|_{\op}\operatorname{tr}(\widehat\Lambda_\varepsilon^{\mathrm{OLS}})+\left|\operatorname{tr}(\widehat\Lambda_\varepsilon^{\mathrm{OLS}}-\Lambda_\varepsilon)\right|+\|\widehat\Lambda_\varepsilon^{\mathrm{OLS}}-\Lambda_\varepsilon\|_{\op}\to_p0.
\end{align*}
Use nonincreasing eigenvalue sequences, appending zeros if necessary. Nonnegativity and the min--max eigenvalue bound imply, for every fixed $m$,
\begin{align*}
\sum_{j\geq1}|\widehat\lambda_j^P-\lambda_j^P|
&\leq2\sum_{j\leq m}|\widehat\lambda_j^P-\lambda_j^P|+\left|\operatorname{tr}(\widehat P\widehat\Lambda_\varepsilon^{\mathrm{OLS}}\widehat P)-\operatorname{tr}(\Sigma_P)\right|+2\sum_{j>m}\lambda_j^P\\
&\leq2m\|\widehat P\widehat\Lambda_\varepsilon^{\mathrm{OLS}}\widehat P-\Sigma_P\|_{\op}+\left|\operatorname{tr}(\widehat P\widehat\Lambda_\varepsilon^{\mathrm{OLS}}\widehat P)-\operatorname{tr}(\Sigma_P)\right|+2\sum_{j>m}\lambda_j^P.
\end{align*}
Letting $T\to\infty$ and then $m\to\infty$ proves $\sum_{j\geq1}|\widehat\lambda_j^P-\lambda_j^P|=o_p(1)$.}

For fixed $k$, $\alpha$, and $\varpi$, the weight function $w:=w_{k,\alpha,\varpi}$ in \eqref{eq_wk_def} has a bounded derivative on $[0,\infty)$, so $|w(r)-w(s)|\leq L|r-s|$ for a finite constant $L$. It also satisfies $0\leq w(r)\leq C_{\alpha,\varpi}r$ for a finite constant $C_{\alpha,\varpi}$. Using the same standard normal variables as in \eqref{eq_plugin_reference}, independently of the data, define $\mathcal Q_k^P:=\sum_{j\geq1}w(\lambda_j^P)\varkappa_j^2$. \notationrev{Write $\mathbb E_\varkappa$ for expectation over these normal variables, conditional on the data.} The triangle inequality and $\mathbb E_\varkappa[\varkappa_j^2]=1$ give 
{
\begin{equation*}
\mathbb E_{\varkappa}\left|\widehat{\mathcal Q}_{k,T}^P-\mathcal Q_k^P\right|
\leq L\sum_{j\geq1}|\widehat\lambda_j^P-\lambda_j^P|+C_{\alpha,\varpi}\sum_{j>J_T}\lambda_j^P=o_p(1).
\end{equation*}
The first term vanishes by the eigenvalue convergence just established; the second vanishes because $J_T\to\infty$ and $\Sigma_P$ is trace-class.}

Let $F$ be the distribution function of $\mathcal Q_k^P$. The weights are nonnegative and summable, with at least one positive weight by identification and $\ran P\neq\{0\}$; hence $F$ is continuous on $\mathbb R$ and strictly increasing on $(0,\infty)$. Let $\widehat F_T$ be the conditional distribution function of $\widehat{\mathcal Q}_{k,T}^P$. For each fixed $x\in\mathbb R$ and $\epsilon>0$, the bound $\mathbb E_{\varkappa}\left|\widehat{\mathcal Q}_{k,T}^P-\mathcal Q_k^P\right|=o_p(1)$ and conditional Markov's inequality give $F(x-\epsilon)-o_p(1)\leq\widehat F_T(x)\leq F(x+\epsilon)+o_p(1)$. Continuity of $F$ then gives $\widehat F_T(x)\to_p F(x)$. Write $q_{1-a_0}^P$ for the unique positive $(1-a_0)$-quantile of $F$. Since $F(q_{1-a_0}^P-\epsilon)<1-a_0<F(q_{1-a_0}^P+\epsilon)$ for every $\epsilon>0$, applying the distribution-function convergence at these two points yields $\widehat q_{1-a_0}^P\to_p q_{1-a_0}^P$. Theorem~\ref{thm_unif_gammaest}, Slutsky's theorem, and continuity at this quantile now prove \eqref{eq_size_centered}. When $\psi_\varepsilon=0$ is known, $\widehat P=P=\mathcal I$, so the projection error is zero and the same calibration argument applies.
\end{proof}

\subsection{Fixed-alternative consistency}\label{app_consistency}\label{sec_consistency2}
For fixed $\varpi\in[0,1)$, \eqref{eq_applied_stabilization_floor} shows that $\Vert G_T^P\Vert\to_p\infty$ implies divergence of $\widetilde{\ST}_k(\varpi)$. We first establish a deterministic signal bound and then prove consistency of the feasible test.

\subsubsection{Growth of the centered signal}\label{app_centered_signal}
Recall $N_T=\sum_t x_{t-1}h_t^c$. The signal in $G_T$ is $\beta N_T/\sqrt{Q_T}$. The following bound shows that its scalar factor diverges whenever $Q_T\to_p\infty$.
\begin{lemma}[Centered signal and weight dispersion]\label{lem_centered_ratio}
For the canonical weight, $N_T\geq Q_T\geq0$ for every predictor sample. On $\{Q_T>0\}$, $N_T/\sqrt{Q_T}\geq\sqrt{Q_T}$. Under the conditions of Lemma~\ref{lem_weight_dispersion}, it follows that $N_T/\sqrt{Q_T}\to_p\infty$.
\end{lemma}
\begin{proof}
Expanding the double sums gives the pairwise identities
\begin{equation}
N_T=\frac{1}{2T}\sum_{s=1}^T\sum_{t=1}^T(x_{t-1}-x_{s-1})\{\omega(x_{t-1})-\omega(x_{s-1})\}, \label{nref}
\end{equation}
\begin{equation}
Q_T=\frac{1}{2T}\sum_{s=1}^T\sum_{t=1}^T\{\omega(x_{t-1})-\omega(x_{s-1})\}^2. \label{dref}
\end{equation}
For the canonical weight, $0<\omega'(x)=(1+x^2)^{-3/2}\leq1$. Thus $\omega(x)-\omega(y)$ has the same sign as $x-y$ and absolute value at most $|x-y|$, giving $(x-y)\{\omega(x)-\omega(y)\}\geq\{\omega(x)-\omega(y)\}^2$ for all $x,y\in\mathbb R$. Applying this inequality term by term in \eqref{nref} and \eqref{dref} yields $N_T\geq Q_T$. On $\{Q_T>0\}$, Lemma~\ref{lem_weight_dispersion} therefore gives $N_T/\sqrt{Q_T}\geq\sqrt{Q_T}\to_p\infty$. The ratio may be defined arbitrarily on $\{Q_T=0\}$, whose probability tends to zero.
\end{proof}

\subsubsection{Statistic divergence and feasible rejection}\label{app_stabilization}\label{rem_boundary_asymmetry}\label{rem_Stein_shrinkage}
We now prove Proposition~\ref{prop_shrinkage_consistency} by combining divergence of the projected score with an $O_p(1)$ bound for the critical value.
\begin{proof}[Proof of Proposition~\ref{prop_shrinkage_consistency}]
On $\{Q_T>0\}$, centering removes the intercept exactly, giving
\begin{equation*}
G_T^P=\widehat P\beta\frac{N_T}{\sqrt{Q_T}}+\widehat P(\psi_\varepsilon V_T+Z_T),
\end{equation*}
{where $V_T$ and $Z_T$ are defined in \eqref{eq_score_decomposition}. The innovation and projection bounds in the proof of Theorem \ref{thm_unif_gammaest} hold under fixed alternatives. Thus, by Lemma \ref{newlemmaSY}, $\widehat P(\psi_\varepsilon V_T+Z_T)=PZ_T+(\widehat P-P)(\psi_\varepsilon V_T+Z_T)=PZ_T+o_p(1)=O_p(1).$
Since $\|\widehat P\beta\|\to_p\|P\beta\|>0$, Lemma \ref{lem_centered_ratio} now gives}
\begin{equation*}
\Vert G_T^P\Vert\geq\Vert\widehat P\beta\Vert\frac{N_T}{\sqrt{Q_T}}-O_p(1)\to_p\infty.
\end{equation*}
Thus $\widetilde{\ST}(0)=\Vert G_T^P\Vert^2\to_p\infty$, and \eqref{eq_applied_stabilization_floor} implies $\widetilde{\ST}_k(\varpi)\to_p\infty$ for fixed $\varpi\in[0,1)$. This argument requires no bound on $\widehat\Sigma_P$ under the alternative.\par
For the critical value, conditional on the data, the estimated eigenvalues are fixed and the auxiliary variables $\varkappa_j$ are independent standard normal variables. Thus $\mathbb E[\varkappa_j^2\mid\text{data}]=1$, and the bound $0\leq w_{k,\alpha,\varpi}(r)\leq C_{\alpha,\varpi}r$ gives
\begin{equation*}
\begin{aligned}
\mathbb E[\widehat{\mathcal Q}_{k,T}^P\mid\text{data}]
&=\sum_{j=1}^{J_T}w_{k,\alpha,\varpi}(\widehat\lambda_j^P)
\leq C_{\alpha,\varpi}\sum_{j\geq1}\widehat\lambda_j^P=C_{\alpha,\varpi}\tr(\widehat P\widehat\Lambda_\varepsilon^{\mathrm{OLS}}\widehat P)\\
&
\leq C_{\alpha,\varpi}\tr(\widehat\Lambda_\varepsilon^{\mathrm{OLS}})
\leq\frac{C_{\alpha,\varpi}}{T}\sum_{t=1}^T\Vert\varepsilon_t\Vert^2
=O_p(1).
\end{aligned}
\end{equation*}
The trace inequality uses that $\widehat P$ is an orthogonal projection operator. The least-squares property gives $\sum_t\Vert\widehat\varepsilon_{t,\mathrm{OLS}}\Vert^2\leq\sum_t\Vert\varepsilon_t\Vert^2$, and $\mathbb E[T^{-1}\sum_t\Vert\varepsilon_t\Vert^2]=\tr(\Lambda_\varepsilon)<\infty$. Conditional Markov's inequality therefore yields
\begin{equation*}
\widehat q_{1-a_0}^P\leq a_0^{-1}\sum_{j=1}^{J_T}w_{k,\alpha,\varpi}(\widehat\lambda_j^P)=O_p(1).
\end{equation*}
Together with divergence of $\widetilde{\ST}_k(\varpi)$, this proves $\mathbb P\{\widetilde{\ST}_k(\varpi)>\widehat q_{1-a_0}^P\}\to1$.
\end{proof}
At $\varpi=0$, $R_{k,\alpha,0}(C)=\mathcal I$ and $\widetilde{\ST}(0)=\Vert G_T^P\Vert^2$. The null-limit argument in the proof of Theorem~\ref{thm_unif_gammaest} also applies at $\varpi=1$, but the fixed identity lower bound disappears. For ridge weighting ($k=\RidgeIdx$), $\langle A_{\RidgeIdx,\alpha}(C)f,f\rangle\geq\Vert f\Vert^2/(\Vert C\Vert_{\op}+\alpha)$, whose coefficient can decrease as $\Vert\widehat\Sigma_P\Vert_{\op}$ grows under an alternative. For Tikhonov weighting ($k=\TikhIdx$), the eigenvalue weight $r/(r^2+\alpha)$ vanishes as $r\downarrow0$ or $r\to\infty$. Thus the preceding consistency argument requires $\varpi<1$; consistency of the pure penalized statistics requires separate analysis. The term \emph{Stein-type} describes shrinkage of the weighting operator toward the identity, without asserting a uniform power improvement.\par

\subsection{Known zero endogeneity coefficient}\label{app_zero_endogeneity}
{When $\psi_{\varepsilon}=0$ is known, we set $\widehat{P}=P=\mathcal{I}$, and retain the centered weights to remove the unknown intercept. Lemma~\ref{newlemmaSY} then gives $Z_{T}\to_d \mathcal{N}_\mathcal{H}(0,\Lambda_{\varepsilon})$ and the corresponding weighted covariance and trace limits under Assumption~\ref{assumloc} and \ref{ass_mds}\ref{ass_mds_a}-\ref{ass_mds_f}. Here the Gaussian limit has mean zero and covariance operator $\Lambda_\varepsilon$.  Under $H_0$, $G_T=Z_T$ and $\varepsilon_t=\zeta_t$. If $\|\widetilde{\gamma}-\gamma\|=o_p(1),$ the covariance approximation and spectral argument in the proof of Theorem~\ref{thm_unif_gammaest} give its null limit conclusion with $\Sigma_P=\Lambda_{\varepsilon},$ under the remaining identification condition.

Under the additional conditions of Corollary \ref{cor_unif_dist}, Lemma \ref{lem_OLS_covariance_consistency} gives Hilbert-Schmidt and trace consistency of $\widehat\Lambda_\varepsilon^{\mathrm{OLS}}$.} With $\widehat P=P=\mathcal I$, the reference law and quantile arguments in that corollary's proof apply directly, giving the size conclusion in \eqref{eq_size_centered}.\par
Under a fixed alternative, $G_T=\beta N_T/\sqrt{Q_T}+Z_T$. Lemma~\ref{lem_centered_ratio} gives $N_T/\sqrt{Q_T}\to_p\infty$, while $\Vert Z_T\Vert=O_p(1)$. Consequently, $\widetilde{\ST}(0)$ and $\widetilde{\ST}_k(\varpi)$ diverge for every fixed $\beta\neq0$, with fixed $\alpha>0$ and $\varpi\in[0,1)$. The OLS residual-sum bound in Section~\ref{app_stabilization} gives $\widehat q_{1-a_0}^P=O_p(1)$, so the rejection probability converges to one. The separate known-intercept procedure in Section~\ref{app_known_benchmark} uses uncentered weights.

\section{Directional inference with an unknown intercept}\label{app_directional}
This section first establishes calibration under the global null $\beta=0$ for the projected statistics based on $\langle G_T^P,{\notationrev{\varphi}}\rangle$. It then considers testing $H_0^{\notationrev{\varphi}}:\langle\beta,{\notationrev{\varphi}}\rangle=0$ using $\langle G_T,{\notationrev{\varphi}}\rangle$ without estimating a projection. {Under the conditions of Corollary \ref{cor_linear_predictability},} this partial-null calibration holds in regimes~\ref{ass_stationary} and~\ref{assumloc_mild}, and across all five regimes when $\langle\psi_\varepsilon,{\notationrev{\varphi}}\rangle=0$. The final subsection relates the directional scores to the global statistics. Known-intercept directional inference is treated separately in Section~\ref{app_known_directional}.

\subsection{Projected directional inference}\label{app_projected_directional}

\subsubsection{Statistics and studentization}\label{app_directional_definitions}\label{subsec_directional_statistics}
We first define scalar statistics for a unit direction ${\notationrev{\varphi}}$, then apply them to an estimated projected direction. Unit normalization fixes the scale of the penalty. Use the score and sample moments in \eqref{eq_score_notation_bridge}, and let $\lambda_{\notationrev{\varphi}}:=\langle\Lambda_\varepsilon{\notationrev{\varphi}},{\notationrev{\varphi}}\rangle$ and $\widehat\lambda_{\notationrev{\varphi}}:=\langle\widehat\Lambda_\varepsilon^{\mathrm{OLS}}{\notationrev{\varphi}},{\notationrev{\varphi}}\rangle$. At $\varpi=0$, we suppress $k$ and write the squared directional score and its studentized form as
\begin{equation}
\widetilde{\ST}_{\notationrev{\varphi}}(0):=\langle G_T,{\notationrev{\varphi}}\rangle^2,\qquad \frac{\widetilde{\ST}_{\notationrev{\varphi}}(0)}{\widehat\lambda_{\notationrev{\varphi}}}=\frac{\langle G_T,{\notationrev{\varphi}}\rangle^2}{\widehat\lambda_{\notationrev{\varphi}}}. \label{eq_linear_predictability_stat_centered}
\end{equation}
Write $\widetilde c_{\notationrev{\varphi}}:=\langle\widehat{\mathcal C}_{\widetilde\xi}{\notationrev{\varphi}},{\notationrev{\varphi}}\rangle$, so $\widetilde\eta^{-1}\widetilde c_{\notationrev{\varphi}}=\langle\widehat\Sigma{\notationrev{\varphi}},{\notationrev{\varphi}}\rangle$. This normalized second moment determines the penalized weighting, whereas $\widehat\lambda_{\notationrev{\varphi}}$ uses unrestricted residuals for calibration. Applying the scalar versions of \notationrev{\eqref{eq_weighting_operator}}, with fixed $\alpha>0$, gives
\begin{equation}
\widetilde{\ST}_{{\notationrev{\varphi}},\TikhIdx}(1):=\frac{T\widetilde c_{\notationrev{\varphi}}\langle\widehat\mu_{\widetilde\xi},{\notationrev{\varphi}}\rangle^2}{\widetilde c_{\notationrev{\varphi}}^2+\widetilde\eta^2\alpha},\qquad \widetilde{\ST}_{{\notationrev{\varphi}},\RidgeIdx}(1):=\frac{T\langle\widehat\mu_{\widetilde\xi},{\notationrev{\varphi}}\rangle^2}{\widetilde c_{\notationrev{\varphi}}+\widetilde\eta\alpha}. \label{eq_linear_PLR_unknown}
\end{equation}
For $k\in\{\TikhIdx,\RidgeIdx\}$ and $0<\varpi<1$, define the combined statistic by
\begin{equation}
\widetilde{\ST}_{{\notationrev{\varphi}},k}(\varpi):=\varpi\widetilde{\ST}_{{\notationrev{\varphi}},k}(1)+(1-\varpi)\widetilde{\ST}_{\notationrev{\varphi}}(0). \label{eq_linear_stein_unknown}
\end{equation}
Studentization divides $\widetilde{\ST}_{{\notationrev{\varphi}},k}(\varpi)$ by $w_{k,\alpha,\varpi}(\widehat\lambda_{\notationrev{\varphi}})$ in \eqref{eq_wk_def}. For $\varpi=0$, the divisor is $\widehat\lambda_{\notationrev{\varphi}}$; for $\varpi=1$, it is $w_{k,\alpha,1}(\widehat\lambda_{\notationrev{\varphi}})$. These divisors estimate the scale parameters of the null limits established below, yielding $\chi_1^2$ limits under the corresponding conditions. The studentized ratios are defined when $\widehat\lambda_{\notationrev{\varphi}}>0$.\par
For a prespecified ${\notationrev{\varphi}}$ with $P{\notationrev{\varphi}}\neq0$, set $\widehat{\notationrev{\varphi}}_P:=\widehat P{\notationrev{\varphi}}/\Vert\widehat P{\notationrev{\varphi}}\Vert$ whenever $\widehat P{\notationrev{\varphi}}\neq0$. The common factor $\Vert\widehat P{\notationrev{\varphi}}\Vert^{-2}$ cancels in the numerator and denominator of \eqref{eq_linear_predictability_stat_centered}, giving $\widetilde{\ST}_{\widehat{\notationrev{\varphi}}_P}(0)/\widehat\lambda_{\widehat{\notationrev{\varphi}}_P}=\mathcal T_{{\notationrev{\varphi}},P}$ as defined in \eqref{eq_applied_directional_statistic}. Replacing ${\notationrev{\varphi}}$ by $\widehat{\notationrev{\varphi}}_P$ in \eqref{eq_linear_predictability_stat_centered}--\eqref{eq_linear_stein_unknown}, including in $\widetilde c_{\notationrev{\varphi}}$, $\widehat\lambda_{\notationrev{\varphi}}$, and the studentizing factors, defines the projected penalized and combined tests. Their studentized forms are calibrated here under the global null $\beta=0$, as in Section~\ref{subsec_applied_directional}. The fixed-alternative results concern $\langle P\beta,{\notationrev{\varphi}}\rangle\neq0$; they do not establish calibration over the partial null $\langle P\beta,{\notationrev{\varphi}}\rangle=0$.

\subsubsection{Global-null calibration and fixed alternatives}\label{app_projected_directional_proof}
We first prove Corollary~\ref{cor_projected_directional}. We then establish null calibration for the penalized and combined statistics and fixed-alternative consistency for the latter when $\varpi<1$.
\begin{proof}[Proof of Corollary~\ref{cor_projected_directional}]
Let $v_{{\notationrev{\varphi}},P}:=\langle P\Lambda_\varepsilon P{\notationrev{\varphi}},{\notationrev{\varphi}}\rangle>0$, by Assumption~\ref{ass_identification} and $P{\notationrev{\varphi}}\neq0$. Under $\beta=0$, the score limit in the proof of Theorem~\ref{thm_unif_gammaest} gives $\langle G_T^P,{\notationrev{\varphi}}\rangle\to_d N(0,v_{{\notationrev{\varphi}},P})$. Lemmas~\ref{lem_psi_rate} and~\ref{lem_OLS_covariance_consistency} imply
\begin{equation*}
\langle\widehat P\widehat\Lambda_\varepsilon^{\mathrm{OLS}}\widehat P{\notationrev{\varphi}},{\notationrev{\varphi}}\rangle\to_p v_{{\notationrev{\varphi}},P}>0.
\end{equation*}
Thus the denominator is positive with probability tending to one, and Slutsky's theorem yields $\mathcal T_{{\notationrev{\varphi}},P}\to_d\chi_1^2$.\par
Under a fixed alternative, the score decomposition used in the proof of Proposition~\ref{prop_shrinkage_consistency} gives
\begin{equation*}
\langle G_T^P,{\notationrev{\varphi}}\rangle=\frac{N_T}{\sqrt{Q_T}}\langle\widehat P\beta,{\notationrev{\varphi}}\rangle+O_p(1).
\end{equation*}
Lemma~\ref{lem_centered_ratio} gives $N_T/\sqrt{Q_T}\to_p\infty$. Both projection and residual-covariance consistency also hold under fixed alternatives, so $\langle\widehat P\beta,{\notationrev{\varphi}}\rangle\to_p\langle P\beta,{\notationrev{\varphi}}\rangle$ and the denominator still converges to $v_{{\notationrev{\varphi}},P}$. Hence, whenever $\langle P\beta,{\notationrev{\varphi}}\rangle\neq0$,
\begin{equation*}
\frac{Q_T}{N_T^2}\mathcal T_{{\notationrev{\varphi}},P}\to_p\frac{\langle P\beta,{\notationrev{\varphi}}\rangle^2}{v_{{\notationrev{\varphi}},P}}>0,
\end{equation*}
which proves divergence. The stated rejection probabilities follow from these limits and continuity of the $\chi_1^2$ distribution.
\end{proof}
For the penalized and combined statistics, put ${\notationrev{\varphi}}_P:=P{\notationrev{\varphi}}/\Vert P{\notationrev{\varphi}}\Vert$. Then $\widehat{\notationrev{\varphi}}_P\to_p{\notationrev{\varphi}}_P$ and $\lambda_{{\notationrev{\varphi}}_P}>0$. Since $\widehat P\widehat{\notationrev{\varphi}}_P=\widehat{\notationrev{\varphi}}_P$, we have $\langle G_T,\widehat{\notationrev{\varphi}}_P\rangle=\langle G_T^P,\widehat{\notationrev{\varphi}}_P\rangle$ and $\widetilde\eta^{-1}\widetilde c_{\widehat{\notationrev{\varphi}}_P}=\langle\widehat\Sigma_P\widehat{\notationrev{\varphi}}_P,\widehat{\notationrev{\varphi}}_P\rangle$. The score and covariance limits in the proof of Theorem~\ref{thm_unif_gammaest}, together with Lemma~\ref{lem_OLS_covariance_consistency}, therefore give, under $\beta=0$,
\begin{equation*}
\langle G_T,\widehat{\notationrev{\varphi}}_P\rangle\to_d N(0,\lambda_{{\notationrev{\varphi}}_P}),\qquad \widetilde\eta^{-1}\widetilde c_{\widehat{\notationrev{\varphi}}_P}\to_p\lambda_{{\notationrev{\varphi}}_P},\qquad \widehat\lambda_{\widehat{\notationrev{\varphi}}_P}\to_p\lambda_{{\notationrev{\varphi}}_P}.
\end{equation*}
Applying the scalar quadratic forms to these limits gives a $\chi_1^2$ limit for $\widetilde{\ST}_{\widehat{\notationrev{\varphi}}_P,k}(\varpi)/w_{k,\alpha,\varpi}(\widehat\lambda_{\widehat{\notationrev{\varphi}}_P})$, including the penalized case $\varpi=1$. Continuity and positivity of these weight functions at $\lambda_{{\notationrev{\varphi}}_P}>0$ justify studentization for fixed $\alpha>0$, $k\in\{\TikhIdx,\RidgeIdx\}$, and $\varpi\in[0,1]$.\par
For fixed $\varpi<1$, nonnegativity of the penalized component gives
\begin{equation*}
\frac{\widetilde{\ST}_{\widehat{\notationrev{\varphi}}_P,k}(\varpi)}{w_{k,\alpha,\varpi}(\widehat\lambda_{\widehat{\notationrev{\varphi}}_P})}
\geq\frac{(1-\varpi)\widehat\lambda_{\widehat{\notationrev{\varphi}}_P}}{w_{k,\alpha,\varpi}(\widehat\lambda_{\widehat{\notationrev{\varphi}}_P})}\mathcal T_{{\notationrev{\varphi}},P}.
\end{equation*}
Under fixed alternatives, the factor multiplying $\mathcal T_{{\notationrev{\varphi}},P}$ converges to $(1-\varpi)\lambda_{{\notationrev{\varphi}}_P}/w_{k,\alpha,\varpi}(\lambda_{{\notationrev{\varphi}}_P})>0$. The preceding proof therefore also establishes consistency of the studentized combined tests whenever $\langle P\beta,{\notationrev{\varphi}}\rangle\neq0$.\par
Under the partial null $\langle P\beta,{\notationrev{\varphi}}\rangle=0$, the slope contribution is $(N_T/\sqrt{Q_T})\langle(\widehat P-P)\beta,{\notationrev{\varphi}}\rangle$. Even under~\ref{ass_stationary}, $N_T/\sqrt{Q_T}$ has order $\sqrt T$, so the root-$T$ projection rate gives only an $O_p(1)$ bound for this contribution. The restriction $P\beta=\beta$ equates the original and projected population contrasts but does not generally eliminate this estimation term. It vanishes identically under $\beta=0$. Calibration here is therefore established under the global null; size control over the entire projected partial null is not asserted.\par

\subsection{Fixed-direction inference}\label{app_fixed_directional}\label{app_directional_proof}
The following result concerns $H_0^{\notationrev{\varphi}}:\langle\beta,{\notationrev{\varphi}}\rangle=0$ without restricting the other components of $\beta$. It uses the fixed direction directly in regimes~\ref{ass_stationary} and~\ref{assumloc_mild}, or across all five regimes when $\langle\psi_\varepsilon,{\notationrev{\varphi}}\rangle=0$.
\begin{corollary}[Centered fixed-direction inference]\label{cor_linear_predictability}
{Suppose Assumptions \ref{assumloc}, \ref{ass_mds}, and \ref{ass_identification} hold.} Let ${\notationrev{\varphi}}\in\mathcal H$ be fixed with $\Vert{\notationrev{\varphi}}\Vert=1$. Assume either that the predictor satisfies~\ref{ass_stationary} or~\ref{assumloc_mild}, or that $\langle\psi_\varepsilon,{\notationrev{\varphi}}\rangle=0$. {Under \ref{ass_stationary}, suppose also that $\mathbb E[\langle\Lambda_{\varepsilon,t}{\notationrev{\varphi}},{\notationrev{\varphi}}\rangle\mid x_{t-1}']=\lambda_{\notationrev{\varphi}}$ almost surely.}  Under $H_0^{\notationrev{\varphi}}$, suppose also that $\langle\widetilde\gamma-\gamma,{\notationrev{\varphi}}\rangle=o_p(1)$. Then, for fixed $\alpha>0$ and $\varpi\in[0,1]$,
\begin{equation}
    \frac{\widetilde{\ST}_{{\notationrev{\varphi}},k}(\varpi)}{w_{k,\alpha,\varpi}(\widehat\lambda_{\notationrev{\varphi}})}\to_d\chi_1^2,\quad k\in\{\TikhIdx,\RidgeIdx\}.
    \label{eq_linear_unknown_limits}
\end{equation}
For any fixed $a_0\in(0,1)$, the feasible critical value for each choice of $k$ and $\varpi$ is $\chi^2_{1,1-a_0}$, \notationrev{the $(1-a_0)$-quantile of $\chi_1^2$}. These statistics use the fixed direction without estimating a projection. If $\psi_\varepsilon=0$ is maintained, the orthogonality condition is automatic and the conclusions hold in all five regimes.
\end{corollary}
\begin{proof}[Proof of Corollary~\ref{cor_linear_predictability}]
{We put $e_{t,{\notationrev{\varphi}}}=\langle\varepsilon_t,{\notationrev{\varphi}}\rangle$ and $r_T=\widetilde\eta^{-1}\widetilde c_{\notationrev{\varphi}}$. Under $H_0^{\notationrev{\varphi}}$, the directional slope vanishes even if $\beta\neq0$, and centering removes the intercept, so $\langle G_T,{\notationrev{\varphi}}\rangle=Q_T^{-1/2}\sum_t h_t^c e_{t,{\notationrev{\varphi}}}$. If $\langle\psi_\varepsilon,{\notationrev{\varphi}}\rangle=0$, then $P{\notationrev{\varphi}}={\notationrev{\varphi}}$ and $e_{t,{\notationrev{\varphi}}}=\langle P\zeta_t,{\notationrev{\varphi}}\rangle$. Applying Lemma \ref{newlemmaSY} in this fixed direction gives
\begin{equation*}
\langle G_T,{\notationrev{\varphi}}\rangle\to_d N(0,\lambda_{\notationrev{\varphi}}),\qquad \frac{1}{Q_T}\sum_{t=1}^T(h_t^c)^2e_{t,{\notationrev{\varphi}}}^2\to_p\lambda_{\notationrev{\varphi}},
\end{equation*}
where $\lambda_{\notationrev{\varphi}}=\langle\Lambda_\varepsilon{\notationrev{\varphi}},{\notationrev{\varphi}}\rangle=\langle\Sigma_P{\notationrev{\varphi}},{\notationrev{\varphi}}\rangle$.}

It remains to consider \ref{ass_stationary} and \ref{assumloc_mild} when $\langle\psi_\varepsilon,{\notationrev{\varphi}}\rangle\neq0$. {The weight limits established in the proof of Lemma \ref{newlemmaSY} give $\bar\omega_T\to_p m_\omega$ and $Q_T/T\to_p q_\omega>0$, where
\begin{equation*}
(m_\omega,q_\omega)=\begin{cases}
\bigl(\mathbb E\omega(x_0'),\operatorname{Var}\{\omega(x_0')\}\bigr),&\text{under \ref{ass_stationary}},\\
(0,1),&\text{under \ref{assumloc_mild}}.
\end{cases}
\end{equation*}

\noindent Under} either \ref{ass_stationary} or \ref{assumloc_mild}, write
\begin{equation*}
\langle G_T,{\notationrev{\varphi}}\rangle=(Q_T/T)^{-1/2}\left\{\frac1{\sqrt T}\sum_t[\omega(x_{t-1})-m_\omega]e_{t,{\notationrev{\varphi}}}-(\bar\omega_T-m_\omega)\frac1{\sqrt T}\sum_t e_{t,{\notationrev{\varphi}}}\right\}.
\end{equation*}
The martingale difference property gives $\mathbb E[(T^{-1/2}\sum_t e_{t,{\notationrev{\varphi}}})^2]=\lambda_{\notationrev{\varphi}}$, so the last term in braces is $o_p(1)$. { The first term is a martingale sum. Under \ref{ass_stationary}, the stationary approximation, joint ergodicity, and the additional directional covariance condition give
\begin{equation*}
\frac1T\sum_{t\leq\lfloor Tr\rfloor}\{\omega(x_{t-1})-m_\omega\}^2\langle\Lambda_{\varepsilon,t}{\notationrev{\varphi}},{\notationrev{\varphi}}\rangle\to_p r q_\omega\lambda_{\notationrev{\varphi}},\qquad r\in[0,1].
\end{equation*}
Under \ref{assumloc_mild}, $m_\omega=0$, and the same conclusion follows from \eqref{v16}, the bounded conditional covariance, and saturation of $\omega^2$. The bounded weights give the maximal-jump bounds used in the proof of Lemma \ref{app_lem_clt_mds} in Section~\ref{app_proof_known} below. Thus \citet[Theorem 2.1(ii)]{Whitt2007} gives a $N(0,q_\omega\lambda_{\notationrev{\varphi}})$ limit for the first term in braces. Since $Q_T/T\to_p q_\omega>0$, we obtain $\langle G_T,{\notationrev{\varphi}}\rangle\to_d N(0,\lambda_{\notationrev{\varphi}})$.

We put $v_{t,{\notationrev{\varphi}}}:=\langle\Lambda_{\varepsilon,t}{\notationrev{\varphi}},{\notationrev{\varphi}}\rangle$ and $p:=\min\{1+\delta/2,2\}>1$. The differences $e_{t,{\notationrev{\varphi}}}^2-v_{t,{\notationrev{\varphi}}}$ are martingale differences whose conditional $p$th moments are uniformly bounded by Assumption \ref{ass_mds}\ref{ass_mds_c}. For $j=0,1,2$, predictability and boundedness of $\omega(x_{t-1})$ and Theorem 3.1 of \citet{Pinelis2022} give
\begin{equation*}
\mathbb E\left|\frac1T\sum_t\omega(x_{t-1})^j(e_{t,{\notationrev{\varphi}}}^2-v_{t,{\notationrev{\varphi}}})\right|^p\leq CT^{1-p}\to0.
\end{equation*}
Expanding $(h_t^c)^2=\omega(x_{t-1})^2-2\bar\omega_T\omega(x_{t-1})+\bar\omega_T^2$ and using $T/Q_T=O_p(1)$ therefore gives $Q_T^{-1}\sum_t(h_t^c)^2(e_{t,{\notationrev{\varphi}}}^2-v_{t,{\notationrev{\varphi}}})=o_p(1)$. The conditional variance limit just established and $\bar\omega_T\to_p m_\omega$ imply $Q_T^{-1}\sum_t(h_t^c)^2v_{t,{\notationrev{\varphi}}}\to_p\lambda_{\notationrev{\varphi}}$, since $v_{t,{\notationrev{\varphi}}}$ is uniformly bounded. Now, combining the two limits yields $Q_T^{-1}\sum_t(h_t^c)^2e_{t,{\notationrev{\varphi}}}^2\to_p\lambda_{\notationrev{\varphi}}$.} 

In all cases, let $d_{T,{\notationrev{\varphi}}}:=\langle\gamma-\widetilde\gamma,{\notationrev{\varphi}}\rangle=o_p(1)$. Under $H_0^{\notationrev{\varphi}}$, $r_T=Q_T^{-1}\sum_t(h_t^c)^2(e_{t,{\notationrev{\varphi}}}+d_{T,{\notationrev{\varphi}}})^2$. Since $Q_T^{-1}\sum_t(h_t^c)^2=1$, Cauchy--Schwarz gives
\begin{equation*}
\left|r_T-\frac1{Q_T}\sum_t(h_t^c)^2e_{t,{\notationrev{\varphi}}}^2\right|
\leq2|d_{T,{\notationrev{\varphi}}}|\left\{\frac1{Q_T}\sum_t(h_t^c)^2e_{t,{\notationrev{\varphi}}}^2\right\}^{1/2}+d_{T,{\notationrev{\varphi}}}^2=o_p(1).
\end{equation*}
Consequently, $r_T\to_p\lambda_{\notationrev{\varphi}}$. Lemma~\ref{lem_OLS_covariance_consistency} gives $\widehat\lambda_{\notationrev{\varphi}}\to_p\lambda_{\notationrev{\varphi}}>0$, so $\widetilde{\ST}_{\notationrev{\varphi}}(0)/\widehat\lambda_{\notationrev{\varphi}}\to_d\chi_1^2$. The scalar quadratic forms in \eqref{eq_linear_PLR_unknown} and \eqref{eq_linear_stein_unknown} then yield
\begin{equation*}
\widetilde{\ST}_{{\notationrev{\varphi}},k}(1)\to_d w_{k,\alpha,1}(\lambda_{\notationrev{\varphi}})\varkappa^2,\qquad
\widetilde{\ST}_{{\notationrev{\varphi}},k}(\varpi)\to_d w_{k,\alpha,\varpi}(\lambda_{\notationrev{\varphi}})\varkappa^2,
\end{equation*}
where $\varkappa\sim N(0,1)$. The limits share $\varkappa^2$ because the statistics use the same squared score. Continuity and positivity of the weights give the studentized limits, including $\varpi=1$. The direction remains fixed throughout, so no direction-estimation error enters the score.
\end{proof}
Under the same persistence or orthogonality condition, a fixed alternative with $\langle\beta,{\notationrev{\varphi}}\rangle\neq0$ gives $\langle G_T,{\notationrev{\varphi}}\rangle=(N_T/\sqrt{Q_T})\langle\beta,{\notationrev{\varphi}}\rangle+O_p(1)$, whose absolute value diverges by Lemma~\ref{lem_centered_ratio}. Since $\widehat\lambda_{\notationrev{\varphi}}\to_p\lambda_{\notationrev{\varphi}}>0$ and $\widetilde{\ST}_{{\notationrev{\varphi}},k}(\varpi)\geq(1-\varpi)\langle G_T,{\notationrev{\varphi}}\rangle^2$, the norm test and the studentized combined tests are consistent for fixed $\varpi<1$. At $\varpi=1$, fixed-alternative consistency requires a separate argument.\par

\subsection{Relation to the global statistics}\label{app_global_directional}\label{app_joint_and_global}\label{rem_sup_representation}
Since $G_T^P\in\ran\widehat P$, the norm identity gives
\begin{equation*}
\widetilde{\ST}(0)=\Vert G_T^P\Vert^2=\sup_{\substack{\Vert{\notationrev{\varphi}}\Vert=1\\{\notationrev{\varphi}}\in\ran\widehat P}}\langle G_T^P,{\notationrev{\varphi}}\rangle^2.
\end{equation*}
Thus $\widetilde{\ST}(0)$ is the largest squared unstudentized score over unit directions in $\ran\widehat P$. The statistic $\mathcal T_{{\notationrev{\varphi}},P}$ uses a prespecified direction and divides its squared score by an estimated directional variance. Applying the same norm identity to $R_{k,\alpha,\varpi}(\widehat\Sigma_P)^{1/2}G_T^P$ gives
\begin{equation*}
\widetilde{\ST}_k(\varpi)=\sup_{\Vert{\notationrev{\varphi}}\Vert=1}\langle R_{k,\alpha,\varpi}(\widehat\Sigma_P)^{1/2}G_T^P,{\notationrev{\varphi}}\rangle^2.
\end{equation*}
The scalar statistics in \eqref{eq_linear_PLR_unknown} regularize $\widetilde\eta^{-1}\widetilde c_{\notationrev{\varphi}}$, so their values need not equal the contributions at the same direction in the representations above. For ridge weighting, however, there is an exact variational relation:
\begin{equation*}
\widetilde{\ST}_{\RidgeIdx}(1)=\sup_{\substack{\Vert{\notationrev{\varphi}}\Vert=1\\{\notationrev{\varphi}}\in\ran\widehat P}}\frac{\langle G_T^P,{\notationrev{\varphi}}\rangle^2}{\langle\widehat\Sigma_P{\notationrev{\varphi}},{\notationrev{\varphi}}\rangle+\alpha}=\sup_{\substack{\Vert{\notationrev{\varphi}}\Vert=1\\{\notationrev{\varphi}}\in\ran\widehat P}}\widetilde{\ST}_{{\notationrev{\varphi}},\RidgeIdx}(1).
\end{equation*}
This follows from the Cauchy--Schwarz inequality, with equality for a direction proportional to $(\widehat\Sigma_P+\alpha\mathcal I)^{-1}G_T^P$ when $G_T^P\neq0$. These suprema allow the direction to depend on the sample and therefore use the null laws of the global statistics.\par

\section{Special case: known intercept}\label{app_known_benchmark}
When $\gamma$ is known, subtracting it allows the use of uncentered weights $\omega(x_{t-1})$. These weights are $\mathfrak F_{t-1}$-measurable, so the null moments $\omega(x_{t-1})\varepsilon_t$ are martingale differences under Assumption~\ref{ass_mds}. {Projection is therefore unnecessary.} We retain the same regularization and stabilization maps and describe the resulting simplifications.\par

\subsection{Simplified score and test statistics}\label{app_known_statistics}

\subsubsection{Score and covariance normalization}\label{app_known_score_normalization}
Define the uncentered moment
\begin{equation}
\xi_t:=(y_t-\gamma)\omega(x_{t-1}). \label{eq:xi:beta}
\end{equation}
Let $\widehat\mu_\xi:=T^{-1}\sum_t\xi_t$, $\widehat{\mathcal C}_\xi:=T^{-1}\sum_t\xi_t\otimes\xi_t$, and $\widehat\eta_2:=T^{-1}\sum_t\omega^2(x_{t-1})$. The normalized score and second moment are
\begin{equation}
G_T^\xi:=\sqrt{T/\widehat\eta_2}\,\widehat\mu_\xi,\qquad \widehat\Sigma_\xi:=\widehat\eta_2^{-1}\widehat{\mathcal C}_\xi. \label{eq_known_score}
\end{equation}

\subsubsection{Regularization and stabilization}\label{subsec_PLR}\label{subsec_FM}\label{subsec_shrinkage_PLR}
Use the maps in Section~\ref{subsec_applied_tests} with $(G_T^\xi,\widehat\Sigma_\xi)$ replacing $(G_T^P,\widehat\Sigma_P)$. For fixed $\alpha>0$ and $k\in\{\TikhIdx,\RidgeIdx\}$, define the two endpoints by
\begin{equation}
\widehat{\ST}(0):=\Vert G_T^\xi\Vert^2,\qquad
\widehat{\ST}_k(1):=\langle A_{k,\alpha}(\widehat\Sigma_\xi)G_T^\xi,G_T^\xi\rangle.
\end{equation}
For $0<\varpi<1$, set
\begin{align}
\widehat{\ST}_k(\varpi)&:=\varpi\widehat{\ST}_k(1)+(1-\varpi)\widehat{\ST}(0) \label{eq_Sk_def} \\ &=\langle R_{k,\alpha,\varpi}(\widehat\Sigma_\xi)G_T^\xi,G_T^\xi\rangle.   \label{eq_Sk_operator_form}
\end{align}
The operator representation also holds at both endpoints, with $\widehat{\ST}_k(0)=\widehat{\ST}(0)$.\par

\subsection{Null distribution}\label{subsec_asym_known}
We reuse the quadratic-form argument from Theorem~\ref{thm_unif_gammaest} after establishing the following score and covariance limits.

\subsubsection{Predictable weights and covariance limits}\label{app_proof_known}
{For the unprojected null limits, we additionally impose under \ref{ass_stationary}
\begin{equation}
\mathbb E[\Lambda_{\varepsilon,t}\mid x_{t-1}']=\Lambda_\varepsilon\quad\text{almost surely}.
\label{k1}
\end{equation}}Write $\eta_2:=\mathbb E[\omega(x_0')^2]>0$ under~\ref{ass_stationary}, where $x_t'$ is the stationary predictor version, and $\eta_2:=1$ under~\ref{assumloc_mild}, \ref{assumloc_nearunit}, \ref{assumloc_unit}, and~\ref{assumloc_milde}. Under~\ref{ass_stationary}, the stationary approximation and ergodic argument in Lemma~\ref{lem_weight_dispersion} give $\widehat\eta_2\to_p\eta_2$. In the other four regimes, the martingale FCLT applied to the autoregressive innovation sums gives $|x_{\lfloor Tr\rfloor}|\to_p\infty$ for each fixed $r\in(0,1]$. Since $1-\omega(x)^2=(1+x^2)^{-1}$, bounded convergence yields
\begin{equation*}
E[1-\widehat\eta_2]=\int_0^1 E\left[\frac{1}{1+x_{\lfloor Tr\rfloor}^2}\right]dr\to0.
\end{equation*}
Thus $\widehat\eta_2\to_p1$ by Markov's inequality.
\begin{lemma}[Weighted martingale central limit theorem]\label{app_lem_clt_mds}
{Under Assumptions \ref{assumloc} and \ref{ass_mds}, and condition \eqref{k1} under \ref{ass_stationary},}
\begin{equation*}
{\frac{1}{\sqrt{T}}\sum_{t=1}^{T}\omega(x_{t-1})\varepsilon_t\to_d\eta_2^{1/2}\mathcal Z_\varepsilon,}
\end{equation*}
where $\mathcal Z_\varepsilon$ is a centered Gaussian element of $\mathcal H$ with covariance $\Lambda_\varepsilon$.
\end{lemma}
\begin{proof}
{Since $\omega(x_{t-1})$ is $\mathfrak F_{t-1}$-measurable, $X_{T,t}:=T^{-1/2}\omega(x_{t-1})\varepsilon_t$ forms a martingale difference array. Under \ref{ass_stationary}, the stationary approximation and the operator ergodic argument used for \eqref{v16} give
$T^{-1}\sum_{t=1}^{T}\omega(x_{t-1})^2\Lambda_{\varepsilon,t}\to_p\mathbb E[\omega(x_0')^2\Lambda_{\varepsilon,1}]=\eta_2\Lambda_\varepsilon,$ where the equality follows from \eqref{k1}. In the other regimes, the conditional trace bound and $\widehat\eta_2\to_p1$ give $\|T^{-1}\sum_t\{\omega(x_{t-1})^2-1\}\Lambda_{\varepsilon,t}\|_{\HS}\leq C(1-\widehat\eta_2)\to_p0.$
Combining this bound with \eqref{v16} gives, in all five regimes,
\begin{equation}
\sum_{t=1}^{T}\mathbb E[X_{T,t}\otimes X_{T,t}\mid\mathfrak F_{t-1}]=\frac1T\sum_t\omega(x_{t-1})^2\Lambda_{\varepsilon,t}\to_p\eta_2\Lambda_\varepsilon.\label{eq_clt_condcov}
\end{equation}
The convergence holds in Hilbert-Schmidt norm. The same argument over the first $\lfloor Tr\rfloor$ observations gives $r\eta_2\Lambda_\varepsilon$ for every fixed $r\in[0,1]$.

The conditional $(2+\delta)$-moment bound and $|\omega|\leq1$ give, for every $\epsilon>0$,
\begin{equation}
\sum_t \mathbb{E}[\Vert X_{T,t}\Vert^2 1\{\Vert X_{T,t}\Vert>\epsilon\}\mid\mathfrak F_{t-1}]\leq C\epsilon^{-\delta}T^{-\delta/2}\to0. \label{eq_clt_lindeberg}
\end{equation}
The moment bound also gives $\mathbb E\max_{t\leq T}\|X_{T,t}\|^2\leq CT^{-\delta/(2+\delta)}$, and jumps of the conditional covariance sums are bounded by $C/T$. Thus \citet[Theorem 2.1(ii)]{Whitt2007} gives convergence of every finite-dimensional projection. For an orthogonal projection $\Pi_m$ onto the first $m$ elements of an orthonormal basis, martingale orthogonality gives
\begin{equation*}
\mathbb E\left\|\frac1{\sqrt T}\sum_t\omega(x_{t-1})(\mathcal I-\Pi_m)\varepsilon_t\right\|^2\leq\operatorname{tr}\{(\mathcal I-\Pi_m)\Lambda_\varepsilon(\mathcal I-\Pi_m)\}\to0.
\end{equation*}
This bound is uniform in $T$ and proves Hilbert-space tightness, completing the argument.}
\end{proof}
\begin{lemma}[Sample covariance-operator consistency]\label{app_lem_covariance_consistency}
{Under $H_0$, Assumptions \ref{assumloc} and \ref{ass_mds}, and condition \eqref{k1} under \ref{ass_stationary},}
\begin{equation*}
\Vert\widehat{\mathcal C}_\xi-\widehat\eta_2\Lambda_\varepsilon\Vert_{\HS}\to_p0,\qquad \Vert\widehat\Sigma_\xi-\Lambda_\varepsilon\Vert_{\op}\to_p0.
\end{equation*}
\end{lemma}
\begin{proof}
{Under $H_0$, $\xi_t=\omega(x_{t-1})\varepsilon_t$, so
\begin{align*}
\widehat{\mathcal C}_\xi-\widehat\eta_2\Lambda_\varepsilon
&=\frac1T\sum_t\omega(x_{t-1})^2\{\varepsilon_t\otimes\varepsilon_t-\Lambda_{\varepsilon,t}\}\\
&\quad+\frac1T\sum_t\omega(x_{t-1})^2\{\Lambda_{\varepsilon,t}-\Lambda_\varepsilon\}.
\end{align*}
For $p:=\min\{1+\delta/2,2\}>1$, the summands in the first term are Hilbert-Schmidt-valued martingale differences with uniformly bounded conditional $p$th moments. Theorem 3.1 of \citet{Pinelis2022} therefore gives
\begin{equation*}
\mathbb E\left\|\frac1T\sum_t\omega(x_{t-1})^2\{\varepsilon_t\otimes\varepsilon_t-\Lambda_{\varepsilon,t}\}\right\|_{\HS}^p\leq CT^{1-p}\to0.
\end{equation*}
The second term converges to zero in Hilbert-Schmidt norm by \eqref{eq_clt_condcov} and $\widehat\eta_2\to_p\eta_2$. Dividing by $\widehat\eta_2\to_p\eta_2>0$ proves the normalized covariance limit, since operator norm is bounded by Hilbert-Schmidt norm.}
\end{proof}

\subsubsection{Null law of the test statistics}\label{app_known_null_law}
\begin{theorem}[Null distributions with known intercept]
\label{thm_unif_test}
{Suppose Assumptions \ref{assumloc}, \ref{ass_mds}, and \ref{ass_identification} hold, together with \eqref{k1} under \ref{ass_stationary}.} For fixed $\alpha>0$ and $\varpi\in[0,1]$, under $H_0$,
\begin{equation}
\widehat{\ST}_k(\varpi)\to_d\sum_{j\geq1}w_{k,\alpha,\varpi}(\lambda_j)\varkappa_j^2,\qquad k\in\{\TikhIdx,\RidgeIdx\},
\label{eq_Sk_null_limit_known}
\end{equation}
where $\varkappa_j\sim_{iid}N(0,1)$ and $\lambda_j$ are as in \eqref{eq_eigen_01}.
\end{theorem}
\begin{proof}[Proof of Theorem~\ref{thm_unif_test}]
Lemmas~\ref{app_lem_clt_mds} and~\ref{app_lem_covariance_consistency}, together with $\widehat\eta_2\to_p\eta_2>0$, give $G_T^\xi\to_d\mathcal Z_\varepsilon$ and $\Vert\widehat\Sigma_\xi-\Lambda_\varepsilon\Vert_{\op}\to_p0$. Applying Lemma~\ref{app_lem_Rk_consistency} to \eqref{eq_Sk_operator_form} and using the spectral argument in the proof of Theorem~\ref{thm_unif_gammaest} yields \eqref{eq_Sk_null_limit_known}.
\end{proof}
Consistency below uses $\varpi<1$ to retain a positive norm contribution.\par

\subsection{Residual covariance and feasible critical values}\label{app_known_calibration}

\subsubsection{OLS residuals and covariance consistency}\label{app_known_residuals}
Let $D_T:=T^{-1}\sum_t x_{t-1}^2$. On $\{D_T>0\}$, the unrestricted OLS estimators are
\begin{equation}
\widehat\beta_{\mathrm{OLS}}:=D_T^{-1}T^{-1}\sum_t x_{t-1}(y_t-\gamma),\qquad \widehat\gamma_{\mathrm{OLS}}:=\gamma. \label{eq_OLS_known_def}
\end{equation}
{Set $\widehat\varepsilon_{t,\mathrm{OLS}}:=y_t-\gamma-\widehat\beta_{\mathrm{OLS}}x_{t-1}$ and $\widehat\Lambda_\varepsilon^{\mathrm{OLS}}:=T^{-1}\sum_t\widehat\varepsilon_{t,\mathrm{OLS}}\otimes\widehat\varepsilon_{t,\mathrm{OLS}}$.
\begin{lemma}[Known-intercept residual covariance]\label{lem_OLS_covariance_known}
Under Assumptions \ref{assumloc} and \ref{ass_mds}, the conclusion of \eqref{eq_OLS_covariance_rootT} holds under $H_0$ and every fixed alternative.
\end{lemma}
}
\begin{proof}
{Since $D_T=D_T^c+\bar x_T^2$, Lemma \ref{lem_weight_dispersion} gives $\mathbb P(D_T>0)\to1$. The centered OLS bound in the proof of Lemma \ref{lem_OLS_covariance_consistency}, the identity $T^{-1}\sum_t x_{t-1}\varepsilon_t=T^{-1}\sum_t\widetilde x_{t-1}\varepsilon_t+\bar x_T\bar\varepsilon_T$, and the inequalities $D_T\geq D_T^c$ and $|\bar x_T|\leq\sqrt{D_T}$ give
\begin{equation}
\left\|D_T^{-1/2}\frac1T\sum_t x_{t-1}\varepsilon_t\right\|=O_p(T^{-1/2}).
\label{eq_OLS_score_known}
\end{equation}
}
Using $\overline\Lambda_{\varepsilon,T}$ from the proof of Lemma~\ref{lem_OLS_covariance_consistency}, the OLS normal equation gives
\begin{equation}
\widehat\Lambda_{\varepsilon}^{\mathrm{OLS}}=\overline\Lambda_{\varepsilon,T}-D_T(\widehat\beta_{\mathrm{OLS}}-\beta)\otimes(\widehat\beta_{\mathrm{OLS}}-\beta).
\label{eq_OLS_identity_known}
\end{equation}
The sample-mean correction in \eqref{eq_OLS_identity_unknown} is absent because $\gamma$ is known. By \eqref{eq_OLS_score_known}, the correction term has both Hilbert-Schmidt norm and trace equal to $D_T\|\widehat\beta_{\mathrm{OLS}}-\beta\|^2=O_p(T^{-1})$. {The operator and trace consistency of $\overline\Lambda_{\varepsilon,T}$ established in the proof of Lemma \ref{lem_OLS_covariance_consistency} therefore proves the assertion.}
\end{proof}

\subsubsection{Spectral reference law and critical values}\label{app_known_critical_values}
Let $\widehat\lambda_j$ be the nonincreasing eigenvalues of $\widehat\Lambda_\varepsilon^{\mathrm{OLS}}$ from Section~\ref{app_known_residuals}, appending zeros if necessary. Conditional on the data, define
\begin{equation}
\widehat{\mathcal Q}_{k,T}^{\xi}:=\sum_{j=1}^{J_T}w_{k,\alpha,\varpi}(\widehat\lambda_j)\varkappa_j^2,\qquad \varkappa_j\sim_{iid}N(0,1). \label{eq_known_reference}
\end{equation}
\begin{corollary}[Feasible critical values with known intercept]\label{cor_known_calibration}
{Suppose the conditions of Theorem \ref{thm_unif_test} hold, with $J_T\to\infty$.} For fixed $a_0\in(0,1)$, let $\widehat q_{1-a_0}^{\xi}$ be the conditional $(1-a_0)$-quantile of \eqref{eq_known_reference}. Then, under $H_0$,
\begin{equation}
\mathbb{P}\{\widehat{\ST}_k(\varpi)>\widehat q_{1-a_0}^{\xi}\}\to a_0. \label{eq_size_known}
\end{equation}
Under every fixed alternative, $\widehat q_{1-a_0}^{\xi}=O_p(1)$.
\end{corollary}
\begin{proof}
{Lemma \ref{lem_OLS_covariance_known} and the eigenvalue argument in the proof of Corollary \ref{cor_unif_dist} give $\sum_{j\geq1}|\widehat\lambda_j-\lambda_j|=o_p(1)$ under both the null and fixed alternatives.} The expectation bound and quantile argument in the proof of Corollary~\ref{cor_unif_dist} apply with $\widehat\lambda_j$ and $\lambda_j$, so the conditional reference quantiles converge in probability. This gives boundedness under fixed alternatives; together with Theorem~\ref{thm_unif_test}, it also gives \eqref{eq_size_known}.
\end{proof}

\subsection{Fixed-alternative consistency}\label{sec_consistency1}
For the canonical weight,
\begin{equation}
x\omega(x)=\sqrt{1+x^2}\,\omega(x)^2\geq\omega(x)^2\geq0.\label{eq_g_bounds}
\end{equation}
\begin{proposition}[Fixed-alternative divergence with known intercept]\label{prop_FM_fixed_alt}
Suppose Assumptions~\ref{assumloc} and~\ref{ass_mds} hold and $\gamma$ is known. Under every fixed alternative $\beta\neq0$, $\widehat{\ST}(0)\to_p\infty$ and $\widehat{\ST}_k(\varpi)\to_p\infty$ for fixed $\alpha>0$, $\varpi\in[0,1)$, and $k\in\{\TikhIdx,\RidgeIdx\}$.
\end{proposition}
\begin{proof}
{Since the predictor weights are predictable and bounded, martingale orthogonality gives
$\mathbb E\|\frac1{\sqrt T}\sum_{t=1}^T\omega(x_{t-1})\varepsilon_t\|^2\leq\operatorname{tr}(\Lambda_\varepsilon).$ Together with $\widehat\eta_2\to_p\eta_2>0$, this gives}
\begin{equation*}
G_T^\xi=\beta\frac{\sum_t x_{t-1}\omega(x_{t-1})}{\sqrt{T\widehat\eta_2}}+O_p(1).
\end{equation*}
By \eqref{eq_g_bounds}, $\sum_t x_{t-1}\omega(x_{t-1})\geq\sum_t\omega^2(x_{t-1})=T\widehat\eta_2$, so
\begin{equation*}
\Vert G_T^\xi\Vert\geq\Vert\beta\Vert\sqrt{T\widehat\eta_2}-O_p(1)\to_p\infty.
\end{equation*}
The conclusions follow from $\widehat{\ST}(0)=\Vert G_T^\xi\Vert^2$ and $\widehat{\ST}_k(\varpi)\geq(1-\varpi)\widehat{\ST}(0)$.
\end{proof}
Under the additional conditions of Corollary~\ref{cor_known_calibration}, $\widehat q_{1-a_0}^{\xi}=O_p(1)$, so $P\{\widehat{\ST}_k(\varpi)>\widehat q_{1-a_0}^{\xi}\}\to1$ for every fixed $\beta\neq0$ and $\varpi<1$.\par

\subsection{Directional inference}\label{app_known_directional}\label{app_known_directional_tests}
With $\gamma$ known, uncentered weights permit inference on the original directional coefficients in all five persistence regimes, without requiring orthogonality to $\psi_\varepsilon$.\par
For a fixed unit direction ${\notationrev{\varphi}}$, retain $\lambda_{\notationrev{\varphi}}$ and $\widehat\lambda_{\notationrev{\varphi}}$ from Section~\ref{app_directional_definitions}, using the known-intercept residuals in $\widehat\lambda_{\notationrev{\varphi}}$. Let $\widehat c_{\notationrev{\varphi}}:=\langle\widehat{\mathcal C}_\xi{\notationrev{\varphi}},{\notationrev{\varphi}}\rangle$. Suppressing $k$ at $\varpi=0$, we obtain
\begin{equation}
\widehat{\ST}_{\notationrev{\varphi}}(0):=\langle G_T^\xi,{\notationrev{\varphi}}\rangle^2,\qquad \frac{\widehat{\ST}_{\notationrev{\varphi}}(0)}{\widehat\lambda_{\notationrev{\varphi}}}=\frac{\langle G_T^\xi,{\notationrev{\varphi}}\rangle^2}{\widehat\lambda_{\notationrev{\varphi}}}, \label{eq_linear_predictability_stat}
\end{equation}
\begin{equation}
\widehat{\ST}_{{\notationrev{\varphi}},\TikhIdx}(1):=\frac{T\widehat c_{\notationrev{\varphi}}\langle\widehat\mu_\xi,{\notationrev{\varphi}}\rangle^2}{\widehat c_{\notationrev{\varphi}}^2+\widehat\eta_2^2\alpha},\qquad
\widehat{\ST}_{{\notationrev{\varphi}},\RidgeIdx}(1):=\frac{T\langle\widehat\mu_\xi,{\notationrev{\varphi}}\rangle^2}{\widehat c_{\notationrev{\varphi}}+\widehat\eta_2\alpha}, \label{eq_linear_PLR_known}
\end{equation}
\begin{equation}
\widehat{\ST}_{{\notationrev{\varphi}},k}(\varpi):=\varpi\widehat{\ST}_{{\notationrev{\varphi}},k}(1)+(1-\varpi)\widehat{\ST}_{\notationrev{\varphi}}(0),\quad 0<\varpi<1. \label{eq_linear_stein_known}
\end{equation}
As in Section~\ref{app_directional_definitions}, the studentizing divisor is $w_{k,\alpha,\varpi}(\widehat\lambda_{\notationrev{\varphi}})$, which reduces to $\widehat\lambda_{\notationrev{\varphi}}$ at $\varpi=0$.
\begin{corollary}[Known-intercept fixed-direction inference]\label{cor_linear_predictability_known}
{Suppose the assumptions of Theorem \ref{thm_unif_test} continue to hold.} For a fixed unit direction ${\notationrev{\varphi}}$, under $H_0^{\notationrev{\varphi}}:\langle\beta,{\notationrev{\varphi}}\rangle=0$, and for fixed $\alpha>0$ and $\varpi\in[0,1]$,
\begin{equation}
\frac{\widehat{\ST}_{{\notationrev{\varphi}},k}(\varpi)}{w_{k,\alpha,\varpi}(\widehat\lambda_{\notationrev{\varphi}})}\to_d\chi_1^2,\quad k\in\{\TikhIdx,\RidgeIdx\}.
\label{eq_linear_known_limits}
\end{equation}
Each studentized statistic uses the critical value $\chi^2_{1,1-a_0}$.
\end{corollary}
\begin{proof}
Under $H_0^{\notationrev{\varphi}}$, $\langle y_t-\gamma,{\notationrev{\varphi}}\rangle=\langle\varepsilon_t,{\notationrev{\varphi}}\rangle$, even if $\beta\neq0$. Lemma~\ref{app_lem_clt_mds} and the scalar covariance argument in the proof of Lemma~\ref{app_lem_covariance_consistency} therefore give
\begin{equation*}
\langle G_T^\xi,{\notationrev{\varphi}}\rangle\to_d N(0,\lambda_{\notationrev{\varphi}}),\qquad
\widehat\eta_2^{-1}\widehat c_{\notationrev{\varphi}}\to_p\lambda_{\notationrev{\varphi}}.
\end{equation*}
Also, $\widehat\lambda_{\notationrev{\varphi}}\to_p\lambda_{\notationrev{\varphi}}>0$ by Lemma~\ref{lem_OLS_covariance_known}. The scalar quadratic-form and studentization calculation in the proof of Corollary~\ref{cor_linear_predictability} now gives \eqref{eq_linear_known_limits}, including $\varpi=1$.
\end{proof}

The supremum representations in Section~\ref{app_global_directional}, including the ridge variational identity, apply with $(G_T^\xi,\widehat\Sigma_\xi,\mathcal H)$ replacing $(G_T^P,\widehat\Sigma_P,\ran\widehat P)$.\par

\bibliography{Fivx}

@book{kress1999linear,
  author    = {Kress, Rainer},
  title     = {Linear Integral Equations},
  series    = {Applied Mathematical Sciences},
  volume    = {82},
  edition   = {2nd},
  publisher = {Springer-Verlag},
  address   = {New York, NY},
  year      = {1999},
  isbn      = {978-0-387-98400-1}
}

@article{JK2020,
Author = {Jarociński, Marek and Karadi, Peter},
Title = {Deconstructing Monetary Policy Surprises—The Role of Information Shocks},
Journal = {American Economic Journal: Macroeconomics},
Volume = {12},
Number = {2},
Year = {2020},
Month = {April},
Pages = {1–43},
DOI = {10.1257/mac.20180090},
}

@article{Whitt2007,
  author = {Whitt, Ward},
  title = {Proofs of the Martingale {FCLT}},
  journal = {Probability Surveys},
  year = {2007},
  volume = {4},
  pages = {268--302},
  doi = {10.1214/07-PS122}
}

@article{AmihudHurvich2004,
  author  = {Amihud, Yakov and Hurvich, Clifford M.},
  title   = {Predictive Regressions: A Reduced-Bias Estimation Method},
  journal = {Journal of Financial and Quantitative Analysis},
  volume  = {39}, number = {4}, pages = {813--841}, year = {2004}
}

@book{Durrett2019,
  author    = {Durrett, Rick},
  title     = {Probability: Theory and Examples},
  edition   = {5},
  publisher = {Cambridge University Press},
  year      = {2019}
}

@ARTICLE{Stambaugh1999,
  AUTHOR 	= {Stambaugh, Robert F.},
  TITLE 	= {Predictive Regression},
  JOURNAL 	= {Journal of Financial Economics},
  YEAR 	= {1999},
  volume	= {54},
  number={3},
  pages 	= {375-421},
  }

@article{GoyalWelchZafirov2024,
    author = {Goyal, Amit and Welch, Ivo and Zafirov, Athanasse},
    title = {A Comprehensive 2022 Look at the Empirical Performance of Equity Premium Prediction},
    journal = {The Review of Financial Studies},
    volume = {37},
    number = {11},
    pages = {3490-3557},
    year = {2024},
    month = {11},
    issn = {0893-9454},  
    eprint = {https://academic.oup.com/rfs/article-pdf/37/11/3490/59762851/hhae044.pdf},
}

@article{Babii02102022,
author = {Babii, Andrii},
title = {High-Dimensional Mixed-Frequency IV Regression},
journal = {Journal of Business \& Economic Statistics},
volume = {40},
number = {4},
pages = {1470--1483},
year = {2022},
publisher = {Taylor \& Francis}

}

@article{BenatiaCarrascoFlorens2017,
  author  = {Benatia, David and Carrasco, Marine and Florens, Jean-Pierre},
  title   = {Functional Linear Regression with Functional Response},
  journal = {Journal of Econometrics},
  year    = {2017},
  volume  = {201},
  number  = {2},
  pages   = {269--291},
  doi     = {10.1016/j.jeconom.2017.08.008}
}

@article{YangLongPengCai2020,
  author  = {Yang, Bingduo and Long, Wei and Peng, Liang and Cai, Zongwu},
  title   = {Testing the Predictability of {U.S.} Housing Price Index Returns Based on an {IVX-AR} Model},
  journal = {Journal of the American Statistical Association},
  year    = {2020},
  volume  = {115},
  number  = {532},
  pages   = {1598--1619},
  doi     = {10.1080/01621459.2019.1686392}
}

@article{CochranePiazzesi2005,
  author  = {Cochrane, John H. and Piazzesi, Monika},
  title   = {Bond Risk Premia},
  journal = {American Economic Review},
  year    = {2005},
  volume  = {95},
  number  = {1},
  pages   = {138--160},
  doi     = {10.1257/0002828053828581}
}

@article{Cocoma2026,
  title = "Disagreement and Scheduled Announcements: Explaining the Pre-Announcement Drift",
  journal = "Journal of Financial and Quantitative Analysis",
  volume = "61",
  number = "4",
  pages = "1723-1764",
  year = "2026",
  issn = "0022-1090",
  doi = "10.1017/S0022109025102160", 
  author = "Cocoma, Paula"
}

@article{HarveyLeybourneTaylor2021,
  author  = {Harvey, David I. and Leybourne, Stephen J. and Taylor, A. M. Robert},
  title   = {Simple Tests for Stock Return Predictability with Good Size and Power Properties},
  journal = {Journal of Econometrics},
  year    = {2021},
  volume  = {224},
  number  = {1},
  pages   = {198--214},
  doi     = {10.1016/j.jeconom.2021.01.004}
}

@article{DemetrescuGeorgievRodriguesTaylor2023,
  author  = {Demetrescu, Matei and Georgiev, Iliyan and Rodrigues, Paulo M. M. and Taylor, A. M. Robert},
  title   = {Extensions to {IVX} Methods of Inference for Return Predictability},
  journal = {Journal of Econometrics},
  year    = {2023},
  volume  = {237},
  number  = {2},
  pages   = {105271},
  doi     = {10.1016/j.jeconom.2022.02.007}
}

@article{CIESLAK,
  author  = {Cieslak, Anna and Morse, Adair and Vissing-Jorgensen, Annette},
  title   = {Stock Returns over the {FOMC} Cycle},
  journal = {The Journal of Finance},
  year    = {2019},
  volume  = {74},
  number  = {5},
  pages   = {2201--2248},
  doi     = {10.1111/jofi.12818} 
}

@article{BGM_2019, title={Shaping Expectations and Coordinating Attention: The Unintended Consequences of {FOMC} Press Conferences}, volume={54}, DOI={10.1017/S0022109018001357}, number={6}, journal={Journal of Financial and Quantitative Analysis}, author={Boguth, Oliver and Gr\'egoire, Vincent and Martineau, Charles}, year={2019}, pages={2327–2353}}

@article{Chen_et_al_2022,
    author = {Chen, Te-Feng and Chordia, Tarun and Chung, San-Lin and Lin, Ji-Chai},
    title = {Volatility-of-Volatility Risk in Asset Pricing},
    journal = {The Review of Asset Pricing Studies},
    volume = {12},
    number = {1},
    pages = {289-335},
    year = {2022},
    month = {03},
    issn = {2045-9920} 
}

@article{GPT2023,
Author = {Gorodnichenko, Yuriy and Pham, Tho and Talavera, Oleksandr},
Title = {The Voice of Monetary Policy},
Journal = {American Economic Review},
Volume = {113},
Number = {2},
Year = {2023},
Month = {February},
Pages = {548–84},
DOI = {10.1257/aer.20220129} 
}

@article{LUCCA2015,
author = {Lucca, David O. and Moench, Emanuel},
title = {The Pre-{FOMC} Announcement Drift},
journal = {The Journal of Finance},
volume = {70},
number = {1},
pages = {329-371},
doi = {https://doi.org/10.1111/jofi.12196},
eprint = {https://onlinelibrary.wiley.com/doi/pdf/10.1111/jofi.12196},
year = {2015}
}

@article{Phillips1987,
  author  = {Phillips, Peter C. B.},
  title   = {Towards a unified asymptotic theory for autoregression},
  journal = {Biometrika},
  year    = {1987},
  volume  = {74},
  number  = {3},
  pages   = {535--547},
  doi     = {doi.org/10.1093/biomet/74.3.535},
  publisher = {Oxford Academic}
}

@article{Phillips2015,
  author  = {Phillips, Peter C. B.},
  title   = {Halbert White Jr. Memorial JFEC Lecture: Pitfalls and Possibilities in Predictive Regression},
  journal = {Journal of Financial Econometrics},
  year    = {2015},
  volume  = {13},
  number  = {3},
  pages   = {521--555},
  doi     = {https://doi.org/10.1093/jjfinec/nbv014},
  publisher = {Oxford Academic}
}

@article{SeongSeo2025,
  author    = {Seong, Dakyung and Seo, Won-Ki},
  title     = {Functional Instrumental Variable Regression with an Application to Estimating the Impact of Immigration on Native Wages},
  journal   = {Econometric Theory},
  year      = {2025},
  volume    = {41},
  number    = {6},
  pages     = {1248--1283},
  month     = {December},
  doi       = {10.1017/S0266466624000252},
  publisher = {Cambridge University Press}
}

@unpublished{CaiChenHongTsvetanov2026,
  author = {Cai, Zongwu and Chen, Yifeng and Hong, Seok Young and Tsvetanov, Daniel},
  title  = {Unified Inference for Predictive Mean and Quantile Regressions via Empirical Likelihood},
  year   = {2026},
  note   = {Working paper available at: {\hypersetup{urlcolor=black}\urlstyle{same}\url{https://papers.ssrn.com/sol3/papers.cfm?abstract_id=7828020}}}
}

@article{ZhuCaiPeng2014,
  author  = {Zhu, Fukang and Cai, Zongwu and Peng, Liang},
  title   = {Predictive Regressions for Macroeconomic Data},
  journal = {Annals of Applied Statistics},
  year    = {2014},
  volume  = {8},
  number  = {1},
  pages   = {577--594},
  doi     = {10.1214/13-AOAS703}
}

@ARTICLE{KostakisMagdalinosStamatogiannis2015,
  AUTHOR 	= {Kostakis, Alexandros and Magdalinos, Tassos and Stamatogiannis, Michalis P.},
  TITLE 	= {Robust Econometric Inference for Stock Return Predictability},
  JOURNAL 	= {Review of Financial Studies},	
  YEAR 	= {2015},
  volume	= {28},
  number={5}, 
  pages 	= {1506-1553},
  }

@article{LiLiPeng2017,
  author  = {Li, Chenxue and Li, Deyuan and Peng, Liang},
  title   = {Uniform Test for Predictive Regression with AR Errors},
  journal = {Journal of Business and Economic Statistics},
  year    = {2017},
  volume  = {35},
  number  = {1},
  pages   = {29--39},
  doi     = {10.1080/07350015.2015.1137763}
}

@article{Yang_et_al2021,
author = {Bingduo Yang and Xiaohui Liu and Liang Peng and Zongwu Cai},
title = {Unified Tests for a Dynamic Predictive Regression},
journal = {Journal of Business \& Economic Statistics},
volume = {39},
number = {3},
pages = {684--699},
year = {2021} 

}

@article{phillips2016,
  title   = {Robust econometric inference with mixed integrated and mildly explosive regressors},
  author  = {Phillips, Peter C. B. and Lee, Ji Hyung},
  journal = {Journal of Econometrics},
  volume  = {192}, 
  pages   = {433--450},
  year    = {2016},
  publisher = {Elsevier}
}

@article{ariel1987,
  title   = {A monthly effect in stock returns},
  author  = {Robert A. Ariel},
  journal = {Journal of Financial Economics},
  volume  = {18}, 
  pages   = {161--174},
  year    = {1987},
  publisher = {Elsevier}
}

@article{Ling2005,
  title   = {Self-weighted least absolute deviation estimation for infinite variance autoregressive models.},
  author  = {Ling, Shiqing},
  journal = {Journal of the Royal Statistical Society, Series B},
  volume  = {67}, 
  pages   = {381-393},
  year    = {2005},
}

@misc{Pinelis2022,
  author = {Pinelis, Iosif},
  title  = {Multidimensional probability inequalities via spherical symmetry},
  year   = {2022},
  note   = {arXiv:2210.04391},
  doi    = {10.48550/arXiv.2210.04391} 
}

@article{WelchGoyal2008,
  author  = {Welch, Ivo and Goyal, Amit},
  title   = {A Comprehensive Look at the Empirical Performance of Equity Premium Prediction},
  journal = {The Review of Financial Studies},
  year    = {2008},
  volume  = {21},
  number  = {4},
  pages   = {1455--1508},
  doi     = {10.1093/rfs/hhm014}
}

@article{QinLawless1994,
  author  = {Qin, Jin and Lawless, Jerry},
  title   = {Empirical Likelihood and General Estimating Equations},
  journal = {The Annals of Statistics},
  year    = {1994},
  volume  = {22},
  number  = {1},
  pages   = {300--325},
  doi     = {10.1214/aos/1176325370}
}

@book{Owen2001,
  author    = {Owen, Art B.},
  title     = {Empirical Likelihood},
  year      = {2001},
  publisher = {Chapman \& Hall/CRC},
  address   = {Boca Raton, FL},
  isbn      = {9781584880714}
}

@article{CampbellYogo2006,
  author  = {Campbell, John Y. and Yogo, Motohiro},
  title   = {Efficient Tests of Stock Return Predictability},
  journal = {Journal of Financial Economics},
  year    = {2006},
  volume  = {81},
  number  = {1},
  pages   = {27--60},
  doi     = {10.1016/j.jfineco.2005.05.008}
}

@misc{SeoSeong2025,
  author       = {Seo, Won-Ki and Seong, Dakyung},
  title        = {Functional Linear Projection and Impulse Response Analysis},
  year         = {2025},
  howpublished = {arXiv preprint arXiv:2503.08364},
  doi          = {10.48550/arXiv.2503.08364}
}

@inproceedings{JamesStein1961,
  author    = {James, W. and Stein, Charles},
  title     = {Estimation with Quadratic Loss},
  booktitle = {Proceedings of the Fourth Berkeley Symposium on Mathematical Statistics and Probability},
  editor    = {Neyman, Jerzy},
  year      = {1961},
  volume    = {1},
  pages     = {361--379},
  publisher = {University of California Press},
  address   = {Berkeley, CA} 
}

@article{LedoitWolf2004,
  author  = {Ledoit, Olivier and Wolf, Michael},
  title   = {A Well-Conditioned Estimator for Large-Dimensional Covariance Matrices},
  journal = {Journal of Multivariate Analysis},
  year    = {2004},
  volume  = {88},
  number  = {2},
  pages   = {365--411},
  doi     = {10.1016/S0047-259X(03)00096-4}
}

\end{document}